\documentclass[11pt,a4paper]{article}
\usepackage{jheppub}
\usepackage[T1]{fontenc}
\usepackage{lmodern,microtype}
\usepackage{mathtools,mathrsfs,array,booktabs,amsthm}
\usepackage{bbm}
\usepackage{xcolor}
\usepackage{tikz}
\usetikzlibrary{arrows.meta,decorations.markings,decorations.pathmorphing}
\usepackage{etoolbox}
\usepackage{multirow}
\newcommand{\papertablestyle}{%
  \centering\small
  \setlength{\tabcolsep}{5pt}%
  \renewcommand{\arraystretch}{1.2}%
}
\newcommand{\surveytablelayout}{%
  \papertablestyle\footnotesize
  \setlength{\tabcolsep}{2.5pt}%
}
\newcolumntype{L}[1]{>{\raggedright\arraybackslash}p{#1}}
\newcolumntype{C}[1]{>{\centering\arraybackslash}p{#1}}
\newcommand{\paperarraystyle}{%
  \setlength{\arraycolsep}{4pt}%
  \renewcommand{\arraystretch}{1.2}%
}
\renewcommand{\i}{\mathrm{i}}

\newcommand{\ST}{\mathrm{S}}
\newcommand{\DT}{\mathrm{D}}
\newcommand{\Rsym}{\mathrm{R}}
\newcommand{\Cha}{\mathrm{C}}
\newcommand{\Par}{\mathrm{P}}
\newcommand{\Rflip}{\mathrm{R}}
\newcommand{\PC}{\mathscr P_{\Cha}}
\newcommand{\PP}{\mathscr P_{\Par}}
\newcommand{\bsig}{\boldsymbol\sigma}
\newcommand{\bp}{\boldsymbol p}
\newcommand{\ZtwoR}{\mathbb Z_2^{\Rsym}}
\newcommand{\Rep}{I}
\newcommand{\ColFont}[1]{\mathbf{#1}}
\newcommand{\ColC}{\ColFont{C}}
\newcommand{\ColB}{\ColFont{B}}
\newcommand{\ColP}{\ColFont{P}}
\newcommand{\ColT}{\ColFont{T}}
\newcommand{\SFFont}[1]{\mathcal{#1}}
\newcommand{\SFV}{\SFFont{V}}
\newcommand{\SFG}{\SFFont{G}}
\newcommand{\SFF}{\SFFont{F}}
\newcommand{\PrefFont}[1]{\mathsf{#1}}
\newcommand{\PrefC}{\PrefFont{C}}
\newcommand{\PrefK}{\PrefFont{K}}
\newcommand{\PrefN}{\PrefFont{N}}
\newcommand{\PrefD}{\PrefFont{D}}
\newcommand{\KinEps}{\mathcal E}
\newcommand{\KinDelta}{\Delta}
\newcommand{\Dadj}{D_{\mathrm{ad}}}
\newcommand{\SO}{\mathrm{SO}}
\newcommand{\tr}{\operatorname{tr}}
\newcommand{\dd}{\mathrm d}

\allowdisplaybreaks[1]
\let\fulltableofcontents\tableofcontents
\renewcommand{\tableofcontents}{\begingroup\renewcommand{\baselinestretch}{0.94}\footnotesize\fulltableofcontents\endgroup}
\apptocmd{\afterTocRuleSpace}{\clearpage}{}{}

\title{From Infrared Symmetries of Einstein–Yang–Mills Theory to the String Landscape}
\preprint{USTC-ICTS/PCFT-26-110}
\author[c,d,e]{Yu-tin Huang,}
\author[a]{Shi-Lin Wan,}
\author[a,f]{Zhuo-Hui Wang}
\author[a,b]{and Shuang-Yong Zhou}

\affiliation[a]{Interdisciplinary Center for Theoretical Study, University of Science and Technology of China, Hefei 230026}
\affiliation[b]{Peng Huanwu Center for Fundamental Theory, Hefei 230026}

\affiliation[c]{Department of Physics and Center for Theoretical Physics, National Taiwan University, Taipei 10617}
\affiliation[d]{Physics Division, National Center for Theoretical Sciences, Taipei 10617}
\affiliation[e]{Max Planck{-}IAS{-}NTU Center for Particle Physics, Cosmology and Geometry, Taipei 10617}

\affiliation[f]{Abdus Salam Centre for Theoretical Physics, Imperial College, London, SW7 2AZ}

\emailAdd{yutin@phys.ntu.edu.tw}
\emailAdd{wsl9868@mail.ustc.edu.cn}
\emailAdd{wzh33@mail.ustc.edu.cn}
\emailAdd{zhoushy@ustc.edu.cn}
\abstract{
We derive nonlinear master equations for four-point tree-level superamplitudes in four-dimensional $\mathcal N=4$ Einstein--Yang--Mills theory from six-point $\Rsym$-charge conjugation invariance of amplitudes involving gauge scalars and graviphotons.
For compact semisimple gauge algebras, these equations determine all four-point amplitudes in terms of a universal exponential factor and a single additional parameter $\beta$.
Dispersive sum rules and finite spin support at the first massive level fix the universal exponential factor and restrict $\beta$ to $m_1^{-2}$ or $0$, corresponding to the heterotic and Bachu--Hillman solutions, respectively, the latter realized by an asymmetric type-II compactification.
Coupled-channel unitarity tightens the heterotic bound from $N\le48$ to $N\le44$ for $\SO(N)$ and, at affine-current couplings, recovers the total Sugawara central-charge bound $c_G\le22$ for general semisimple gauge algebras.
The type-II branch requires $\dim\mathfrak g\le18$, implying $N\le6$ for $\SO(N)$.
}

\begin{document}
\maketitle
\clearpage
\raggedbottom

\section{Introduction}

To what extent can string amplitudes be uniquely determined by symmetries already present in the low-energy theory, together with general principles of consistency?
The $S$-matrix bootstrap provides a framework for addressing this question by using analyticity, crossing symmetry, unitarity and suitable high-energy boundedness to constrain the Wilson coefficients of an effective field theory (EFT)~\cite{deRham:2017avq,Bellazzini:2020cot,Caron-Huot:2020cmc,Tolley:2020gtv,Arkani-Hamed:2020blm,Sinha:2020win,Caron-Huot:2021rmr}.
While known string amplitudes occupy only a small part of the resulting parameter space~\cite{Bern:2021ppb,Chiang:2022jep,Berman:2023jys,Berman:2024wyt,Albert:2024yap,Boisvert:2026sfh}, recent progress has revealed the power of exploiting low-energy symmetries at higher points.
Six-point supersymmetry Ward identities, together with a scalar reflection condition known as peculiar parity, yield nonlinear constraints on the four-point Wilson coefficients of maximally supersymmetric gauge and gravity theories~\cite{Elvang:2026pmc,Berman:2026ezk}.
Combined with dispersive sum rules and suitable spectral assumptions, these constraints lead to uniqueness results for the Veneziano and Virasoro--Shapiro amplitudes~\cite{Sung:2026euf,Huang:2026ghg}.

A natural question is whether such uniqueness extends to theories with less supersymmetry, particularly those with both gauge and gravitational interactions.
In these systems, higher-point symmetries and factorization also relate amplitudes involving different external multiplets.
As we will see, this interplay is crucial not only for selecting two distinct classes of string amplitudes, but also for recovering, from spacetime unitarity, bounds on the gauge algebras and couplings conventionally associated with worldsheet consistency~\cite{Dienes:1996yh}.

\subsection{Main results and string realizations}

We consider four-dimensional $\mathcal N=4$ Einstein--Yang--Mills (EYM) theory.
While the four-point bootstrap of ten-dimensional half-maximal theories did not uniquely isolate the heterotic solution~\cite{Boisvert:2026sfh}, Ref.~\cite{Chiang:2026ubv} used six-point Ward identities for gauge scalars and a parity condition to relate the single- and double-trace amplitudes in four dimensions.
At nonzero gravitational coupling, these relations exclude the single-trace $F^4$ interaction and, to the orders studied, organize the remaining Wilson coefficients into a common exponential form.

Here we extend this program to all derivative orders and to the full coupled gauge and gravity system.
At two-derivative order, six-point tree amplitudes of gauge scalars and graviphotons vanish when their internal polarizations are mutually orthogonal.
We impose the higher-derivative extension of this selection rule through $\Rsym$-charge conjugation $\Cha$, which equates two six-point components at fixed momenta and helicities.

In a particular collinear limit, supersymmetry and a signed flavor exchange generating $\ZtwoR\subset\mathrm{SU}(4)_{\Rsym}$ ensure that the difference between these components vanishes for all regular contributions.
The signed exchange itself follows from $\Cha$ invariance, supersymmetry and Bose symmetry (Appendix~\ref{app:six-point-symmetries}).
Meanwhile, six three-particle channels simultaneously go on shell; the vanishing projected numerators cancel the singular propagators, leaving finite contributions fixed by four-point factorization.
We thus obtain a quadratic master equation,
\begin{align*}
\left.\sum_{T\in\mathcal I}w_T\,\mathcal R_{T,\ColC}
\right|_{\mathrm{coll}}=0,
\end{align*}
where $\mathcal I$ is the set of six factorization channels, $w_T$ are universal kinematic weights and $\mathcal R_{T,\ColC}$ is the appropriately normalized product of four-point amplitudes, summed over massless intermediate states and projected onto the color structure $\ColC$.
The master equations relate the gauge, mixed and pure-gravity amplitudes.

For compact semisimple gauge algebras with closed massless factorization channels, these equations determine all four-point amplitudes at fixed two-derivative couplings in terms of a single function and one additional constant $\beta$.
In the $\SO(N)$ trace decomposition, let $B^{\ST}$ and $B^{\DT}$ denote the normalized single- and double-trace four-gauge functions, and $B_{\sigma_1\sigma_2\sigma_3\sigma_4}$ the corresponding scalar functions for amplitudes involving gravity multiplets, with the kinematic prefactors, color tensors and couplings factored out as in Section~\ref{sec:conventions}.
The labels $\sigma_i=0,+,-$ indicate the gauge multiplet $\SFV$ and the two CPT-conjugate gravity superfields $\SFG^+$ and $\SFG^-$ on leg $i$, respectively.
All four-point functions share the universal factor
\begin{align*}
B^{\ST}(s,t)=\exp\bigl[F(s)+F(t)+F(u)\bigr],
\qquad u=-s-t,
\end{align*}
where $s,t,u$ are Mandelstam invariants and $F$ is an odd function determined by the diagonal forward Wilson coefficients $a_{2k,2k}^{\DT}$.
Writing $\beta\equiv a_{0,0}^{\DT}$, the complete solution~\eqref{eq:four-point-solution} is
\begin{align*}
B^{\DT}(s,t)&=\frac{B^{\ST}(s,t)}{1+\beta s},\\[4pt]
B_{000+}=B_{000-}&=B^{\ST}(s,t),\\
B_{00+-}=B_{00-+}&=B^{\ST}(s,t),\\
B_{00++}=B_{00--}&=\frac{\beta}{1+\beta s}B^{\ST}(s,t),\\[4pt]
B_{--++}&=\left(1-\frac{\beta^2tu}{1+\beta s}\right)B^{\ST}(s,t),\\
B_{-+++}=B_{+---}&=\beta B^{\ST}(s,t),\\
B_{++++}=B_{----}&=\beta\left(\frac{1}{1+\beta s}
+\frac{1}{1+\beta t}
+\frac{1}{1+\beta u}-1\right)B^{\ST}(s,t).
\end{align*}
The entire functional dependence beyond the fixed rational prefactors is therefore encoded in $F$.

Section~\ref{sec:master-solution} presents a trace-based derivation for $\SO(N)$, exploiting the simpler kinematics of the gauge sector.
To avoid trace identities at small $N$, Appendix~\ref{app:semisimple} instead starts from the mixed amplitudes, whose color structures are simpler, and establishes the result for general compact semisimple algebras.
All simple ideals share the same $F$ and $\beta$, despite their independent Yang--Mills couplings.
This EFT uniqueness result requires no assumptions on the massive spectrum or high-energy behavior.

Under the dispersive assumptions of Section~\ref{sec:dispersion}, positivity reconstructs the common factor as a product over positive spectral contributions.
For a nonempty, gapped spectrum of simple poles, finite spin support at the first massive level fixes the spectrum $m_n^2=nm_1^2$ and the universal factor to the Virasoro--Shapiro ratio, where $m_1$ is the first mass in the selected elastic channel.
It also restricts $\beta$ to $m_1^{-2}$ or $0$, corresponding to the heterotic and Bachu--Hillman branches, respectively.
The latter is realized by an asymmetric type-II compactification, as shown in Appendix~\ref{app:string-amplitudes}.

The two branches have closed-string realizations, for which gauge and gravitational exchange enter at the same perturbative order.
By contrast, in open-string realizations of EYM theory they enter at different orders.
For canonically normalized external states, the leading contributions to the single- and double-trace sectors scale with the string coupling $g_s$ as
\begin{align}
&\mathcal A_4^{\mathrm{closed}} \sim g_s^2\bigl(\mathcal A_{\mathrm{sphere}}^{\ST}+\mathcal A_{\mathrm{sphere}}^{\DT}\bigr)+\cdots,\nonumber\\
&\mathcal A_4^{\mathrm{open}} \sim g_s\,\mathcal A_{\mathrm{disk}}^{\ST}+g_s^2\bigl(\mathcal A_{\mathrm{1-loop}}^{\ST}+\mathcal A_{\mathrm{1-loop}}^{\DT}\bigr)+\cdots,
\end{align}
The disk amplitude contains a single-trace $F^4$ interaction at order $\alpha'^2$~\cite{Bachas:1996bp,Lust:2008qc}, while gravitational exchange between gauge pairs first contributes through the nonplanar annulus~\cite{Dudas:1999gz}.
We focus on the closed-string case, in which the two exchanges are constrained simultaneously by six-point factorization.
Table~\ref{tab:compactifications} lists several heterotic and type-II compactifications realizing this scenario.

\begin{table}[!htbp]
\surveytablelayout
\begin{tabular}{@{}L{.10\linewidth}L{.29\linewidth}L{.38\linewidth}C{.19\linewidth}@{}}
\toprule
\textbf{Theory} & \textbf{Compactification} & \textbf{Non-Abelian gauge sector} & \textbf{Couplings} $\chi_i$ \\
\midrule
HO/HE & Enhanced $T^6$
& $\mathfrak{so}(44)_1$ & $(4)$ \\
HO & $T^6$ & $\mathfrak{so}(32)_1$ & $(4)$ \\
HE & $T^6$ & $(\mathfrak e_8)_1\oplus(\mathfrak e_8)_1$ & $(4,4)$ \\
\midrule
IIA/IIB & $\Gamma^{6,6}(D_6)$, $\mathbb Z_4$
& $\mathfrak{su}(4)_4\oplus\mathfrak{su}(2)_2$
& $(1,2)$ \\
& Same orbifold & $\mathfrak{su}(3)_4\subset\mathfrak{su}(4)_4$ & $(1)$ \\
& $\Gamma^{6,6}(D_6)$, $\mathbb Z_2$ & $(\mathfrak{su}(2)_2)^{\oplus6}$ & $(2,2,2,2,2,2)$ \\
& $\Gamma^{6,6}(D_6)$, $\mathbb Z_2$, $\mathbb Z_3$ & $\mathfrak{so}(5)_3\oplus\mathfrak{su}(3)_3$ & $(4/3,4/3)$ \\
& $\Gamma^{6,6}(E_6)$, $\mathbb Z_3$ & $(\mathfrak{su}(3)_3)^{\oplus2}$ & $(4/3,4/3)$ \\
& $\Gamma^{6,6}(E_6)$, $\mathbb Z_6$ & $\mathfrak{so}(5)_3\oplus(\mathfrak{su}(2)_2)^{\oplus2}$ & $(4/3,2,2)$ \\
& $\Gamma^{6,6}(D_5+A_1)$, $\mathbb Z_6$ & $\mathfrak{so}(5)_3\oplus\mathfrak{su}(2)_2\oplus\mathfrak{su}(2)_3$ & $(4/3,2,4/3)$ \\
& $\Gamma^{6,6}(2A_2+D_2)$, $\mathbb Z_2$ & $(\mathfrak{su}(2)_2)^{\oplus2}$ & $(2,2)$ \\
& $\Gamma^{6,6}(2A_2+D_2)$, $\mathbb Z_2$, $\mathbb Z_3$ & $\mathfrak{su}(3)_3\oplus(\mathfrak{su}(2)_2)^{\oplus2}$ & $(4/3,2,2)$ \\
& $\Gamma^{6,6}(2A_2+D_2)$, $\mathbb Z_2$, $\mathbb Z_3$, $\mathbb Z_2$ & $(\mathfrak g_2)_4$ & $(1)$ \\
\midrule
HE & $\mathbb Z_2$ CHL on $T^2$, then $T^4$
& $(\mathfrak e_8)_2\oplus\mathfrak{so}(5)_1$ & $(2,4)$ \\
& $\mathbb Z_2$ CHL, $T^6$, $r=0,\ldots,6$
& $\mathfrak{usp}(20-2r)_1\oplus\mathfrak{so}(9+2r)_1$ & $(4,4)$ \\
\bottomrule
\end{tabular}
\caption[Sphere realizations of the heterotic and type-II branches]{Sphere realizations of the heterotic and type-II four-gauge amplitudes.
Only the indicated non-Abelian sectors are displayed.
Our uniqueness theorem applies to them provided the massless states retained in the relevant factorization channels form a closed sector (see Section~\ref{sec:conventions}).
The last column gives $\chi_i\equiv 2g_{\mathrm{YM},i}^2/(g_{\DT}^2m_1^2)=4/k_i$ in the order of the simple factors, where $g_{\mathrm{YM},i}$ and $g_{\DT}$ are the gauge and gravitational couplings and $m_1$ is the mass at the first massive pole.
The subscripts $k_i$ denote bosonic levels for heterotic strings and total super-affine levels for type II (see Appendix~\ref{app:string-amplitudes}).
The first three rows give toroidal compactifications of the $\mathrm{Spin}(32)/\mathbb Z_2$ (HO) and $E_8\times E_8$ (HE) heterotic strings~\cite{Narain:1986am,Faraggi:2004rq,Dienes:1996yh}.
IIA/IIB denotes $T$-dual frames of asymmetric orbifolds of the torus theory based on $\Gamma^{6,6}(R)$, with successive left-moving twists listed in order~\cite{Dixon:1987yp,Bluhm:1986pv}.
The $\mathfrak{su}(3)_4$ entry restricts the external gauge states to the indicated subalgebra.
The last two rows give gauge enhancements in the Chaudhuri--Hockney--Lykken (CHL) model~\cite{Chaudhuri:1995fk,Chaudhuri:1995bf}, obtained by combining $E_8$ exchange with a half-period shift.
The integer $r$ labels enhancement points in the same moduli space.}
\label{tab:compactifications}
\end{table}

The mixed amplitudes allow us to impose unitarity on coupled channels in which gauge and gravity pairs share the same quantum numbers.
For a semisimple algebra $\mathfrak g=\bigoplus_i\mathfrak g_i$, the gauge singlets of all simple ideals mix with the common gravity channel.
At affine-current couplings of level $k_i$, positivity of the joint residue matrix on the heterotic branch requires
\begin{align}
c_G\equiv\sum_i\frac{k_i\dim\mathfrak g_i}{k_i+h_i^\vee}\le22,
\end{align}
where $h_i^\vee$ is the dual Coxeter number of $\mathfrak g_i$.
Remarkably, spacetime unitarity recovers the heterotic internal central-charge budget $26-4=22$, improving on the gauge-only bound $c_G\le24$.
On the type-II branch, the singlet and coupled adjoint constraints instead imply $\dim\mathfrak g\le18$.
Section~\ref{sec:semisimple-positivity} derives these bounds and gives the complete conditions for four-point residue positivity at every massive level and spin.

For $\SO(N)$, we express the sharp positivity regions in terms of the dimensionless coupling ratio $\chi\equiv g_{\ST}^2/(g_{\DT}^2m_1^2)>0$ in the vector-trace normalization (Table~\ref{tab:so-bounds}).
Including gravity improves the previous gauge-only heterotic bound from $N\le48$~\cite{Chiang:2026ubv} to $N\le44$, while the type-II branch requires $N\le6$.
The collective conditions apply to the full semisimple algebra.

\begin{table}[!htbp]
\papertablestyle
\begin{tabular}{@{}cccl@{}}
\toprule
$N$ & \textbf{Heterotic branch} & \textbf{Type-II branch} & \textbf{Uniqueness} \\
\midrule
$2$ & \multicolumn{2}{c}{Abelian candidates independent of $\chi$} & Open \\
$3$ & $0<\chi\le8$ & $0<\chi\le4$ & Proved \\
$4$ & $0<\chi\le4$ & $0<\chi\le2$ & Proved \\
$5$ & $0<\chi\le4$ & $4/9\le\chi\le4/3$ & Proved \\
\midrule
$6$ & $0<\chi\le4$ & $3/4\le\chi\le1$ & Proved \\
$7$ & $0<\chi\le4$ & $\varnothing$ & Proved \\
$8\le N\le44$ & $\frac{N(N-1)-44}{11(N-2)}\le\chi\le4$ & $\varnothing$ & Proved \\
$N\ge45$ & $\varnothing$ & $\varnothing$ & No coupled solution \\
\bottomrule
\end{tabular}
\caption[Coupled dispersive positivity of the finite-spin branches]{Sharp coupling regions for positivity of the coupled four-point residues at every massive level and spin in the $\SO(N)$ vector-trace normalization.
The last column refers to uniqueness at fixed branch, $m_1$ and cubic couplings under the assumptions stated above.
Appendix~\ref{app:semisimple} derives the four-point functions for $N=3,4,5$ and gives the inherited Abelian candidates for $N=2$.
For the same amplitude, the $\SO(3)$ ratio $\chi$ is twice the $\mathfrak{su}(2)$ ratio in Table~\ref{tab:compactifications}.
For $\SO(4)$ we take equal couplings for the two simple factors.
The symbol $\varnothing$ denotes an empty region.}
\label{tab:so-bounds}
\end{table}

A level-one $\mathfrak{so}(44)$ heterotic background realizes $(N,\chi)=(44,4)$~\cite{Faraggi:2004rq,Dienes:1996yh}, while the $\mathfrak{su}(4)\simeq\mathfrak{so}(6)$ sector of an asymmetric type-II background realizes $(6,1)$~\cite{Bluhm:1986pv,Dixon:1987yp}.
The sphere amplitudes obey the six-point symmetries, and restricting the endpoint amplitudes to smaller $\mathfrak{so}(N)$ blocks gives further higher-point examples.
However, four-point positivity alone does not establish a consistent higher-point completion throughout the allowed coupling regions.

Section~\ref{sec:master-derivation} derives the master equation, Section~\ref{sec:master-solution} solves it, and Section~\ref{sec:dispersion} reconstructs the common factor dispersively.
Section~\ref{sec:string-branches} classifies the finite-spin branches and establishes the sharp positivity bounds for compact semisimple gauge algebras.

\subsection{Conventions and setup}
\label{sec:conventions}

We consider four-dimensional $\mathcal N=4$ Einstein--Yang--Mills effective field theory with nonzero gravitational coupling and compact semisimple gauge algebra.
For the explicit trace-based derivation and the color-projector analysis we specialize to $\SO(N)$.
The master equation is independent of $N$; the two trace projections of Section~\ref{sec:gauge} use $N\ge6$, whereas Section~\ref{sec:so-positivity} uses $N\ge4$.
Appendix~\ref{app:semisimple} establishes uniqueness without these restrictions for compact semisimple algebras.

We assume closure of the massless factorization channels used in the derivation: for external states in the selected gauge and gravity multiplets, the massless intermediate-state sums in these channels involve only the multiplets retained.
This assumption is automatic if they exhaust the massless spectrum. When Abelian factors or other vector multiplets are omitted, or when external colors are restricted to a subalgebra, closure in the relevant channels must be checked separately.
In the sphere examples it is the current-algebra correlators that determine the closure of the corresponding projections.
The theorem concerns the retained non-Abelian sector and does not assert uniqueness for additional Abelian amplitudes.

\paragraph{External multiplets.}  We denote the CPT-self-conjugate gauge multiplet by $\SFV$ and the gravity multiplet by $\SFG^+\oplus\SFG^-$, where $\SFG^\pm$ are two CPT-conjugate superfields.
We call amplitudes with at least one external gravity multiplet the gravity sector.
For each external leg $i$, we assign a multiplet label $\sigma_i=0,+,-$, corresponding to $\SFV_i$, $\SFG_i^+$ and $\SFG_i^-$, respectively.
Let $\xi^A$, with $A=1,2,3,4$, denote the chiral Grassmann variables.
We use $\mathrm{SU}(4)_{\Rsym}$ indices to label the states within each supermultiplet, without assuming $\mathrm{SU}(4)_{\Rsym}$ invariance of the scattering amplitudes.
Suppressing the leg index $i$, we display the bosonic components of the three chiral superfields,
\begin{align}
\begin{aligned}
\SFV&\equiv g^++\cdots+\sum_{A<B}\xi^A\xi^B z^{AB}+\cdots+\xi^1\xi^2\xi^3\xi^4g^-,\\
\SFG^+&\equiv h^++\cdots+\sum_{A<B}\xi^A\xi^B v_+^{AB}+\cdots+\xi^1\xi^2\xi^3\xi^4\phi,\\
\SFG^-&\equiv\bar\phi+\cdots+\sum_{A<B}\xi^A\xi^B v_-^{AB}+\cdots+\xi^1\xi^2\xi^3\xi^4h^-,
\end{aligned}
\label{eq:superfields}
\end{align}
where $g^\pm$ are gluons of helicity $\pm1$, $h^\pm$ are gravitons of helicity $\pm2$, and $v_\pm^{AB}$ are the helicity-$\pm1$ graviphotons.
The gauge multiplet contains six real scalars $z^{AB}$, while the gravity multiplet contains a complex scalar $\phi$ and its conjugate $\bar\phi$. The superfields carry the helicity weight of its leading component field and thus the superamplitude must be proportional to spinor factors that reflect this weight. 

\paragraph{Kinematics.} For four-point amplitudes, we label the external legs by $1,2,3,4$ and take all momenta to be outgoing and use the mostly-plus metric convention.
With $s_{ij}\equiv-(p_i+p_j)^2=-2p_i\cdot p_j$, we define the Mandelstam invariants by
\begin{align}
s\equiv s_{12},\qquad t\equiv s_{14},\qquad u\equiv s_{13}.
\end{align}
Momentum conservation and $p_i^2=0$ give $s+t+u=0$.
For a set of distinct external labels $i_1,\ldots,i_k$, we also use $s_{i_1\cdots i_k}\equiv-(p_{i_1}+\cdots+p_{i_k})^2$.
For each massless momentum $p_i^\mu$, the corresponding bispinor factorizes as $p_i^{\alpha\dot\alpha}=\lambda_i^\alpha\widetilde\lambda_i^{\dot\alpha}$. We define the spinor brackets by
\begin{align}
\langle ij\rangle\equiv\varepsilon_{\alpha\beta}\lambda_i^\alpha\lambda_j^\beta,\qquad
[ij]\equiv\varepsilon_{\dot\alpha\dot\beta}\widetilde\lambda_i^{\dot\alpha}\widetilde\lambda_j^{\dot\beta},
\end{align}
where $\varepsilon_{\alpha\beta}$ and $\varepsilon_{\dot\alpha\dot\beta}$ are the undotted and dotted antisymmetric tensors, with relative sign chosen so that $s_{ij}=\langle ij\rangle[ij]$.
For a massless momentum $p_k$, we denote $\langle i|p_k|j]\equiv\langle ik\rangle[kj]$.

\paragraph{Reduced superamplitudes.} In chiral superspace the multiplicative supercharges and their Grassmann delta functions are
\begin{align}
Q^{\alpha A}\equiv\sum_{i=1}^n\lambda_i^\alpha\xi_i^A,\quad \delta^2(Q^A)\equiv\sum_{i<j}\langle ij\rangle\xi_i^A\xi_j^A,\quad \delta^8(Q)\equiv\prod_{A=1}^4\delta^2(Q^A).
\end{align}
For an $n$-point amplitude, let $\bsig_n\equiv(\sigma_1,\ldots,\sigma_n)$ be the ordered tuple of external multiplet labels.
At both four and six points we define the reduced superamplitude by extracting the supercharge delta function,
\begin{align}
\mathcal A_{\bsig_n}\equiv\delta^8(Q)\,\widehat{\mathcal A}_{\bsig_n}.
\end{align}
Since $\delta^8(Q)$ is little-group invariant, $\widehat{\mathcal A}_{\bsig_n}$ carries all the little-group weights of the external superfields, as well as the couplings and color tensors.
At four points, the Ward identities fix the entire Grassmann dependence, while in the six-point sector considered in Section~\ref{sec:six-point-nmhv}, the reduced superamplitude has Grassmann degree four.
See Appendix~\ref{app:spinor-factors} for the derivation of the four-point spinor prefactors and their normalization.

\paragraph{Gauge amplitudes.}
For four gauge multiplets, the little-group weights are carried by $\omega^2$ with $\omega\equiv[34]/\langle12\rangle$.
Four-point momentum conservation implies that $\omega$ is totally antisymmetric under permutations of the external legs, so that $\omega^2$ is permutation invariant.
In the vector-trace derivation we use the following trace decomposition.
For exceptional low-rank invariants, the general proof in Appendix~\ref{app:semisimple} establishes that no extra four-gauge tensors survive (including the quartic Pfaffian of $\mathfrak{so}(8)$).
We define the scalar trace coefficients by
\begin{align}
&\omega^{-2}\widehat{\mathcal A}_{0000}\equiv g_{\ST}^2\bigl[\tr(1234)A^{\ST}(s,t)+\tr(1342)A^{\ST}(u,s)+\tr(1423)A^{\ST}(t,u)\bigr]\nonumber\\
&~~~+g_{\DT}^2\bigl[\tr(12)\tr(34)A^{\DT}(s,t)+\tr(13)\tr(24)A^{\DT}(u,s)+\tr(14)\tr(23)A^{\DT}(t,u)\bigr],
\label{eq:gauge-traces}
\end{align}
where $A^{\ST,\DT}\equiv A^{\ST,\DT}_{0000}$, we have introduced $\tr(ij\cdots k)\equiv\tr(\ColT^{a_i}\ColT^{a_j}\cdots \ColT^{a_k})$, with $\tr(\ColT^a\ColT^b)\equiv\delta^{ab}$, and the superscripts $\ST$ and $\DT$ label the single- and double-trace sectors, respectively.
With the gauge and gravitational couplings $g_{\ST}$ and $g_{\DT}$ factored out, the EFT expansions are
\begin{align}
A^{\ST}(s,t)&=-\frac{1}{st}+\bar{A}^{\ST}(s,t),~~~\bar{A}^{\ST}(s,t)\equiv\sum_{k\geq0}\sum_{q=0}^{k}a_{k,q}^{\ST}s^{k-q}t^q,\nonumber\\
A^{\DT}(s,t)&=-\frac{1}{s}+\bar{A}^{\DT}(s,t),~~~\bar{A}^{\DT}(s,t)\equiv\sum_{k\geq0}\sum_{0\leq q\leq k}a_{k,q}^{\DT}s^{k-q}\left(\frac{t-u}{2}\right)^q,
\label{eq:gauge-eft}
\end{align}
where $a_{k,q}^{\DT} = 0 $ for odd $q$ and $a_{k,q}^{\ST}=a_{k,k-q}^{\ST}$ because of the $t\leftrightarrow u$ symmetry of $A^{\DT}(s,t)$ and the $s \leftrightarrow t$ symmetry of $A^{\ST}(s,t)$.
In four-dimensions, the mass-dimensions for these variables are $[s]=[t]=[u]=2$, $[g_{\ST}^2]=0,[g_{\DT}^2]=-2,[a_{k,q}^{\ST}]=-4-2k,[a_{k,q}^{\DT}]=-2-2k$.
For later use, we introduce the normalized gauge functions
\begin{align}
    B^{\ST}(s,t)\equiv-stA^{\ST}(s,t), \qquad B^{\DT}(s,t)\equiv-sA^{\DT}(s,t),~~~~~~~B^{\ST,\DT}_{0000}\equiv B^{\ST,\DT}
\label{eq:gauge-functions}
\end{align}
Crossing symmetry gives $B^{\ST}(s,t)=B^{\ST}(t,s)$ and $B^{\DT}(s,t)=B^{\DT}(s,u)$, while the pole terms in~\eqref{eq:gauge-eft} give $B^{\ST}(s,0)=B^{\ST}(0,t)=1$ and $B^{\DT}(0,t)=1$.

\paragraph{Mixed and pure-gravity amplitudes.}
For mixed and pure-gravity amplitudes, each nonvanishing amplitude
carries a unique color structure, given by either a single trace
or the trivial color factor.
With three gauge multiplets, one can in principle have both the
antisymmetric and symmetric invariant tensors $f^{abc}$ and $d^{abc}$.
For $\SO(N)$ with $N>6$, the latter is absent, leaving only
$\tr(123)=\mathrm{i}f^{a_1a_2a_3}/2$.
The same conclusion holds for $\SO(6)$ as a consequence of our
six-point constraints.
\footnote{For $\SO(6)$, the six vector indices can also saturate the gauge-group volume form, giving the symmetric invariant tensor
\begin{align}
d^{abc}\equiv\epsilon_{ijklmn}(\ColT^a)_{ij}(\ColT^b)_{kl}(\ColT^c)_{mn}.\nonumber
\end{align}
At four points, we must therefore allow the replacement
\begin{align}
\tr(123)B_{000\sigma}(s,t)
\ \longrightarrow\
\tr(123)B_{000\sigma}(s,t)+d^{a_1a_2a_3}B_{000\sigma}^{(d)}(s,t,u),\qquad \sigma=\pm.\nonumber
\end{align}
Since the spinor prefactor is antisymmetric under permutations of the three gauge legs, Bose symmetry requires $B_{000\sigma}^{(d)}$ to be totally antisymmetric in $s,t,u$.
Furthermore, massless factorization involves only $f^{abc}$, so that analyticity implies
\begin{align}
B_{000\sigma}^{(d)}(s,t,u)=stu(s-t)(t-u)(u-s)H_\sigma(s,t,u),\nonumber
\end{align}
where $H_\sigma$ is symmetric and analytic near the origin.
We show in~\eqref{eq:so6-pfaffian} that the six-point master equation forces $B_{000\sigma}^{(d)}=0$.}
We define the scalar functions $B_{\boldsymbol{\sigma}}(s,t)$, with $\boldsymbol{\sigma}=(\sigma_1,\sigma_2,\sigma_3,\sigma_4)$, by
\begin{align}
\widehat{\mathcal A}_{000+}&\equiv -\i g_{\ST}g_{\DT}\frac{\sqrt2\tr(123)}{[12][13][23]}\omega^4 B_{000+}(s,t),
&\widehat{\mathcal A}_{+---}&\equiv-g_{\DT}^2\frac{\langle23\rangle\langle24\rangle\langle34\rangle}{[23][24][34]}\omega^4 B_{+---}(s,t),\nonumber\\
\widehat{\mathcal A}_{000-}&\equiv -\i g_{\ST}g_{\DT}\frac{\sqrt2\tr(123)}{\langle12\rangle\langle13\rangle\langle23\rangle}B_{000-}(s,t),
&\widehat{\mathcal A}_{-+++}&\equiv-g_{\DT}^2\frac{[23][24][34]}{\langle23\rangle\langle24\rangle\langle34\rangle}B_{-+++}(s,t),\nonumber\\[4pt]
\widehat{\mathcal A}_{00++}&\equiv g_{\DT}^2\delta^{a_1a_2}\frac{\langle12\rangle}{[12]}\omega^4 B_{00++}(s,t),
&\widehat{\mathcal A}_{++++}&\equiv g_{\DT}^2\omega^4 B_{++++}(s,t),\nonumber\\
\widehat{\mathcal A}_{00--}&\equiv g_{\DT}^2\delta^{a_1a_2}\frac{[12]}{\langle12\rangle}B_{00--}(s,t),
&\widehat{\mathcal A}_{----}&\equiv g_{\DT}^2 B_{----}(s,t),\nonumber\\
\widehat{\mathcal A}_{00-+}&\equiv g_{\DT}^2\delta^{a_1a_2}\frac{[14]^2[24]^2}{stu}B_{00-+}(s,t),
&\widehat{\mathcal A}_{--++}&\equiv g_{\DT}^2\frac{[34]^4}{stu}B_{--++}(s,t),
\label{eq:helicity-factors}
\end{align}
where $\widehat{\mathcal A}_{0\sigma_2\sigma_3\sigma_4}=0$ for $\sigma_i=\pm$ since $\tr(\ColT)=0$.
All other multiplet assignments follow by permutations of the external legs.
The above prefactors are chosen such that Bose symmetry translates into permutation symmetries of the scalar functions.
We group the multiplet assignments into two sets,
\begin{align}
\mathcal I_2&=\{00++,00--,00-+,00+-,--++\},\nonumber\\
\mathcal I_3&=\{000+,000-,+---,-+++,++++,----\}.
\end{align}
For $\boldsymbol{\sigma}\in\mathcal I_3$, permutations of three identical multiplets generate the full permutation group of $s,t,u$, $B_{\boldsymbol{\sigma}}(s,t)=B_{\boldsymbol{\sigma}}(s,u)=B_{\boldsymbol{\sigma}}(t,s)$, whereas for $\boldsymbol{\sigma}\in\mathcal I_2$, exchanges of identical multiplets generate only $t\leftrightarrow u$, $B_{\boldsymbol{\sigma}}(s,t)=B_{\boldsymbol{\sigma}}(s,u)$.
Finally, the massless residues fixed by the minimal cubic couplings impose the independent boundary conditions
\begin{align}
B_{000\sigma}(s,0)=B_{00-+}(0,t)=B_{00-+}(s,0)=B_{--++}(s,0)=1,\qquad \sigma=\pm.
\label{eq:pole-normalization}
\end{align}
All scalar functions $B^{\ST}$, $B^{\DT}$ and $B_{\bsig_4}$ depend only on Mandelstam invariants and are analytic near $s=t=0$.

\paragraph{An infrared selection rule.}
Consider the two-derivative theory at the unbroken vacuum of a compact, purely electric gauging in the matter sector.
Give each of six external gauge scalars or graviphotons a real internal polarization $u_i\in\mathbb R^6$.
If these six polarizations are mutually orthogonal, their tree amplitude vanishes for any choice of colors and graviphoton helicities.
Indeed, the bosonic action admits a common $\mathrm O(6)$ acting on these polarizations.
The term in the general gauged-supergravity potential involving the internal volume form is proportional to
$\epsilon^{\alpha\beta}f_{\alpha MNP}f_{\beta QRS}$ in the notation of Ref.~\cite{Schon:2006kz}.
For a purely electric gauging $f_{\alpha MNP}=v_\alpha f_{MNP}$ with a common electric direction $v_\alpha$, so the antisymmetric contraction vanishes.
With only bosons on the external legs, internal fermion lines would have to form a loop.
Reflecting one polarization while fixing the other five is therefore a symmetry of the tree amplitude.
By multilinearity the same operation changes its sign.

For external states in the $\mathbf6$, the first distinction between $\SO(6)$ and $\mathrm O(6)$ invariants arises at six points.
In an $\SO(6)$-invariant amplitude the flavor dependence takes the form
\[
 \sum_{\text{15 pairings}} F_{ij|kl|mn}\,
 (u_i\cdot u_j)(u_k\cdot u_l)(u_m\cdot u_n)
 +G\,\epsilon_6(u_1,u_2,u_3,u_4,u_5,u_6).
\]
Here the coefficients depend on momenta, colors and helicities. The orthogonal configuration isolates $G$.
We ask which higher-derivative interactions preserve this infrared zero.
To pose the question without assuming a continuous $\Rsym$-symmetry in the deformed theory, we use the following component relation.

\paragraph{The six-point components.}
Write $\Psi_0^{AB}=z^{AB}$ and $\Psi_\pm^{AB}=v_\pm^{AB}$.
In a complex basis of the $\mathbf6$ with $u_{AB}\cdot u_{CD}=\epsilon_{ABCD}$ and $\epsilon_{1234}=1$, let
$S=(12,13,14,23,34,24)$ and $\overline S=(34,24,23,14,12,13)$.
For $X=S,\overline S$, $\bsig_6=(\sigma_1,\ldots,\sigma_6)$ and $\bp=(p_1,\ldots,p_6)$, define the color-dressed component
\begin{align}
 \mathcal A_{\bsig_6}[X](\bp)
 \equiv\mathcal A_6[\Psi_{\sigma_1}^{X_1}(p_1),\ldots,\Psi_{\sigma_6}^{X_6}(p_6)] .
 \label{eq:six-point-components}
\end{align}
The following operations all leave the colors fixed.

\smallskip
\noindent\emph{Signed flavor exchange $\Rflip$.}
On each leg we take
\begin{align}
 \Rflip:\quad(\xi_i^1,\xi_i^2,\xi_i^3,\xi_i^4)
 \longmapsto(-\xi_i^1,\xi_i^2,\xi_i^4,\xi_i^3).
\end{align}
The sign compensates the determinant of the transposition.
Thus $\Rflip$ generates $\ZtwoR\subset\mathrm{SU}(4)_{\Rsym}$ and preserves the internal orientation.

\smallskip
\noindent\emph{$\Rsym$-charge conjugation $\Cha$.}
The outer automorphism of $\mathrm{SU}(4)_{\Rsym}$ exchanges $\mathbf4$ and $\overline{\mathbf4}$ and acts within the real $\mathbf6$.
We choose its representative to interchange each pair $AB$ with its complement.
This exchanges three pairs of basis vectors, preserves their metric and has determinant $-1$.
At fixed momenta and helicities we define
\begin{align}
 \PC[\mathcal A_{\bsig_6}(\bp)]\equiv
 \mathcal A_{\bsig_6}[\overline S](\bp)-\mathcal A_{\bsig_6}[S](\bp).
\end{align}
For the invariant decomposition above, this difference is $-2G$ times the nonzero volume of the ordered basis $S$.
It detects the same coefficient as the orthogonal configuration.

\smallskip
\noindent\emph{Spacetime parity $\Par$.}
Let $\Par p_i=(p_i^0,-\mathbf p_i)$ and let $\overline{\bsig}_6$ exchange $+$ and $-$, keeping $0$ fixed.
Choosing phases such that $\langle ij\rangle\leftrightarrow[ij]$, we define
\begin{align}
 \PP[\mathcal A_{\bsig_6}(\bp)]\equiv
 \mathcal A_{\overline{\bsig}_6}[S](\Par\bp)-\mathcal A_{\bsig_6}[S](\bp).
 \label{eq:parity}
\end{align}
Here the flavor pairs are unchanged.

\paragraph{The assumption and its use.}
We impose a single condition on the full tree amplitude, order by order in the derivative expansion,
\begin{align}
 \boxed{\PC[\mathcal A_{\bsig_6}(\bp)]=0.}
 \label{eq:c-invariance}
\end{align}
We require this equality at generic on-shell momenta for all external multiplet assignments and arbitrary gauge colors.
In particular, replacing scalars by graviphotons extends the condition to new processes at fixed helicities.
We make no assumption of continuous $\Rsym$-symmetry for the full six-point superamplitude.

For this family of amplitudes, the supersymmetry Ward identities and Bose symmetry give
\begin{align}
 \boxed{\Par\text{ invariance}\quad\Longrightarrow\quad
 \Cha\text{ invariance}\quad\Longrightarrow\quad
 \Rflip\text{ invariance}.}
 \label{eq:symmetry-chain}
\end{align}
Thus, $\Cha$ invariance is the only additional symmetry assumption in our bootstrap; $\Rflip$ invariance, which is responsible for eliminating regular contributions in the collinear limit, follows from it. The first two statements concern the components in~\eqref{eq:six-point-components}.
The last concerns the projection onto the Grassmann sector in which each flavor occurs three times.
In fact, $\Cha$ invariance forces this projected polynomial to be an $\mathrm{SU}(4)_{\Rsym}$ singlet, as shown in~\eqref{eq:su4-singlet}.
For the cancellation of regular terms we use only the signed exchange.
Neither arrow reverses in general.
If the combined operation $\Cha\Par$ is a symmetry, $\Cha$ and $\Par$ are equivalent on these components.

For meromorphic tree amplitudes this infrared assumption has a direct ultraviolet consequence.
At each mass the sum over intermediate states must reproduce the same residue for $S$ and $\overline S$.
Appendix~\ref{app:six-point-symmetries} derives these results, while Appendix~\ref{app:string-amplitudes} compares the sphere with string loops and geometric compactifications.

\section{Deriving the master equation}
\label{sec:master-derivation}

\begin{figure}[!htbp]
\centering
\definecolor{cutLeft}{HTML}{168AC2}
\definecolor{cutRight}{HTML}{E58324}
\begin{tikzpicture}[
  x=1cm,y=1cm,draw=black,text=black,
  external/.style={line width=.82pt,shorten >=5.1pt},
  overpass/.style={preaction={draw=white,line width=3.1pt}},
  amplitude/.style={circle,line width=.75pt,
    minimum size=8mm,inner sep=.7pt,font=\footnotesize},
  leg/.style={inner sep=0pt,font=\small},
  channel/.style={inner sep=0pt,font=\small}
]
\foreach \panel/\colpos/\rowpos/\xleft/\yleft/\legI/\legJ/\legK/\legL in {
  a/0/0/-.50/.44/1/2/4/5,
  b/1/0/-.69/0/2/4/1/5,
  c/2/0/-.50/-.44/4/5/1/2,
  d/0/1/-.69/0/1/4/2/5,
  e/1/1/-.69/0/1/5/2/4,
  f/2/1/-.69/0/2/5/1/4}{
  \begin{scope}[shift={({4.99*\colpos},{-3.78*\rowpos})}]
    \coordinate (E1) at ( 1.16, 1.17);
    \coordinate (E2) at (-1.16, 1.17);
    \coordinate (E3) at (-2.00, 0);
    \coordinate (E4) at (-1.16,-1.17);
    \coordinate (E5) at ( 1.16,-1.17);
    \coordinate (E6) at ( 2.00, 0);
    \coordinate (L) at (\xleft,\yleft);
    \coordinate (R) at ({-\xleft},{-\yleft});
    \foreach \ext in {\legK,\legL,6}{
      \draw[external,cutRight] (R)--(E\ext);
    }
    \foreach \ext in {\legI,\legJ,3}{
      \draw[external,cutLeft,overpass] (L)--(E\ext);
    }
    \draw[black!85,line width=.95pt] (L)--(R);
    \node[amplitude,draw=cutLeft,fill=cutLeft!8] at (L) {$\mathcal A_4$};
    \node[amplitude,draw=cutRight,fill=cutRight!8] at (R) {$\mathcal A_4$};
    \foreach \ext in {1,...,6}{
      \node[leg] at (E\ext) {$\mathbf{\ext}$};
    }
    \node[channel] at (0,-1.72) {\textbf{(\panel)}\enspace
      $\textcolor{cutLeft!78!black}{\legI\legJ3}\mid\textcolor{cutRight!76!black}{\legK\legL6}$};
  \end{scope}
}
\end{tikzpicture}
\caption{The six three-particle channels that go on shell in the collinear limit~\eqref{eq:collinear-limit}.
For $T\equiv ij3\mid kl6$, the blue and orange lines correspond to the external legs $ij3$ and $kl6$, respectively.
Each disk represents an on-shell four-point superamplitude, and the black line denotes the sum over all allowed massless intermediate states.}
\label{fig:collinear-cuts}
\end{figure}
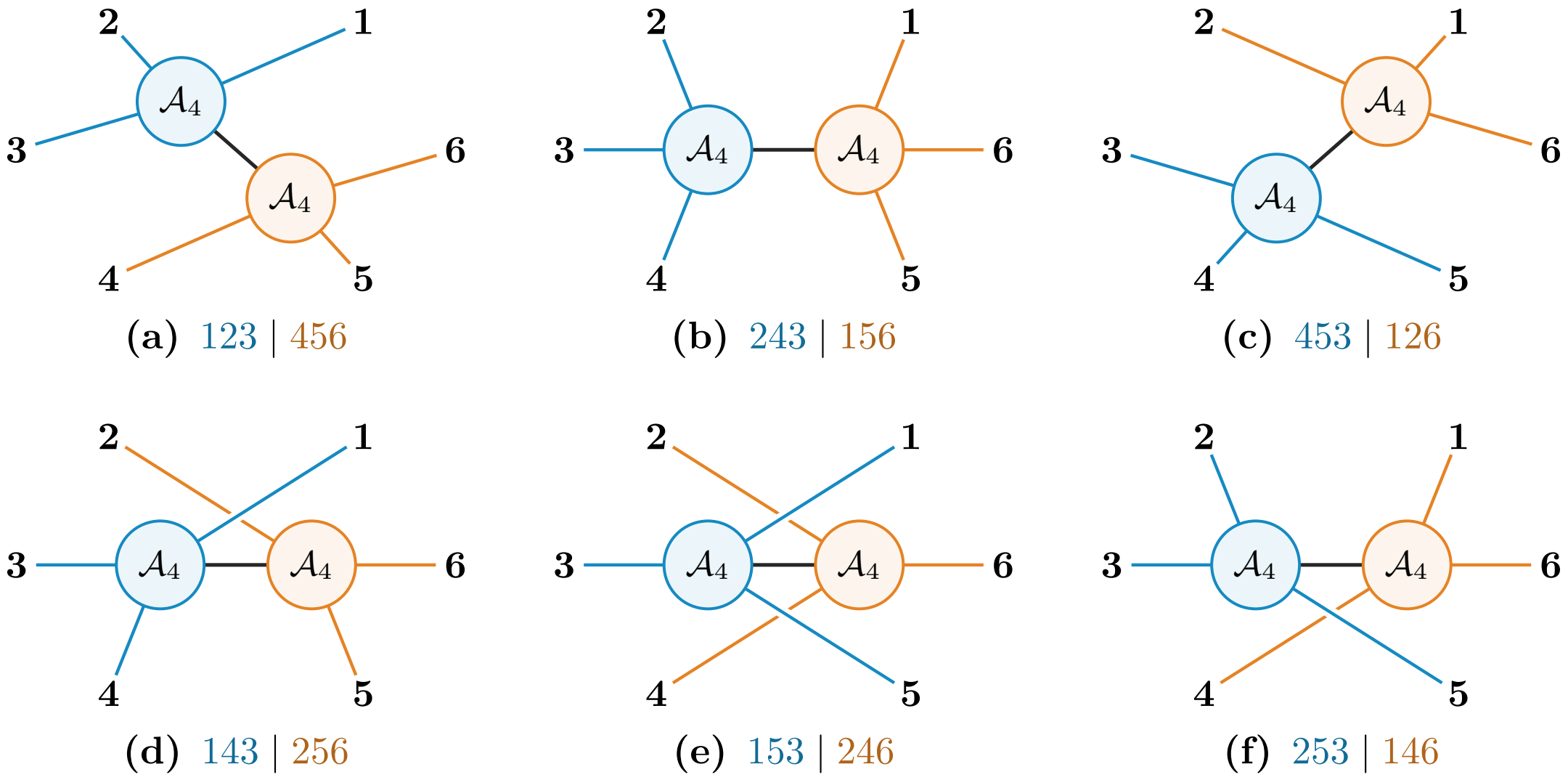

$\Cha$ invariance equates two six-point component amplitudes at generic on-shell momenta.
Massless factorization fixes their three-particle residues in terms of four-point amplitudes but leaves the contact terms undetermined.
To eliminate these contact terms, we exploit supersymmetry and $\Rflip$ invariance and evaluate the flavor projection $\PC$ in the following collinear limit~\cite{Huang:2026ghg},
\begin{align}
\boxed{\mathrm{coll}:\quad \langle36\rangle\sim[36]\to0,\qquad s_{123},s_{234},s_{345}\to0.}
\label{eq:collinear-limit}
\end{align}
At a generic point on this locus, the following six three-particle channels separating legs $3$ and $6$ go on shell,
\begin{align}
\mathcal I\equiv\{123\mid456,\;243\mid156,\;453\mid126,\;143\mid256,\;153\mid246,\;253\mid146\}.
\label{eq:on-shell-channels}
\end{align}
We orient each channel as $T\equiv ij3\mid kl6$, as shown in Figure~\ref{fig:collinear-cuts}.
Section~\ref{sec:regular-cancellation} shows that the projection annihilates regular $\Rflip$-invariant contributions.
In Section~\ref{sec:sewing} we isolate the finite contributions from the six channels in $\mathcal I$ and show why the possible $s_{36}$ pole does not enter the master equation~\eqref{eq:master}.

\subsection{The six-point NMHV sector}
\label{sec:six-point-nmhv}

Each flavor occurs on three legs in both $S$ and $\overline S$.
We therefore restrict the six-point amplitudes to the NMHV sector of multidegree $(3,3,3,3)$ probed by~\eqref{eq:c-invariance}.
Since $\delta^8(Q)$ supplies two powers of each flavor, the reduced superamplitude $\widehat{\mathcal A}_6$ is linear in the Grassmann variables of each flavor.
Here and below, we suppress the external multiplet labels
whenever they are clear from context.

\paragraph{Supersymmetry Ward identities.}
Since each $\bar Q^{\dot\alpha}{}_A$ acts only on the Grassmann
variables of flavor $A$, we can solve the supersymmetry Ward
identities independently for each flavor.
For a fixed flavor $A$, it suffices to consider the linear form
\begin{align}
\theta^A(v)\equiv\sum_{i=1}^6v_i\xi_i^A,\qquad v\in\mathbb C^6.
\end{align}
Let $\lambda$ and $\widetilde\lambda$ denote the $2\times6$ matrices whose columns are external spinors, both of rank two at generic kinematics.
Invariance under $\bar Q$ requires
\begin{align}
\bar Q^{\dot\alpha}{}_A\theta^A(v)\equiv\sum_{i=1}^6\widetilde\lambda_i^{\dot\alpha}\frac{\partial\theta^A(v)}{\partial\xi_i^A}=(\widetilde\lambda v)^{\dot\alpha}=0.
\end{align}
This restricts $v$ to the four-dimensional subspace $\ker\widetilde\lambda$.
Furthermore, since $\delta^2(Q^A)\propto Q^{1A}Q^{2A}$, the shift
\begin{align}
\theta^A(v+\lambda^{\mathsf T}w)=\theta^A(v)+w_\alpha\sum_{i=1}^6\lambda_i^\alpha\xi_i^A=\theta^A(v)+w_\alpha Q^{\alpha A}
\end{align}
leaves the full superamplitude unchanged for any $w\in\mathbb C^2$.
We may therefore identify $v\sim v+\lambda^{\mathsf T}w$.
Momentum conservation additionally implies
\begin{align}
\widetilde\lambda\lambda^{\mathsf T}=0
\quad\Longrightarrow\quad
\operatorname{im}\lambda^{\mathsf T}\subseteq\ker\widetilde\lambda.
\end{align}
Thus, the shift $v\to v+\lambda^{\mathsf T}w$ preserves the $\bar Q$ Ward identities.
The independent Grassmann directions for each flavor are therefore parametrized by the quotient space
\begin{align}
E\equiv\ker\widetilde\lambda/\operatorname{im}\lambda^{\mathsf T},\qquad \dim E=6-2-2=2.
\end{align}

Let $v^1,v^2\in\ker\widetilde\lambda$ represent a basis of $E$.
At multidegree $(1,1,1,1)$, each flavor $A$ contributes either $\theta^A(v^1)$ or $\theta^A(v^2)$.
The general solution of the Ward identities thus takes the form
\begin{align}
\widehat{\mathcal A}_6=C_{abcd}\,\theta^1(v^a)\theta^2(v^b)\theta^3(v^c)\theta^4(v^d),
\label{eq:nmhv-ward}
\end{align}
where $C_{abcd}$ carry the kinematic and color dependence and $a,b,c,d$ are summed over $\{1,2\}$.

\paragraph{Choice of a regular basis.}

To take the collinear limit~\eqref{eq:collinear-limit} of a regular contribution term by term in~\eqref{eq:nmhv-ward}, we need to choose a basis of $E$ that remains nondegenerate on this locus.
Otherwise, the coefficients $C_{abcd}$ may develop spurious poles even for regular amplitudes.

For any ordered triple $ijk$, we define $\nu_{ijk}\equiv[jk]e_i+[ki]e_j+[ij]e_k$ where $e_i$ denotes the $i$-th standard basis vector of $\mathbb C^6$.
The corresponding Grassmann linear form is
\begin{align}
\Gamma^A_{ijk}\equiv\theta^A(\nu_{ijk})=[jk]\xi_i^A+[ki]\xi_j^A+[ij]\xi_k^A.
\label{eq:grassmann-triple}
\end{align}
By the Schouten identity, $\widetilde\lambda\nu_{ijk}=0$, so each $\nu_{ijk}$ defines an element of $E$.
On the kinematic patch $\langle12\rangle[34]\ne0$, a convenient choice is $v^1\equiv\nu_{345}$ and $v^2\equiv\nu_{346}$.
For each flavor, the resulting change of Grassmann coordinates
\begin{align}
(\xi_1^A,\ldots,\xi_6^A)\longmapsto
\bigl(\underbrace{Q^{1A},Q^{2A}}_{\text{Saturated by }\delta^8(Q)},
\underbrace{\xi_3^A,\xi_4^A}_{\text{Eliminated by }\bar Q\text{ invariance}},\,
\underbrace{\Gamma^A_{345},\Gamma^A_{346}}_{\text{Remaining variables}}\bigr)
\end{align}
has determinant $\langle12\rangle[34]^2$, which is generically nonzero on~\eqref{eq:collinear-limit}.
Thus $\nu_{345}$ and $\nu_{346}$ form a regular basis of $E$, and extracting the coefficients $C_{abcd}$ introduces no spurious singularities in the collinear limit.

\subsection{Discrete symmetries and flavor projection}

We now express the two symmetry conditions in terms of the Ward coefficients $C_{abcd}$ in~\eqref{eq:nmhv-ward}.
Under the signed flavor exchange $\Rflip$, the sign flip of
$\theta^1$ compensates for the Grassmann sign arising from
interchanging $\theta^3$ and $\theta^4$.
Since $\delta^8(Q)$ is invariant, $\Rflip$ invariance simply
requires
\begin{align}
\boxed{C_{abcd}=C_{abdc}.}
\label{eq:r-flip}
\end{align}

To implement $\Cha$ invariance, we first restore $\delta^8(Q)$
and extract the two components $S$ and $\overline S$ entering
the flavor projection $\PC$.
For each flavor $A$, we have
\begin{align}
\delta^2(Q^A)\theta^A(v)
=\sum_{i<j<k}d_{ijk}(v)\xi_i^A\xi_j^A\xi_k^A,
\end{align}
where
\begin{align}
d_{ijk}(v)
&\equiv\langle ij\rangle v_k+\langle jk\rangle v_i
+\langle ki\rangle v_j.
\label{eq:flavor-minor}
\end{align}
Note that  $d_{ijk}(v)$
is invariant under the shift $v\to v+\lambda^{\mathsf T}w$,
and hence defines a linear function on $E$.

For a given component, the three external legs carrying flavor $A$
determine which $d_{ijk}$ appears.
For instance, in the configuration
$S=(12,13,14,23,34,24)$, flavor $1$ occurs on legs $1,2,3$,
flavor $2$ on legs $1,4,6$, and similarly for the remaining
two flavors.
Grouping the Grassmann variables by flavor introduces no
additional sign for either $S$ or $\overline S$.
The corresponding components of
$\delta^8(Q)\theta^1(v^a)\theta^2(v^b)
\theta^3(v^c)\theta^4(v^d)$ are therefore
\begin{align}
F_S(v^a,v^b,v^c,v^d)
&=d_{123}(v^a)d_{146}(v^b)d_{245}(v^c)d_{356}(v^d),
\nonumber\\
F_{\overline S}(v^a,v^b,v^c,v^d)
&=d_{456}(v^a)d_{235}(v^b)d_{136}(v^c)d_{124}(v^d).
\label{eq:flavor-products}
\end{align}
The $\Cha$ invariance condition
\eqref{eq:c-invariance} thus becomes
\begin{align}
\PC(\widehat{\mathcal A}_6)
&=\mathcal A_{\bsig_6}[\overline S]
-\mathcal A_{\bsig_6}[S]\nonumber\\
&=C_{abcd}\bigl[
F_{\overline S}(v^a,v^b,v^c,v^d)
-F_S(v^a,v^b,v^c,v^d)\bigr]=0.
\label{eq:c-projection}
\end{align}
Since $\Cha$ leaves the gauge indices unchanged, this condition
holds separately for the coefficient
$\widehat{\mathcal A}_{6,\ColC}$
of each independent color tensor $\ColC$.

\subsection{Cancellation of regular contributions}
\label{sec:regular-cancellation}

The key observation is that, on the collinear configuration
\eqref{eq:collinear-limit}, flavor complementation
$S\to\overline S$ induced by $\Cha$ has the same effect on
the selected components as the exchange $v^c\leftrightarrow v^d$
induced by $\Rflip$,
\begin{align}
\boxed{
F_{\overline S}(v^a,v^b,v^c,v^d)
=F_S(v^a,v^b,v^d,v^c).
}
\label{eq:collinear-swap}
\end{align}

To establish this identity, recall that each $d_{ijk}$ is a
linear function on the two-dimensional space $E$.
Thus, two such functions are proportional whenever they vanish
on the same nonzero vector in $E$.
For complementary triples $ijk$ and $lmn$, we have
\begin{align}
d_{ijk}(\nu_{ijk})=s_{ijk},\qquad
d_{lmn}(\nu_{ijk})=0.
\end{align}
Since $s_{123}=s_{235}=0$ on the collinear configuration,
it follows that $d_{456}\propto d_{123}$ and
$d_{235}\propto d_{146}$.

Furthermore, since $\widetilde\lambda_3=\widetilde\lambda_6$,
the vector $e_3-e_6$ belongs to $\ker\widetilde\lambda$ and
is annihilated by both $d_{124}$ and $d_{245}$.
Similarly, $\lambda_3=\lambda_6$ implies that both $d_{136}(v)$
and $d_{356}(v)$ are proportional to $v_6-v_3$.
Altogether, we obtain
\begin{align}
d_{456}\propto d_{123},\qquad
d_{235}\propto d_{146},\qquad
d_{136}\propto d_{356},\qquad
d_{124}\propto d_{245}.
\end{align}
Substituting these relations into~\eqref{eq:flavor-products} gives
\begin{align}
F_{\overline S}(v^a,v^b,v^c,v^d)
=\mathcal C\,F_S(v^a,v^b,v^d,v^c),
\end{align}
where $\mathcal C$ is the product of the four proportionality
factors.

To fix $\mathcal C$, it suffices to consider $a=b=c=d=1$.
Recall that $v^1=\nu_{345}$, for which
$d_{345}(v^1)=s_{345}=0$ and $d_{126}(v^1)=0$.
The Pl\"ucker relations following from the determinant
representation~\eqref{eq:flavor-minor} then imply,
suppressing the common argument $v^1$,
\begin{align}
d_{123}d_{146}-d_{124}d_{136}
&=-d_{126}d_{134}=0,\nonumber\\
d_{245}d_{356}-d_{235}d_{456}
&=d_{256}d_{345}=0.
\end{align}
Multiplying the two equalities gives
$F_S(v^1,v^1,v^1,v^1)=F_{\overline S}(v^1,v^1,v^1,v^1)$.
Since this common value is generically nonzero, we conclude
that $\mathcal C=1$, proving~\eqref{eq:collinear-swap}.

For any regular Ward solution, the coefficients $C_{abcd}$
remain finite in the collinear limit by our choice of basis.
We may therefore apply~\eqref{eq:collinear-swap}
term by term in~\eqref{eq:c-projection}, yielding
\begin{align}
\left.\PC(\widehat{\mathcal A}_6)\right|_{\mathrm{coll}}
=\left.(C_{abdc}-C_{abcd})
F_S(v^a,v^b,v^c,v^d)\right|_{\mathrm{coll}}.
\end{align}
The right-hand side vanishes by $\Rflip$ invariance
\eqref{eq:r-flip}.
Equivalently, on the space of regular NMHV Ward solutions,
\begin{align}
\boxed{\left.\PC\circ(1+\Rflip)\right|_{\mathrm{coll}}=0.}
\label{eq:regular-kernel}
\end{align}
The cancellation thus requires only $\Rflip$ invariance, independently of $\Cha$ invariance.

\subsection{Sewing and the master equation}
\label{sec:sewing}

For each $T\in\mathcal I$, massless factorization gives a pole term $\mathcal U_T\mathcal R_T/s_T$.
Sewing the two supermomentum delta functions determines the Grassmann dependence of $\mathcal U_T$, while $\mathcal R_T$ contains the remaining bosonic four-point data.
Although $\PC(\mathcal U_T)$ vanishes in the collinear limit by~\eqref{eq:regular-kernel}, so does $s_T$.
Their ratio can therefore contribute a finite term to the projection.

\paragraph{Supersymmetric sewing.}

For each channel $T=ij3\mid kl6\in\mathcal I$, we adopt the notation
\begin{align}
p_T\equiv p_i+p_j+p_3,\qquad s_T\equiv-p_T^2,\qquad \nu_T\equiv\nu_{ij3},\qquad \Gamma_T^A\equiv\Gamma_{ij3}^A.
\end{align}
We denote the external supercharges on the two sides of the cut by $Q_{\mathrm L}\equiv Q_{ij3}$ and $Q_{\mathrm R}\equiv Q_{kl6}$.
On the cut $s_T=0$, the six-point amplitude factorizes into two four-point superamplitudes $\mathcal A_{\mathrm L}$ and $\mathcal A_{\mathrm R}$.
With the convention $(\lambda_{-T},\widetilde\lambda_{-T},\xi_{-T})=(-\lambda_T,\widetilde\lambda_T,\xi_T)$, the sum over intermediate states within each supermultiplet gives
\begin{align}
\int\dd^4\xi_T\,\mathcal A_{\mathrm L}\mathcal A_{\mathrm R}
&=\widehat{\mathcal A}_{\mathrm L}\widehat{\mathcal A}_{\mathrm R}
\int\dd^4\xi_T\,\delta^8(Q_{\mathrm L}-\lambda_T\xi_T)\,\delta^8(Q_{\mathrm R}+\lambda_T\xi_T)\nonumber\\
&=\delta^8(Q)\widehat{\mathcal A}_{\mathrm L}\widehat{\mathcal A}_{\mathrm R}\prod_{A=1}^4\langle T\,Q_{\mathrm L}^A\rangle,
\end{align}
where in the last step we used $Q_{\mathrm L}+Q_{\mathrm R}=Q$ to extract the overall supermomentum delta function before performing the Grassmann integral.
Momentum conservation on the cut implies $\sum_{r\in\{i,j,3\}}\langle Tr\rangle\widetilde\lambda_r=0$, so that
\begin{align}
\langle T\,Q_{\mathrm L}^A\rangle=\langle Ti\rangle\xi_i^A+\langle Tj\rangle\xi_j^A+\langle T3\rangle\xi_3^A
=\frac{\langle T3\rangle}{[ij]}\Gamma_T^A.
\end{align}

To treat the gauge, mixed and pure-gravity amplitudes on the
same footing, we extract a common factor of $\omega^2$ from
each four-point amplitude, irrespective of its external
multiplet assignment.
For four gauge multiplets, this removes the entire little-group
dependence, whereas for mixed and pure-gravity amplitudes,
the remaining spinor dependence is retained in $\mathcal R_T$.
This choice allows us to define a universal Grassmann numerator
$\mathcal U_T$ for all sectors.

Absorbing the factors
$\omega_{\mathrm L}^2=[ij]^2/\langle T3\rangle^2$ and
$\omega_{\mathrm R}^2=[kl]^2/\langle T6\rangle^2$
into the Grassmann numerator and summing over all intermediate
massless supermultiplets, we obtain
\begin{align}
\mathcal U_T&\equiv\omega_{\mathrm L}^2\omega_{\mathrm R}^2\prod_{A=1}^4\langle T\,Q_{\mathrm L}^A\rangle
=\rho_T\prod_{A=1}^4\Gamma_T^A,\qquad
\rho_T\equiv\left(\frac{[kl]\langle T3\rangle}{[ij]\langle T6\rangle}\right)^2,
\\
\mathcal R_T&\equiv\left.\frac{1}{\omega_{\mathrm L}^2\omega_{\mathrm R}^2}
\sum_{\mathcal J,\mathcal K}\Omega^{\mathcal J\mathcal K}
\widehat{\mathcal A}_{\mathrm L,\mathcal J}\widehat{\mathcal A}_{\mathrm R,\mathcal K}\right|_{s_T=0}.
\label{eq:sewn-residue}
\end{align}
Here $\mathcal J,\mathcal K$ label the internal supermultiplets,
including their gauge indices, and $\Omega^{\mathcal J\mathcal K}$
denotes the CPT pairing, which contracts the adjoint indices for
gauge exchange and pairs $\SFG^\tau$ with $\SFG^{-\tau}$ for
gravitational exchange.

\paragraph{Vanishing of the projected remainder.}

We now subtract the six three-particle poles in~\eqref{eq:on-shell-channels} from the selected sector.
Denoting the coefficient of each independent color tensor $\ColC$ in $\mathcal R_T$ by $\mathcal R_{T,\ColC}$, with $\ColC\equiv1$ for pure gravity, we write
\footnote{We implicitly extend $\rho_T$ and $\mathcal R_{T,\ColC}$ away from the cut by arbitrary regular continuations preserving their little-group weights.
Since any two such continuations differ by a multiple of $s_T$, the resulting ambiguity is a regular $\Rflip$-invariant Ward solution annihilated by~\eqref{eq:regular-kernel} in the collinear limit.}
\begin{align}
\widehat{\mathcal A}_{6,\ColC}
=\sum_{T\in\mathcal I}\frac{\mathcal U_T}{s_T}\mathcal R_{T,\ColC}
+\widehat{\mathcal A}_{6,\ColC;\mathrm{rem}}.
\label{eq:pole-split}
\end{align}
Since $\bar Q$ annihilates each $\Gamma_T^A$ and all four
flavors share the same argument $\nu_T$, both the pole terms
and the remainder satisfy the supersymmetry Ward identities
and are $\Rflip$ invariant.

The only remaining potential singularity on
\eqref{eq:collinear-limit} is the two-particle pole at $s_{36}=0$.
For six external gauge multiplets, the color projections
chosen in Section~\ref{sec:gauge} exclude this pole.
For mixed and pure-gravity amplitudes, we always choose leg $6$
to belong to a gravity multiplet, thereby excluding the
Yang--Mills cubic vertex.
As reviewed in Appendix~\ref{app:spinor-factors}, all remaining
cubic amplitudes have net spinor-bracket degree at least two.
Thus, in the collinear limit
$\langle36\rangle\sim[36]\sim\epsilon\to0$, their quadratic
suppression compensates for the propagator
$1/s_{36}\sim\epsilon^{-2}$, while the five-point amplitude
remains regular.
\footnote{On the two branches $[36]=0$ and $\langle36\rangle=0$,
the residue vanishes as $O(\langle36\rangle^2)$ and
$O([36]^2)$, respectively.
Hence the Taylor expansion of the regular numerator
$s_{36}\widehat{\mathcal A}_{6,\ColC;\mathrm{rem}}$
contains no constant or linear terms in these two brackets.}

The remainder therefore has bounded coefficients in the
regular Ward basis constructed in
Section~\ref{sec:six-point-nmhv}.
Applying~\eqref{eq:regular-kernel} to each basis element gives
\begin{align}
\left.\PC\!\left(\widehat{\mathcal A}_{6,\ColC;\mathrm{rem}}
\right)\right|_{\mathrm{coll}}=0.
\end{align}

\paragraph{Collinear projection.}

It remains to evaluate the flavor projection of each pole term
in~\eqref{eq:pole-split},
\begin{align}
\PC\!\left(\frac{\mathcal U_T}{s_T}\mathcal R_{T,\ColC}\right)
&=\frac{\PC(\mathcal U_T)}{s_T}\mathcal R_{T,\ColC}
=\frac{\rho_T}{s_T}
\PC\!\left(\prod_{A=1}^4\Gamma_T^A\right)
\mathcal R_{T,\ColC}.
\end{align}
Consider first the $123\mid456$ channel at generic
momenta. Setting $v=\nu_{123}$ in~\eqref{eq:flavor-products},
we have $d_{456}(v)=0$ and $d_{123}(v)=s_{123}$, giving
\begin{align}
\PC\!\left(\prod_{A=1}^4\Gamma^A_{123}\right)
&=F_{\overline S}(v,v,v,v)-F_S(v,v,v,v)\nonumber\\
&=-d_{123}(v)d_{146}(v)d_{245}(v)d_{356}(v)\nonumber\\
&=s_{123}[12][13][23]
\langle45\rangle\langle46\rangle\langle56\rangle.
\end{align}
Although the flavor assignment in~\eqref{eq:flavor-products}
singles out a particular ordering of the external legs,
the combination $F_{\overline S}(v,v,v,v)-F_S(v,v,v,v)$
is in fact totally antisymmetric under permutations of the
six legs for arbitrary $v$.
\footnote{Suppressing the common argument $v$, denote
$P\equiv d_{456}d_{235}d_{136}d_{124}
-d_{123}d_{146}d_{245}d_{356}$.
A cyclic shift of the ordering $(4,5,6,3,1,2)$ exchanges
the two terms and hence reverses the sign of $P$.
Furthermore, applying the Schouten identity to the determinants
in~\eqref{eq:flavor-minor}, we find
\begin{align*}
P+P_{1\leftrightarrow2}
={}&d_{456}d_{124}
\underbrace{(d_{235}d_{136}-d_{135}d_{236})}
_{-d_{123}d_{356}}+d_{123}d_{356}
\underbrace{(d_{246}d_{145}-d_{146}d_{245})}
_{d_{124}d_{456}}=0.
\end{align*}
Since these two permutations generate $S_6$, total
antisymmetry follows.}
The remaining channels therefore follow by relabeling, yielding
\begin{align}
\PC\!\left(\prod_{A=1}^4\Gamma_T^A\right)
=\operatorname{sgn}(\pi_T)\,s_T
[ij][i3][j3]\langle kl\rangle\langle k6\rangle\langle l6\rangle,
\label{eq:cut-projection}
\end{align}
where $\pi_T\in S_6$ is the permutation
$(1,2,3,4,5,6)\mapsto(i,j,3,k,l,6)$.

The explicit factor $s_T$ in~\eqref{eq:cut-projection} cancels the propagator, allowing us to impose the collinear conditions $\lambda_6=\lambda_3$, $\rho_T=[kl]^2/[ij]^2$ and $s_{kl}=-s_{ij}$ directly.
We thus obtain
\begin{align}
\left.\frac{\PC(\mathcal U_T)}{s_T}\right|_{\mathrm{coll}}
&=-\operatorname{sgn}(\pi_T)\,s_{ij}
\frac{[i3][j3][kl]\langle3k\rangle\langle3l\rangle}{[ij]}=-\operatorname{sgn}(\pi_T)\frac{\KinEps_{ij3k}}{2}s_{ij}
=-\frac{\KinEps_{1234}}{2}s_{ij},
\label{eq:cut-weight}
\end{align}
where we used momentum conservation and the Schouten identity to introduce the parity-odd invariant $\KinEps_{abcd}\equiv[ab]\langle bc\rangle[cd]\langle da\rangle-\langle ab\rangle[bc]\langle cd\rangle[da]$.
The last equality follows from the total antisymmetry of $\KinEps_{abcd}$ and $p_1+p_2+p_4+p_5=-2p_3$.

Finally, we apply $\Cha$ invariance~\eqref{eq:c-projection} to~\eqref{eq:pole-split} and take the collinear limit.
Cancelling the common factor $-\KinEps_{1234}/2$, we arrive at the closed quadratic master equation for the four-point amplitudes,
\begin{align}
\boxed{\left.\sum_{T\in\mathcal I}w_T\,\mathcal R_{T,\ColC}
\right|_{\mathrm{coll}}=0,\qquad w_T\equiv s_{ij}}.
\label{eq:master}
\end{align}
The weights $w_T$ are the same for pure-gauge, mixed and pure-gravity amplitudes.
All dependence on external multiplets and color structures resides in $\mathcal R_{T,\ColC}$.

\section{Solving the master equation}
\label{sec:master-solution}

We solve~\eqref{eq:master} first for the gauge amplitudes and then for the mixed and pure-gravity amplitudes, using only the local analyticity assumed in Section~\ref{sec:conventions}.

To parametrize the collinear kinematics~\eqref{eq:collinear-limit}, we introduce
\begin{align}
x_1\equiv s_{23}=s_{26},\quad x_2\equiv s_{34}=s_{46},\quad x_3\equiv s_{56}=s_{35},\quad x_4\equiv s_{13}=s_{16}.
\end{align}
Since $s_{36}=0$, momentum conservation gives
\begin{align}
x_1+x_2+x_3+x_4=0.
\end{align}
To see that $x_1,x_2,x_3$ can be varied independently, we give an explicit spinor parametrization of~\eqref{eq:collinear-limit},
\begin{align}
\lambda=
\begin{pmatrix}
1 & \eta & 1 & 1 & 1 & 1\\
\eta & -x_2x_3 & 0 & x_2 & -x_3 & 0
\end{pmatrix},\quad 
\widetilde\lambda=
\begin{pmatrix}
\dfrac{x_2(x_3-\eta)}{\eta^2+x_2x_3}
&\dfrac{x_2+\eta}{\eta^2+x_2x_3}
&-1&1&0&-1\\[10pt]
\dfrac{x_3(x_2+\eta)}{\eta^2+x_2x_3}
&\dfrac{\eta-x_3}{\eta^2+x_2x_3}
&-1&0&1&-1
\end{pmatrix},
\label{eq:collinear-spinors}
\end{align}
where $\eta\equiv\pm\sqrt{x_2x_3x_4/x_1}$. These spinors satisfy momentum conservation and realize the prescribed Mandelstam invariants for arbitrary generic values of $x_1,x_2,x_3$.
Throughout this section, we work at generic kinematics with $x_1x_2x_3x_4(x_1+x_2)(x_1+x_3)(x_2+x_3)\ne0$.

The two signs of $\eta$ correspond to the two momentum
orientations at fixed Mandelstam invariants.
Indeed, the parity-odd invariant defined below
\eqref{eq:cut-weight} evaluates to
\begin{align}
\KinEps_{1234}=2x_1\eta,\qquad
\KinEps_{1234}^2=4x_1x_2x_3x_4.
\label{eq:epsilon-square}
\end{align}

The ten three-particle channels and their corresponding
Mandelstam invariants on the collinear configuration
\eqref{eq:collinear-limit} are summarized below, together
with the channel weights entering the master
equation~\eqref{eq:master},
\begin{align}
\paperarraystyle
\begin{array}{@{}cccc@{}}
\toprule
T & \text{Partition} & s_T & w_T \\ 
\midrule
123 & 123\mid456 & 0 & s_{12}=x_2+x_3 \\
345 & 453\mid126 & 0 & s_{45}=x_1+x_4 \\[3pt]
134 & 143\mid256 & 0 & s_{14}=x_1+x_3 \\
146 & 253\mid146 & 0 & s_{25}=x_2+x_4 \\[3pt]
135 & 153\mid246 & 0 & s_{15}=x_1+x_2 \\
234 & 243\mid156 & 0 & s_{24}=x_3+x_4 \\
\midrule
136 & 136\mid245 & 2x_4 & - \\
236 & 236\mid145 & 2x_1 & - \\
346 & 346\mid125 & 2x_2 & - \\
356 & 356\mid124 & 2x_3 & - \\
\bottomrule
\end{array}
\label{eq:channel-weights}
\end{align}
The six on-shell channels come in pairs related by
$3\leftrightarrow6$, with opposite weights $s_{ij}=-s_{kl}$.
The remaining four channels, in which legs $3$ and $6$ lie
on the same side of the partition, are generically off shell.

\subsection{Gauge amplitudes}
\label{sec:gauge}

For six external gauge multiplets, we focus on the following
two color structures,
\begin{align}
\ColC_D&\equiv\tr(12)\tr(34)\tr(56),\qquad
\ColC_M\equiv\tr(13)\tr(2456).
\label{eq:trace-projections}
\end{align}
For $N\geq6$, their coefficients can be independently extracted in the vector-trace decomposition.
Within this decomposition the two projections require only the six-gauge-scalar condition.
For smaller $N$, additional trace identities obstruct these projections.\footnote{For $N<6$, an antisymmetric $N\times N$ matrix $\ColFont{X}$ has at most two pairs of nonzero eigenvalues and hence satisfies
\begin{align}
\tr\ColFont{X}^6-\frac34\tr\ColFont{X}^2\tr\ColFont{X}^4+\frac18(\tr\ColFont{X}^2)^3=0.
\nonumber
\end{align}
Polarizing this identity gives a linear relation in which $\ColC_D$ and $\ColC_M$ occur in the ratio $1:-2$.}
An alternative derivation valid for general semisimple gauge algebras is given in Appendix~\ref{app:semisimple}.
Both projections exclude the $s_{36}$ pole, since legs $3$
and $6$ belong to different traces.
Indeed, factorization in this channel necessarily places them
in the same trace, either through the commutator
$[\ColT^{a_3},\ColT^{a_6}]$ for gauge exchange or through
$\tr(36)$ for gravity exchange. 

\noindent\textbf{Gauge master equations}

For the projections~\eqref{eq:trace-projections}, only gauge exchange contributes across the cut, since gravity exchange produces the color structure $\tr(abc)\tr(def)$ for $T=abc\mid def$. Denoting the internal gauge leg by $m$, we order the external legs such that the left amplitude carries the double-trace structure $\tr(ab)\tr(cm)$.
Using $\tr(cm)=\delta^{a_c a_m}$, we obtain the two relevant color contractions
\begin{align}
\sum_{a_m}\tr(ab)\tr(cm)\tr(md)\tr(ef)&=\tr(ab)\tr(cd)\tr(ef),\nonumber\\
\sum_{a_m}\tr(ab)\tr(cm)\tr(mdef)&=\tr(ab)\tr(cdef).
\end{align}
The corresponding sewing diagrams are shown below
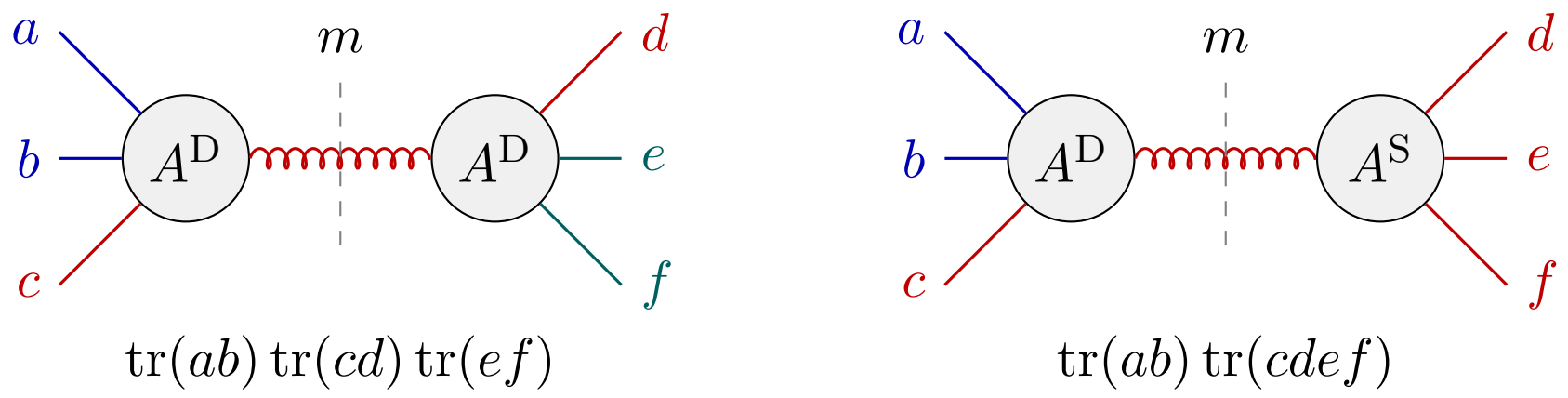
\footnote{Throughout this section, gauge legs belonging to the same color trace are drawn in the same color, while gravity multiplets are represented by black double wavy lines.}
\begin{center}
\begin{tikzpicture}[
  blob/.style={circle,draw,fill=black!6,minimum size=9mm,inner sep=0pt},
  pair/.style={blue!70!black,semithick},
  joined/.style={red!75!black,semithick},
  last/.style={teal!75!black,semithick}]
\foreach \x/\type in {0/0,6.3/1}{
  \begin{scope}[xshift=\x cm]
    \node[blob] (L) at (-1.1,0) {$A^{\DT}$};
    \node[blob] (R) at (1.1,0) {$\ifnum\type=0 A^{\DT}\else A^{\ST}\fi$};
    \draw[pair] (L)--(-2,.9) node[left] {$a$};
    \draw[pair] (L)--(-2,0) node[left] {$b$};
    \draw[joined] (L)--(-2,-.9) node[left] {$c$};
    \draw[joined,decorate,decoration={coil,aspect=.55,segment length=3.6pt,amplitude=2pt}]
      (L.east)--(R.west);
    \draw[dashed,gray] (0,-.62)--(0,.62);
    \node[above] at (0,.62) {$m$};
    \draw[joined] (R)--(2,.9) node[right] {$d$};
    \ifnum\type=0
      \draw[last] (R)--(2,0) node[right] {$e$};
      \draw[last] (R)--(2,-.9) node[right] {$f$};
      \node at (0,-1.45) {$\tr(ab)\tr(cd)\tr(ef)$};
    \else
      \draw[joined] (R)--(2,0) node[right] {$e$};
      \draw[joined] (R)--(2,-.9) node[right] {$f$};
      \node at (0,-1.45) {$\tr(ab)\tr(cdef)$};
    \fi
  \end{scope}}
\end{tikzpicture}
\end{center}
Applying~\eqref{eq:gauge-traces} on both sides of the cut, we obtain
\begin{align}
&\mathcal R_{T,\tr(ab)\tr(cd)\tr(ef)}
=g_{\DT}^4 A^{\DT}(s_{ab},s_{bc})A^{\DT}(s_{ef},s_{de}),\nonumber\\
&~\mathcal R_{T,\tr(ab)\tr(cdef)}
=g_{\DT}^2g_{\ST}^2 A^{\DT}(s_{ab},s_{bc})A^{\ST}(s_{ef},s_{de}).
\end{align}
For $\ColC_D$, the cut must leave one intact pair on each side, whereas for $\ColC_M$, it must preserve $\tr(13)$.
The contributing channels and the corresponding four-point functions are summarized below:
\begin{align}
\paperarraystyle
\begin{array}{@{}cccccc@{}}
\toprule
\multicolumn{6}{c}{\widehat{\mathcal A}_{000000}\qquad\qquad \text{\textbf{Prefactors}}\quad \ColC_D:\;\dfrac{g_{\DT}^4}{x_2x_3}\qquad \ColC_M:\;\dfrac{g_{\DT}^2g_{\ST}^2}{x_1x_3x_4}}\\[5pt]
\midrule
\ColC & T & w_T=s_{ij} & B_{\mathrm L} & B_{\mathrm R} & \text{\textbf{Coefficient}}\\
\midrule
\multirow{4}{*}{$\ColC_D$}
& 123\mid456 & x_2+x_3 & \DT[2+3,1] & \DT[3,2] & x_2\\
& 453\mid126 & x_1+x_4 & \DT[2,3] & \DT[2+3,1] & -x_3\\
& 143\mid256 & x_1+x_3 & \DT[2,1+3] & \DT[3,1] & x_1+x_3\\
& 243\mid156 & x_3+x_4 & \DT[2,1] & \DT[3,1+2] & x_3+x_4\\
\midrule
\multirow{3}{*}{$\ColC_M$}
& 123\mid456 & x_2+x_3 & \DT[4,1] & \ST[3,1+4] & -x_1\\
& 143\mid256 & x_1+x_3 & \DT[4,2] & \ST[1,3] & x_1+x_3\\
& 153\mid246 & x_1+x_2 & \DT[4,3] & \ST[1,3+4] & -x_3\\
\bottomrule
\end{array}
\label{eq:gauge-cuts}
\end{align}
Here we use the shorthand $\DT[i,j]\equiv B^{\DT}(x_i,x_j)$, $\ST[i,j]\equiv B^{\ST}(x_i,x_j)$ and $(\bsig_4)[i,j]\equiv B_{\bsig_4}(x_i,x_j)$ in the channel tables.
Sums of indices denote sums of Mandelstam variables, e.g., $\DT[2+3,1]\equiv B^{\DT}(x_2+x_3,x_1)$.
The same convention applies to the ratios $\bar{B}$ introduced below.
Summing the contributions to $\ColC_D$ in~\eqref{eq:gauge-cuts} gives
\begin{align}
\boxed{\begin{gathered}
\widehat{\mathcal A}_{000000},\qquad \ColC=\tr(12)\tr(34)\tr(56):\\[5pt]
\begin{aligned}
0={}&B^{\DT}(x_2+x_3,x_1)\bigl[x_2B^{\DT}(x_3,x_2)-x_3B^{\DT}(x_2,x_3)\bigr]\\
&+(x_1+x_3)B^{\DT}(x_2,x_1+x_3)B^{\DT}(x_3,x_1)\\
&+(x_3+x_4)B^{\DT}(x_3,x_1+x_2)B^{\DT}(x_2,x_1).
\end{aligned}
\end{gathered}}
\label{eq:dt-dt-master}
\end{align}
The $\ColC_M$ projection gives
\begin{align}
\boxed{\begin{gathered}
\widehat{\mathcal A}_{000000},\qquad \ColC=\tr(13)\tr(2456):\\[5pt]
\begin{aligned}
(x_1+x_3)B^{\DT}(x_4,x_2)B^{\ST}(x_1,x_3)&=x_1B^{\DT}(x_4,x_1)B^{\ST}(x_3,x_1+x_4)\\
&\quad+x_3B^{\DT}(x_4,x_3)B^{\ST}(x_1,x_3+x_4).
\end{aligned}
\end{gathered}}
\label{eq:dt-st-master}
\end{align}

\noindent\textbf{Solution for double-trace function $B^{\DT}$}

We first solve the double-trace master equation by relating its general kinematics to boundary data.
At fixed $x_1,x_2$, the constraint $x_1+x_2+x_3+x_4=0$ keeps $x_3+x_4$ constant as $x_3$ varies.
Differentiating~\eqref{eq:dt-dt-master} with respect to $x_3$, setting $x_3=0$, and renaming $x_2\equiv s$, $x_1\equiv t$ gives
\begin{align}
(s\partial_s+t\partial_t)\log\!B^{\DT}(s,t)&=(s+t)\partial_1B^{\DT}(0,s+t)-s\partial_1B^{\DT}(0,s)-t\partial_1B^{\DT}(0,t)+B^{\DT}(s,0)-1,
\label{eq:dt-scaling}
\end{align}
where we have used $B^{\DT}(0,t)=1$, and $\partial_1$ denotes differentiation with respect to the first argument.
Since $B^{\DT}(0,0)=1$, we use the local analytic branch of $\log B^{\DT}$ that vanishes at the origin.

We first determine the boundary factor by setting $t=0$.
The terms involving $\partial_1B^{\DT}$ cancel, leaving $s(\mathrm d/\mathrm ds)B^{\DT}(s,0)=B^{\DT}(s,0)\bigl[B^{\DT}(s,0)-1\bigr]$.
Its reciprocal satisfies $s(\mathrm d/\mathrm ds)\bigl[B^{\DT}(s,0)^{-1}\bigr]=B^{\DT}(s,0)^{-1}-1$, so its Taylor series contains only a constant and a linear term.
With $B^{\DT}(0,0)=1$, this determines
\begin{align}
B^{\DT}(s,0)&=\frac{1}{1+a_{0,0}^{\DT} s},\qquad -\partial_1B^{\DT}(0,0)=a_{0,0}^{\DT}.
\label{eq:dt-forward}
\end{align}
From now on, we denote the constant term of $\bar{A}^{\DT}(s,t)$ in~\eqref{eq:gauge-eft} by $\beta\equiv a_{0,0}^{\DT}$.

With the boundary factor fixed, we return to~\eqref{eq:dt-scaling} to reconstruct the dependence on both arguments.
Defining $\widehat B^{\DT}(s,t)\equiv(1+\beta s)B^{\DT}(s,t)$, we obtain from~\eqref{eq:gauge-functions}
\begin{align}
\partial_1\widehat B^{\DT}(0,t)=-\sum_{k\geq1}a_{2k,2k}^{\DT}t^{2k}.
\end{align}
Substituting these data and~\eqref{eq:dt-forward} into~\eqref{eq:dt-scaling} gives
\begin{align}
(s\partial_s+t\partial_t)\log\widehat B^{\DT}(s,t)&=\sum_{k\geq1}a_{2k,2k}^{\DT}\bigl[s^{2k+1}+t^{2k+1}-(s+t)^{2k+1}\bigr].
\end{align}
Each term on the right-hand side is homogeneous of degree $2k+1$ in $s$ and $t$.
By Euler's theorem, the operator $s\partial_s+t\partial_t$ acts on each such term by multiplication by $2k+1$.
We can therefore solve the equation order by order, with the constant term fixed by $\log\widehat B^{\DT}(0,0)=0$, obtaining
\begin{align}
&F(s)\equiv\sum_{k\geq1}\frac{a_{2k,2k}^{\DT}}{2k+1}s^{2k+1},~~~\widehat B^{\DT}(s,t)=\exp\bigl[F(s)+F(t)-F(s+t)\bigr] \label{eq:dressing-generator}.
\end{align}
The series for $F$ converges near the origin because the forward Taylor series does.
Together with the rational prefactor, this reconstructs the full double-trace function from $\beta$ and its diagonal forward coefficients.

\noindent\textbf{Solution for single trace function $B^{\ST}$}

We next use the mixed equation to determine whether the single-trace function contains any additional freedom.
Set $x_2=0$, $x_1\equiv s$, and $x_3\equiv t$ in~\eqref{eq:dt-st-master}.
Since $F$ is odd, both double-trace factors on its right-hand side have the same exponential $\widehat B^{\DT}(s,t)$.
Cancelling their common rational prefactor gives
\begin{align}
(s+t)B^{\ST}(s,t) &=\widehat B^{\DT}(s,t) \bigl[sB^{\ST}(t,-t)+tB^{\ST}(s,-s)\bigr].
\label{eq:st-boundary}
\end{align}
The only remaining unknown is the forward limit of $B^{\ST}(s,t)$ at $u=0$.
Let $B^{\ST}_{\rm f}(s)\equiv B^{\ST}(s,-s)$, so argument symmetry gives $B^{\ST}_{\rm f}(-s)=B^{\ST}_{\rm f}(s)$.
Differentiate~\eqref{eq:st-boundary} with respect to $t$ and set $t=-s$.
The term multiplying $\partial_t\widehat B^{\DT}$ vanishes and $\widehat B^{\DT}(s,-s)=1$, giving $B^{\ST}_{\rm f}(s)=s\bigl(B^{\ST}_{\rm f}\bigr)'(-s)+B^{\ST}_{\rm f}(s)$.
Since $\bigl(B^{\ST}_{\rm f}\bigr)'(-s)=-\bigl(B^{\ST}_{\rm f}\bigr)'(s)$, this implies $s(\mathrm d/\mathrm ds)B^{\ST}_{\rm f}(s)=0$.
The normalization $B^{\ST}(0,0)=1$ then fixes $B^{\ST}_{\rm f}(s)=1$.
Substitution into~\eqref{eq:st-boundary} and cancellation of $s+t$ now give
\begin{align}
B^{\ST}(s,t)&=\widehat B^{\DT}(s,t).
\end{align}
By analyticity, this identity extends to $s+t=0$.

\noindent\textbf{The universal exponential solution}

Combining the two solutions, we obtain
\begin{align}
\boxed{B^{\ST}(s,t)=\exp[F(s)+F(t)+F(u)],\qquad B^{\DT}(s,t)=\frac{B^{\ST}(s,t)}{1+\beta s}.}
\label{eq:gauge-solution}
\end{align}
Here $u=-s-t$ and $F$ is the odd function defined in~\eqref{eq:dressing-generator}.

The preceding derivation establishes the necessity of the exponential ansatz of Ref.~\cite{Chiang:2026ubv} to all EFT orders.
To verify that~\eqref{eq:gauge-solution} solves both master equations, observe that on every cut $T=ij3\mid kl6$, the exponential factors combine into a channel-independent product,
\begin{align}
B^{\ST}(s_{ij},s_{i3})B^{\ST}(s_{kl},s_{k6})
=\exp\!\left[\sum_{i=1}^4F(x_i)\right],
\label{eq:cut-dressing}
\end{align}
since $s_{ij}=-s_{kl}$ and $F$ is odd.
After cancelling this common factor, both~\eqref{eq:dt-dt-master} and~\eqref{eq:dt-st-master} are readily verified.

The same cancellation applies to the mixed and pure-gravity sectors, irrespective of the exchanged multiplet.
We therefore introduce the ratios
\begin{align}
\bar{B}^{\ST}\equiv1,\qquad \bar{B}^{\DT}(s)\equiv\frac{B^{\DT}(s,t)}{B^{\ST}(s,t)}=\frac{1}{1+\beta s},\qquad \bar{B}_{\bsig_4}(s,t)\equiv\frac{B_{\bsig_4}(s,t)}{B^{\ST}(s,t)}.
\end{align}
Since $B^{\ST}$ is symmetric in $s,t,u$ and equals unity on each massless pole, these ratios preserve the original permutation symmetries and boundary conditions.
The remaining master equations thus depend only on $\beta$ and the unknown ratios $\bar{B}_{\bsig_4}$, with all dependence on $F$ eliminated.

\subsection{Mixed amplitudes}
\label{sec:mixed}

For pure-gauge amplitudes, the master equation depends only on
Mandelstam invariants. For mixed amplitudes, however, the
additional spinor prefactors in~\eqref{eq:helicity-factors}
can introduce a dependence on the parity-odd invariant
$\KinEps_{1234}$, even after extracting the overall
little-group weights.
Using~\eqref{eq:epsilon-square}, we can therefore write
the master equation as
\begin{align}
\sum_{T,\tau}\bigl(P_{T,\tau}+\KinEps_{1234}Q_{T,\tau}\bigr)\bar{B}_{\mathrm L}\bar{B}_{\mathrm R}=0,
\label{eq:even-odd-split}
\end{align}
where $\tau$ labels the internal multiplet on the right, with $\tau=0$ for gauge exchange and $\tau=\pm$ for gravity exchange.
The coefficients $P_{T,\tau}$ and $Q_{T,\tau}$ are rational functions of the $x_i$ and include the channel weights $w_T$.
We suppress $\tau$ whenever only one internal assignment contributes.

Since the four-point ratios are unchanged under $\eta\to-\eta$, evaluating~\eqref{eq:even-odd-split} on both momentum orientations gives two separate equations,
\begin{align}
\sum_{T,\tau}P_{T,\tau}\bar{B}_{\mathrm L}\bar{B}_{\mathrm R}=0,\qquad
\sum_{T,\tau}Q_{T,\tau}\bar{B}_{\mathrm L}\bar{B}_{\mathrm R}=0.
\end{align}
We will refer to these as the even and odd equations, respectively.

\noindent\textbf{One external gravity multiplet}

We consider two color projections of $\widehat{\mathcal A}_{00000\sigma_6}$.
The single trace fixes $\bar{B}_{000\sigma_6}$, while the double trace relates the four-point ratios with two gravity multiplets.

\paragraph{The $\tr(12345)$ projection.}

Only gauge exchange can produce a single trace.
Summing over the color of the internal gauge leg $m$ in the vector representation of $\SO(N)$ gives
\begin{align}
\sum_{a_m}\tr(abcm)\tr(mde)=\frac12\bigl[\tr(abcde)-\tr(abced)\bigr].
\end{align}
The three external legs on the four-gauge side must be consecutive in $\tr(12345)$.
The cut separates legs $3$ and $6$, leaving the three cyclic triples that contain leg $3$.
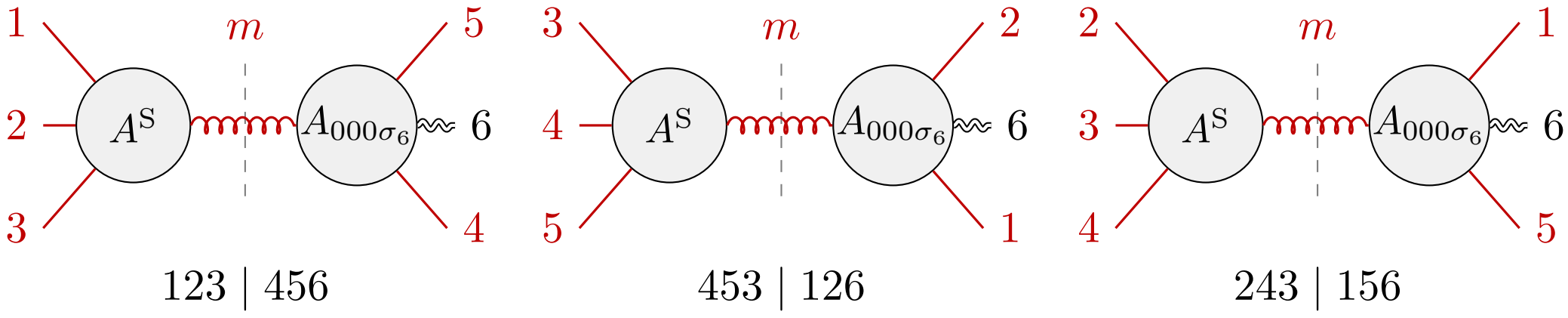
\begin{center}
\begin{tikzpicture}[
  blob/.style={circle,draw,fill=black!6,minimum size=10mm,inner sep=0pt,font=\small},
  gauge/.style={red!75!black,semithick},
  gluon/.style={gauge,decorate,decoration={coil,aspect=.55,segment length=3.6pt,amplitude=2pt}},
  grav/.style={double,double distance=.8pt,decorate,decoration={snake,amplitude=1pt,segment length=4pt}}]
\foreach \x/\a/\b/\c/\d/\f/\cut in {
  0/1/2/3/4/5/{123\mid456},
  4.7/3/4/5/1/2/{453\mid126},
  9.4/2/3/4/5/1/{243\mid156}}{
  \begin{scope}[xshift=\x cm]
    \node[blob] (L) at (-.98,0) {$A^{\ST}$};
    \node[blob] (R) at (.98,0) {$A_{000\sigma_6}$};
    \draw[dashed,gray] (0,-.62)--(0,.62);
    \draw[gluon] (L.east)--(R.west);
    \node[above,red!75!black] at (0,.62) {$m$};
    \foreach \y/\n in {.9/\a,0/\b,-.9/\c}{
      \draw[gauge] (L)--(-1.77,\y) node[left] {$\n$};}
    \draw[gauge] (R)--(1.77,-.9) node[right] {$\d$};
    \draw[gauge] (R)--(1.77,.9) node[right] {$\f$};
    \draw[grav] (R.east)--(1.84,0) node[right] {$6$};
    \node at (0,-1.43) {$\cut$};
  \end{scope}}
\end{tikzpicture}
\end{center}

For a gravity leg $h$ and two gauge legs $i,j$ in cyclic order, we denote the spinor numerators of $\PrefK_{000\sigma}/\omega^2$ by
\begin{align}
k_h^+(i,j)\equiv[hi]\langle ij\rangle[jh],\qquad k_h^-(i,j)\equiv\langle hi\rangle[ij]\langle jh\rangle.
\label{eq:one-gravity-factors}
\end{align}
Momentum conservation makes $k_h^\sigma$ cyclic in the three gauge legs and antisymmetric under $i\leftrightarrow j$.
With $\bar{B}^{\ST}=1$, each cut contributes a single ratio $\bar{B}_{000\sigma_6}(s_{\mathrm R},t_{\mathrm R})$.
\begin{align}
\paperarraystyle
\begin{array}{@{}ccccccc@{}}
\toprule
\multicolumn{7}{c}{\widehat{\mathcal A}_{00000\sigma_6},\quad \sigma_6=\pm,\quad \text{\textbf{Prefactor}}\quad -\i\dfrac{g_{\ST}^3g_{\DT}\,k_6^{\sigma_6}(4,5)}{\sqrt2\,x_1x_2x_3(x_2+x_3)\KinEps_{1234}}}\\[5pt]
\midrule
\ColC & T & w_T=s_{ij} & \bar{B}_{\mathrm L} & \bar{B}_{\mathrm R} & P_T & \KinEps_{1234}Q_T\\
\midrule
\multirow{3}{*}{$\tr(12345)$}
& 123\mid456 & x_2+x_3 & 1 & (000\sigma_6)[2,3] & 0 & \KinEps_{1234}\\
& 453\mid126 & x_1+x_4 & 1 & (000\sigma_6)[1,2+3] & \pm2x_1x_3 & 0\\
& 243\mid156 & x_3+x_4 & 1 & (000\sigma_6)[1+2,3] & \mp2x_1x_3 & -\KinEps_{1234}\\
\bottomrule
\end{array}
\end{align}
The odd equation equates the first and third ratios, while the even equation equates the second and third.
Hence $\bar{B}_{000\sigma_6}(x_2,x_3)=\bar{B}_{000\sigma_6}(x_1,x_2+x_3)$.
Setting $x_1=0$ and using Bose symmetry and~\eqref{eq:pole-normalization}, we obtain
\begin{align}
\boxed{\bar{B}_{000+}(s,t)=\bar{B}_{000-}(s,t)=1.}
\label{eq:one-gravity}
\end{align}

\paragraph{The $\tr(12)\tr(345)$ projection.}

Gauge exchange gives $\sum_{a_m}\tr(12)\tr(3m)\tr(m45)=\tr(12)\tr(345)$, while gravity exchange leaves one trace on each side of the cut.
Requiring legs $3$ and $6$ to lie on opposite sides selects a single channel for each type of exchange.
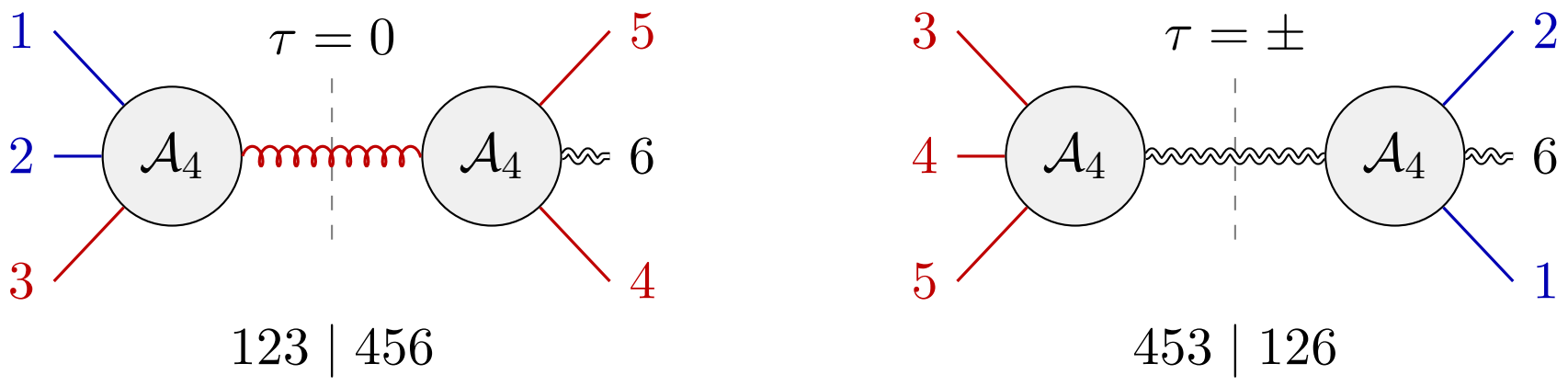
\begin{center}
\begin{tikzpicture}[
  blob/.style={circle,draw,fill=black!6,minimum size=10mm,inner sep=0pt},
  pair/.style={blue!70!black,semithick},
  joined/.style={red!75!black,semithick},
  grav/.style={double,double distance=.8pt,decorate,decoration={snake,amplitude=1pt,segment length=4pt}},
  gluon/.style={joined,decorate,decoration={coil,aspect=.55,segment length=3.6pt,amplitude=2pt}}]

\begin{scope}
  \node[blob] (L) at (-1.15,0) {$\mathcal A_4$};
  \node[blob] (R) at (1.15,0) {$\mathcal A_4$};
  \draw[dashed,gray] (0,-.6)--(0,.6);
  \draw[pair] (L)--(-2,.9) node[left] {$1$};
  \draw[pair] (L)--(-2,0) node[left] {$2$};
  \draw[joined] (L)--(-2,-.9) node[left] {$3$};
  \draw[joined] (R)--(2,-.9) node[right] {$4$};
  \draw[joined] (R)--(2,.9) node[right] {$5$};
  \draw[grav] (R.east)--(2,0) node[right] {$6$};
  \draw[gluon] (L.east)--(R.west);
  \node[above] at (0,.6) {$\tau=0$};
  \node at (0,-1.4) {$123\mid456$};
\end{scope}

\begin{scope}[xshift=6.5cm]
  \node[blob] (L) at (-1.15,0) {$\mathcal A_4$};
  \node[blob] (R) at (1.15,0) {$\mathcal A_4$};
  \draw[dashed,gray] (0,-.6)--(0,.6);
  \draw[joined] (L)--(-2,.9) node[left] {$3$};
  \draw[joined] (L)--(-2,0) node[left] {$4$};
  \draw[joined] (L)--(-2,-.9) node[left] {$5$};
  \draw[pair] (R)--(2,-.9) node[right] {$1$};
  \draw[pair] (R)--(2,.9) node[right] {$2$};
  \draw[grav] (R.east)--(2,0) node[right] {$6$};
  \draw[grav] (L.east)--(R.west);
  \node[above] at (0,.6) {$\tau=\pm$};
  \node at (0,-1.4) {$453\mid126$};
\end{scope}

\end{tikzpicture}
\end{center}

On the $453\mid126$ cut, the right amplitude contains two gravity multiplets with labels $\sigma_6$ and $\tau$.
Bose symmetry of the gauge legs gives $\bar{B}_{00\sigma_6\tau}(s,t)=\bar{B}_{00\sigma_6\tau}(s,u)$, so exchanging the gravity legs yields $\bar{B}_{00+-}=\bar{B}_{00-+}$.
Using the one-gravity solution~\eqref{eq:one-gravity}, we obtain the following channel contributions:
\begin{align}
\paperarraystyle
\setlength{\arraycolsep}{3pt}
\begin{array}{@{}ccccccc@{}}
\toprule
\multicolumn{7}{c}{\widehat{\mathcal A}_{00000\sigma_6},\quad \sigma_6=\pm,\qquad \ColC=\tr(12)\tr(345),\qquad \text{\textbf{Prefactor}}\quad -\i\dfrac{\sqrt2\,g_{\ST}g_{\DT}^3 k_6^{\sigma_6}(4,5)}{x_2x_3(x_2+x_3)}}\\[5pt]
\midrule
T & w_T=s_{ij} & \tau & \bar{B}_{\mathrm L} & \bar{B}_{\mathrm R} & P_{T,\tau} & \KinEps_{1234}Q_{T,\tau}\\
\midrule
123\mid456 & x_2+x_3 & 0 & \DT[2+3] & 1 & 1 & 0\\
453\mid126 & x_1+x_4 & -\sigma_6 & 1 & (00+-)[2+3,1] & -1 & 0\\
453\mid126 & x_1+x_4 & \sigma_6 & 1 & (00\sigma_6\sigma_6)[2+3,1] & x_2+x_3 & 0\\
\bottomrule
\end{array}
\label{eq:cuts-00000h}
\end{align}
Writing $s=x_2+x_3$ and $t=x_1$, the master equation reduces to
\begin{align}
\bar{B}_{00+-}(s,t)-s\,\bar{B}_{00\sigma_6\sigma_6}(s,t)=\bar{B}^{\DT}(s)=\frac{1}{1+\beta s},\qquad \sigma_6=\pm.
\label{eq:mixed-relation}
\end{align}

\noindent\textbf{Two external gravity multiplets}

To determine $\bar{B}_{00+-}$, we will use the odd equation from the $\tr(12)\tr(34)$ projection of $\widehat{\mathcal A}_{0000\sigma_5\sigma_6}$.
If the two gravity legs lie on opposite sides of a gauge cut, sewing the two three-generator traces produces only single traces.
Gauge exchange thus requires both gravity legs on the same side for this projection.
For gravity exchange, each side must contain an intact gauge pair.
We show one representative cut of each type below.

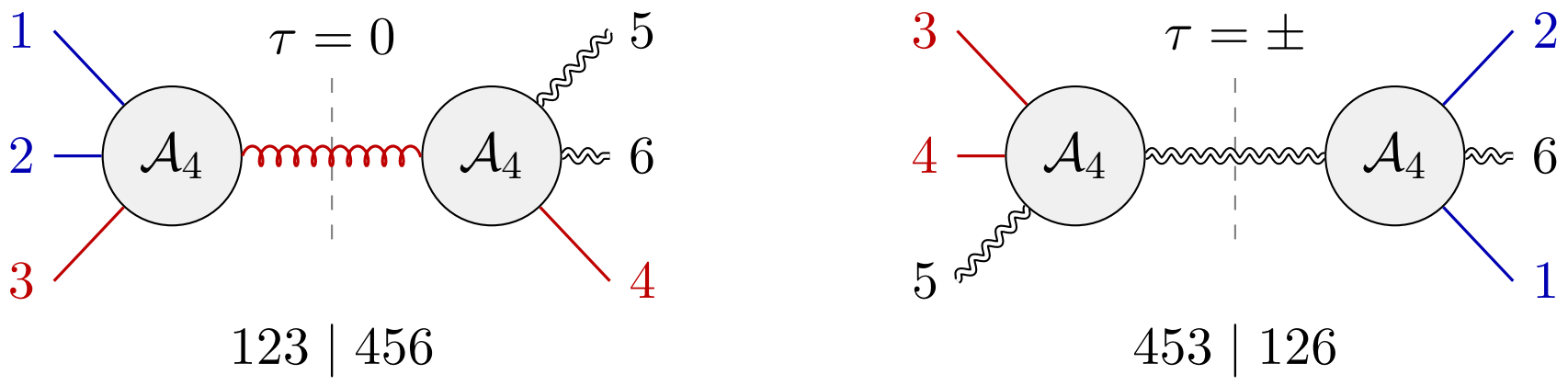
\begin{center}
\begin{tikzpicture}[
  blob/.style={circle,draw,fill=black!6,minimum size=10mm,inner sep=0pt},
  pair/.style={blue!70!black,semithick},
  joined/.style={red!75!black,semithick},
  grav/.style={double,double distance=.8pt,decorate,decoration={snake,amplitude=1pt,segment length=4pt}},
  gluon/.style={joined,decorate,decoration={coil,aspect=.55,segment length=3.6pt,amplitude=2pt}}]

\begin{scope}
  \node[blob] (L) at (-1.15,0) {$\mathcal A_4$};
  \node[blob] (R) at (1.15,0) {$\mathcal A_4$};
  \draw[dashed,gray] (0,-.6)--(0,.6);
  \draw[pair] (L)--(-2,.9) node[left] {$1$};
  \draw[pair] (L)--(-2,0) node[left] {$2$};
  \draw[joined] (L)--(-2,-.9) node[left] {$3$};
  \draw[joined] (R)--(2,-.9) node[right] {$4$};
  \draw[grav] (R)--(2,.9) node[right] {$5$};
  \draw[grav] (R.east)--(2,0) node[right] {$6$};
  \draw[gluon] (L.east)--(R.west);
  \node[above] at (0,.6) {$\tau=0$};
  \node at (0,-1.4) {$123\mid456$};
\end{scope}

\begin{scope}[xshift=6.5cm]
  \node[blob] (L) at (-1.15,0) {$\mathcal A_4$};
  \node[blob] (R) at (1.15,0) {$\mathcal A_4$};
  \draw[dashed,gray] (0,-.6)--(0,.6);
  \draw[joined] (L)--(-2,.9) node[left] {$3$};
  \draw[joined] (L)--(-2,0) node[left] {$4$};
  \draw[grav] (L)--(-2,-.9) node[left] {$5$};
  \draw[pair] (R)--(2,-.9) node[right] {$1$};
  \draw[pair] (R)--(2,.9) node[right] {$2$};
  \draw[grav] (R.east)--(2,0) node[right] {$6$};
  \draw[grav] (L.east)--(R.west);
  \node[above] at (0,.6) {$\tau=\pm$};
  \node at (0,-1.4) {$453\mid126$};
\end{scope}

\end{tikzpicture}
\end{center}
\paragraph{Opposite-sign gravity multiplets.}

We first consider $(\sigma_5,\sigma_6)=(+,-)$.
The corresponding channel contributions are
\begin{align}
\paperarraystyle
\setlength{\arraycolsep}{3pt}
\begin{array}{@{}ccccccc@{}}
\toprule
\multicolumn{7}{c}{\widehat{\mathcal A}_{0000+-}\qquad
\ColC=\tr(12)\tr(34)\qquad
\text{\textbf{Prefactor}}\quad \dfrac{g_{\DT}^4}{x_3(x_2+x_3)^2}}\\[5pt]
\midrule
T & w_T & \tau & \bar{B}_{\mathrm L} & \bar{B}_{\mathrm R} & P_{T,\tau} & \KinEps_{1234}Q_{T,\tau}\\
\midrule
123\mid456 & x_2+x_3 & 0 & \DT[2+3] & (00+-)[3,2] & x_2(x_2+x_3) & 0\\
143\mid256 & x_1+x_3 & 0 & \DT[2] & (00+-)[3,1] & x_1x_2+x_3x_4 & \KinEps_{1234}\\
243\mid156 & x_3+x_4 & 0 & \DT[2] & (00+-)[3,4] & x_1x_3+x_2x_4 & -\KinEps_{1234}\\
\midrule
453\mid126 & x_1+x_4 & + & (00+-)[2,3] & (00-+)[2+3,1] & x_3(x_2+x_3) & 0\\
453\mid126 & x_1+x_4 & - & (00++)[2,3] & (00--)[2+3,1] & -x_2x_3(x_2+x_3)^2 & 0\\
\bottomrule
\end{array}
\label{eq:cuts-0000pm}
\end{align}
Only the $143\mid256$ and $243\mid156$ channels contribute to the odd equation, giving
\begin{align}
\bar{B}^{\DT}(x_2)\bigl[\bar{B}_{00+-}(x_3,x_1)-\bar{B}_{00+-}(x_3,x_4)\bigr]=0.
\end{align}
Since $x_1$ and $x_4$ vary independently at fixed $x_3$, $\bar{B}_{00+-}(s,t)$ is independent of $t$ and hence equals unity by~\eqref{eq:pole-normalization}.
Together with~\eqref{eq:mixed-relation}, this fixes
\begin{align}
\boxed{\begin{aligned}
\bar{B}_{00+-}(s,t)&=\bar{B}_{00-+}(s,t)=1,\\
\bar{B}_{00++}(s,t)&=\bar{B}_{00--}(s,t)=\frac{\beta}{1+\beta s}.
\end{aligned}}
\label{eq:two-gravity}
\end{align}
The remaining master equations for $\widehat{\mathcal A}_{0000\sigma_5\sigma_6}$ provide consistency checks on~\eqref{eq:two-gravity}, which we present in Appendix~\ref{app:two-gravity}.

\subsection{Pure-gravity amplitudes}
\label{sec:gravity}

We now derive linear and quadratic constraints on the
pure-gravity ratios from six-point amplitudes with three
and six external gravity multiplets, respectively.
The former also allow us to resolve the additional color
structure in the mixed amplitudes for $\SO(6)$ discussed
in Section~\ref{sec:conventions}.
The $\tr(12)$ projection with four external gravity
multiplets gives no additional constraints, as shown in
Appendix~\ref{app:four-gravity}.

\noindent\textbf{Three external gravity multiplets}

The $\tr(123)$ projection of
$\widehat{\mathcal A}_{000\sigma_4\sigma_5\sigma_6}$ gives linear
constraints on the pure-gravity amplitudes. For $\SO(6)$, the
same six-point amplitude also determines the coefficient
$B_{000\sigma}^{(d)}$ of the symmetric color tensor introduced in
Section~\ref{sec:conventions}.

Only the $123\mid456$ cut allows gravity exchange and hence
a four-gravity amplitude on the right. The other five cuts
sew two mixed amplitudes through gauge exchange.
The diagrams illustrate the two cases.
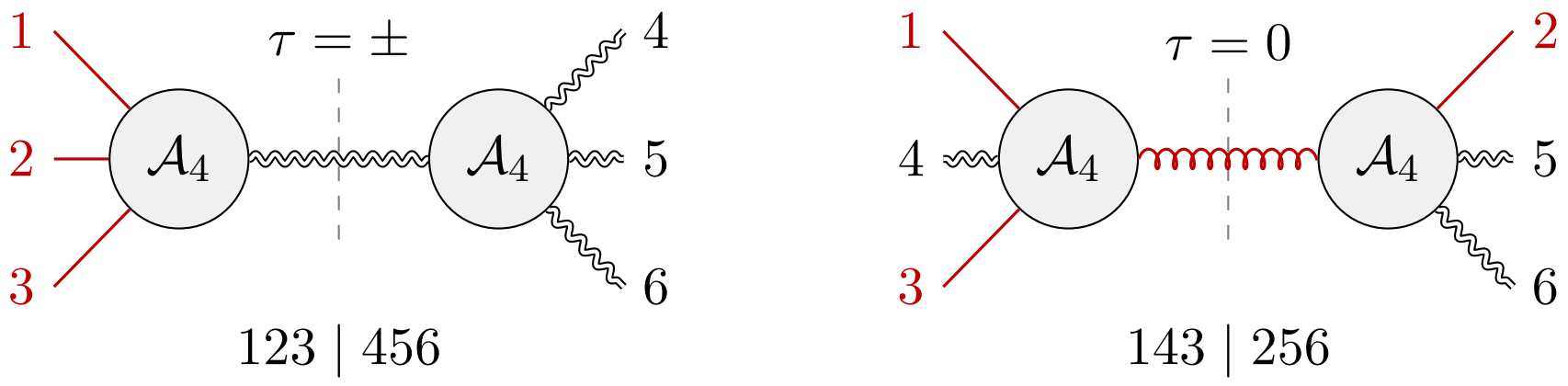
\begin{center}
\begin{tikzpicture}[
  blob/.style={circle,draw,fill=black!6,minimum size=10mm,inner sep=0pt},
  gauge/.style={red!75!black,semithick},
  gluon/.style={gauge,decorate,decoration={coil,aspect=.55,segment length=3.6pt,amplitude=2pt}},
  grav/.style={double,double distance=.8pt,decorate,decoration={snake,amplitude=1pt,segment length=4pt}}]
  \begin{scope}[xshift=0.0cm]
    \node[blob] (L) at (-1.15,0) {$\mathcal A_4$};
    \node[blob] (R) at (1.15,0) {$\mathcal A_4$};
    \draw[dashed,gray] (0,-.58)--(0,.58);
    \draw[gauge] (L)--(-2.05,.92) node[left] {$1$};
    \draw[gauge] (L)--(-2.05,0) node[left] {$2$};
    \draw[gauge] (L)--(-2.05,-.92) node[left] {$3$};
    \draw[grav] (R)--(2.05,.92) node[right] {$4$};
    \draw[grav] (R)--(2.05,0) node[right] {$5$};
    \draw[grav] (R)--(2.05,-.92) node[right] {$6$};
    \draw[grav] (L.east)--(R.west);
    \node[above] at (0,.58) {$\tau=\pm$};
    \node at (0,-1.38) {$123\mid456$};
  \end{scope}
  \begin{scope}[xshift=6.4cm]
    \node[blob] (L) at (-1.15,0) {$\mathcal A_4$};
    \node[blob] (R) at (1.15,0) {$\mathcal A_4$};
    \draw[dashed,gray] (0,-.58)--(0,.58);
    \draw[gauge] (L)--(-2.05,.92) node[left] {$1$};
    \draw[grav] (L)--(-2.05,0) node[left] {$4$};
    \draw[gauge] (L)--(-2.05,-.92) node[left] {$3$};
    \draw[gauge] (R)--(2.05,.92) node[right] {$2$};
    \draw[grav] (R)--(2.05,0) node[right] {$5$};
    \draw[grav] (R)--(2.05,-.92) node[right] {$6$};
    \draw[gluon] (L.east)--(R.west);
    \node[above] at (0,.58) {$\tau=0$};
    \node at (0,-1.38) {$143\mid256$};
  \end{scope}
\end{tikzpicture}
\end{center}

We consider the two assignments $000+++$ and $000++-$, which together probe all three pure-gravity ratios $\bar{B}_{++++}$, $\bar{B}_{-+++}$ and $\bar{B}_{--++}$ up to helicity reversal.
Using~\eqref{eq:two-gravity} and introducing the shorthand
\begin{align}
\KinDelta\equiv\eta^2+x_2x_3=\frac{x_2x_3(x_1+x_4)}{x_1},
\end{align}
we obtain the following contributions, with the weights $w_T$ included in the last column.
\begin{align}
\paperarraystyle
\setlength{\arraycolsep}{3pt}
\begin{array}{@{}ccccc@{}}
\toprule
\multicolumn{5}{c}{\widehat{\mathcal A}_{000+++}\qquad \ColC=\tr(123)\qquad \text{\textbf{Prefactor}}\quad \i \dfrac{\sqrt2\,g_{\ST}g_{\DT}^3}{x_1\eta\KinDelta}}\\[5pt]
\midrule
T & \tau & \bar{B}_{\mathrm L} & \bar{B}_{\mathrm R} & \text{\textbf{Coefficient}}\\
\midrule
123\mid456 & + & 1 & (++++)[1+4,2] & \KinDelta\\
123\mid456 & - & 1 & (-+++)[1+4,2] & \KinDelta\\
\midrule
453\mid126 & 0 & \beta\DT[1+4] & 1 & -\KinDelta\\
143\mid256 & 0 & 1 & \beta\DT[3] & -x_3(x_2+\eta)\\
243\mid156 & 0 & 1 & \beta\DT[3] & \eta(x_3-\eta)\\
153\mid246 & 0 & 1 & \beta\DT[2] & -x_2(x_3-\eta)\\
253\mid146 & 0 & 1 & \beta\DT[2] & -\eta(x_2+\eta)\\
\bottomrule
\end{array}
\label{eq:cuts-000ppp}
\end{align}
\begin{align}
\paperarraystyle
\setlength{\arraycolsep}{3pt}
\begin{array}{@{}ccccc@{}}
\toprule
\multicolumn{5}{c}{\widehat{\mathcal A}_{000++-}\qquad \ColC=\tr(123)\qquad \text{\textbf{Prefactor}}\quad -\i \dfrac{\sqrt2\,g_{\ST}g_{\DT}^3}{x_1\eta(x_1+x_4)\KinDelta}}\\[5pt]
\midrule
T & \tau & \bar{B}_{\mathrm L} & \bar{B}_{\mathrm R} & \text{\textbf{Coefficient}}\\
\midrule
123\mid456 & + & 1 & (-+++)[1+4,2] & x_2x_3\KinDelta\\
123\mid456 & - & 1 & (--++)[1+4,2] & (x_1+x_4)\KinDelta\\
\midrule
453\mid126 & 0 & \beta\DT[1+4] & 1 & -x_2x_3\KinDelta\\
143\mid256 & 0 & 1 & 1 & \dfrac{x_2x_3(x_2+\eta)^2}{x_2-\eta}\\[5pt]
253\mid146 & 0 & 1 & 1 & -\dfrac{\eta x_3(x_2+\eta)^2}{x_2-\eta}\\[5pt]
243\mid156 & 0 & 1 & 1 & \dfrac{\eta x_2(x_3-\eta)^2}{x_3+\eta}\\[5pt]
153\mid246 & 0 & 1 & 1 & \dfrac{x_2x_3(x_3-\eta)^2}{x_3+\eta}\\[5pt]
\bottomrule
\end{array}
\label{eq:cuts-000ppm}
\end{align}
The last four coefficients in~\eqref{eq:cuts-000ppm} sum to $x_3(x_2+\eta)^2+x_2(x_3-\eta)^2=(x_2+x_3)\KinDelta$.
We now express both master equations in terms of the Mandelstam invariants of the four-gravity amplitude on the $123\mid456$ cut,
\begin{align}
s\equiv s_{45}=x_1+x_4,\qquad t\equiv s_{46}=x_2,\qquad u\equiv s_{56}=x_3,\qquad s+t+u=0.
\end{align}
Cancelling the common factor $\KinDelta$ in~\eqref{eq:cuts-000ppp} and~\eqref{eq:cuts-000ppm}, we obtain
\begin{align}
&\bar{B}_{++++}(s,t)+\bar{B}_{-+++}(s,t)=\beta\bigl[\bar{B}^{\DT}(s)+\bar{B}^{\DT}(t)+\bar{B}^{\DT}(u)\bigr],\nonumber\\
&~~~~~s\,\bar{B}_{--++}(s,t)+tu\,\bar{B}_{-+++}(s,t)=s+\beta tu\,\bar{B}^{\DT}(s).
\label{eq:gravity-relations}
\end{align}
Reversing all gravity labels leaves the right-hand sides unchanged.
Since $\bar{B}_{++--}=\bar{B}_{--++}$ by Bose symmetry, the second equation gives $\bar{B}_{+---}=\bar{B}_{-+++}$ and the first then gives $\bar{B}_{----}=\bar{B}_{++++}$.

\paragraph{The $d^{a_1a_2a_3}$ projection for $\SO(6)$.}
We now use the $000++-$ master equation to show that $B_{000\sigma}^{(d)}=0$.
Choosing the gauge generators to be rotations in the $12$, $34$ and $56$ planes isolates this contribution, since $f^{a_1a_2a_3}=0$ while $d^{a_1a_2a_3}\ne0$.

We use only the kinematic coefficients of~\eqref{eq:cuts-000ppm}, before substituting the mixed solutions.
After removing the common prefactor, take $x_4\to0$ at fixed generic $x_2,x_3$.
Since $B_{000\sigma}^{(d)}$ contains a factor of $stu$ and $s_{13}=s_{16}=x_4=O(\eta^2)$, only the $243$ and $253$ cuts contribute at order $\eta$.
Their leading coefficients are $+\eta x_2x_3$ and $-\eta x_2x_3$, respectively, while $B_{00+-}\to1$ by~\eqref{eq:pole-normalization}.
Ordering the gauge legs as $(m,2,3)$ on both cuts, with $m$ the internal gauge leg, we obtain at order $\eta$
\begin{align}
0&=x_2x_3\bigl[B_{000+}^{(d)}(x_2,x_1,x_3)-B_{000+}^{(d)}(x_3,x_1,x_2)\bigr]\nonumber\\
&=2x_2x_3B_{000+}^{(d)}(x_2,x_1,x_3),
\label{eq:so6-pfaffian}
\end{align}
where the last equality follows from the antisymmetry of $B_{000+}^{(d)}$.
Since $x_1=-x_2-x_3$ with $x_2,x_3$ otherwise arbitrary, $B_{000+}^{(d)}$ vanishes identically.
Reversing the gravity helicities gives $B_{000-}^{(d)}=0$ as well.

\subsubsection*{Six external gravity multiplets}

To further constrain the three pure-gravity ratios, we consider the quadratic master equation for $\widehat{\mathcal A}_{+++++-}$.
The two possible internal helicity assignments are illustrated below for the $123\mid456$ cut.

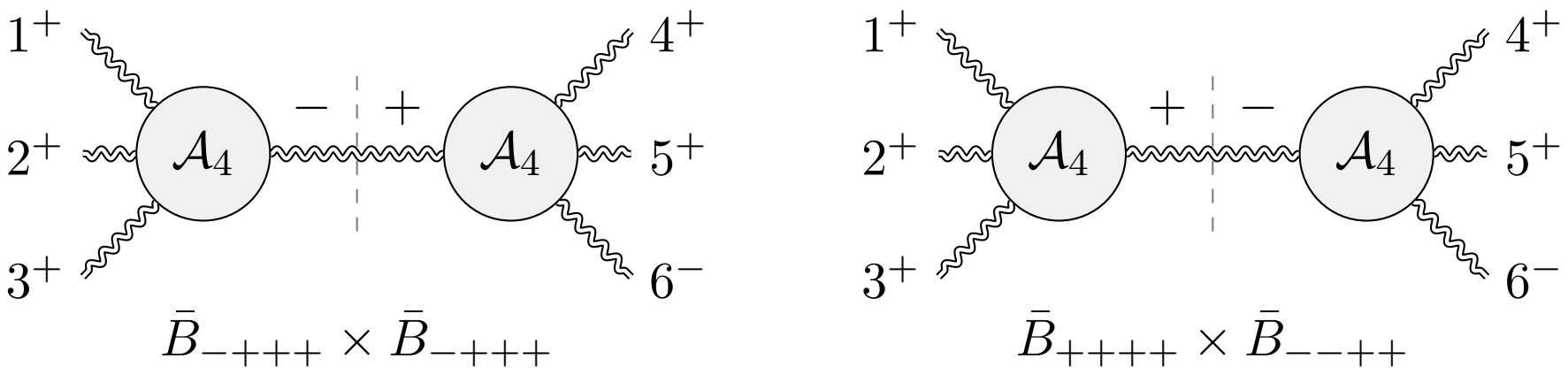
\begin{center}
\begin{tikzpicture}[
  blob/.style={circle,draw,fill=black!6,minimum size=10mm,inner sep=0pt},
  grav/.style={double,double distance=.8pt,decorate,decoration={snake,amplitude=1pt,segment length=4pt}}]
  \begin{scope}[xshift=0cm]
    \node[blob] (L) at (-1.15,0) {$\mathcal A_4$};
    \node[blob] (R) at (1.15,0) {$\mathcal A_4$};
    \draw[dashed,gray] (0,-.58)--(0,.58);
    \draw[grav] (L)--(-2.05,.92) node[left] {$1^+$};
    \draw[grav] (L)--(-2.05,0) node[left] {$2^+$};
    \draw[grav] (L)--(-2.05,-.92) node[left] {$3^+$};
    \draw[grav] (R)--(2.05,.92) node[right] {$4^+$};
    \draw[grav] (R)--(2.05,0) node[right] {$5^+$};
    \draw[grav] (R)--(2.05,-.92) node[right] {$6^-$};
    \draw[grav] (L.east)--(R.west);
    \node[above] at (-.34,.08) {$-$};
    \node[above] at (.34,.08) {$+$};
    \node at (0,-1.38) {$\bar{B}_{-+++}\times\bar{B}_{-+++}$};
  \end{scope}
  \begin{scope}[xshift=6.4cm]
    \node[blob] (L) at (-1.15,0) {$\mathcal A_4$};
    \node[blob] (R) at (1.15,0) {$\mathcal A_4$};
    \draw[dashed,gray] (0,-.58)--(0,.58);
    \draw[grav] (L)--(-2.05,.92) node[left] {$1^+$};
    \draw[grav] (L)--(-2.05,0) node[left] {$2^+$};
    \draw[grav] (L)--(-2.05,-.92) node[left] {$3^+$};
    \draw[grav] (R)--(2.05,.92) node[right] {$4^+$};
    \draw[grav] (R)--(2.05,0) node[right] {$5^+$};
    \draw[grav] (R)--(2.05,-.92) node[right] {$6^-$};
    \draw[grav] (L.east)--(R.west);
    \node[above] at (-.34,.08) {$+$};
    \node[above] at (.34,.08) {$-$};
    \node at (0,-1.38) {$\bar{B}_{++++}\times\bar{B}_{--++}$};
  \end{scope}
\end{tikzpicture}
\end{center}

For $\tau=+$, the contributions from each pair of channels $T=ij3\mid kl6$ and $\bar T\equiv kl3\mid ij6$ cancel.
Indeed, Bose symmetry and $p_3=p_6$ ensure that the products of $\bar{B}_{-+++}$ coincide.
The spinor prefactors also agree,
\footnote{For $T=ij3\mid kl6$, the ratio of the two spinor prefactors is
$\bigl(\frac{\langle Ti\rangle[i3]\langle3k\rangle[kT]}{\langle3i\rangle[iT]\langle Tk\rangle[k3]}\bigr)^2=1$.
This follows from the spinor trace identity and momentum conservation,
\begin{align}
\langle Ti\rangle[i3]\langle3k\rangle[kT]+\langle3i\rangle[iT]\langle Tk\rangle[k3]
&=s_{Ti}s_{3k}+s_{Tk}s_{i3}-s_{T3}s_{ik}=s_{ij}s_{ik3}=0.
\end{align}}
while $w_{\bar T}=-w_T$ by~\eqref{eq:channel-weights}.

For $\tau=-$, substituting~\eqref{eq:helicity-factors} into~\eqref{eq:sewn-residue} gives the weighted spinor factor on $T=ij3\mid kl6$,
\begin{align}
s_{ij}\frac{[ij]^2}{\langle T3\rangle^2}
\frac{\langle T6\rangle^2[kl]^2}{s_{kl}s_{k6}s_{l6}}
=-\frac{[ij]^2[kl]^2}{s_{k3}s_{l3}},
\end{align}
where we used $\lambda_3=\lambda_6$ and $s_{ij}=-s_{kl}$.
Grouping the six cuts into pairs $(T,\bar T)$, we obtain
\begin{align}
\paperarraystyle
\setlength{\arraycolsep}{3pt}
\begin{array}{@{}ccccc@{}}
\toprule
\multicolumn{5}{c}{\widehat{\mathcal A}_{+++++-}\qquad \tau=-\qquad \text{\textbf{Prefactor}}\quad -\dfrac{g_{\DT}^4}{x_1x_2x_3x_4}}\\[5pt]
\midrule
T & w_T & \bar{B}_{\mathrm L} & \bar{B}_{\mathrm R} & \text{\textbf{Coefficient}}\\
\midrule
123\mid456 & x_2+x_3 & (++++)[2+3,1] & (--++)[1+4,2] & x_1x_4[12]^2[45]^2\\
453\mid126 & x_1+x_4 & (++++)[1+4,2] & (--++)[2+3,1] & x_2x_3[12]^2[45]^2\\
\midrule
143\mid256 & x_1+x_3 & (++++)[1+3,2] & (--++)[2+4,3] & x_2x_4[14]^2[25]^2\\
253\mid146 & x_2+x_4 & (++++)[2+4,3] & (--++)[1+3,2] & x_1x_3[14]^2[25]^2\\
\midrule
153\mid246 & x_1+x_2 & (++++)[1+2,3] & (--++)[3+4,1] & x_3x_4[15]^2[24]^2\\
243\mid156 & x_3+x_4 & (++++)[3+4,1] & (--++)[1+2,3] & x_1x_2[15]^2[24]^2\\
\bottomrule
\end{array}
\end{align}

Each pair $(T,\bar T)$ shares a common spinor factor $[ij]^2[kl]^2$.
Collecting the corresponding scalar contributions into
\begin{align}
\Phi_T\equiv{}&s_{i3}s_{j3}\,\bar{B}_{++++}(s_{ij},s_{i3})\bar{B}_{--++}(s_{kl},s_{k3})\nonumber\\
&+s_{k3}s_{l3}\,\bar{B}_{--++}(s_{ij},s_{i3})\bar{B}_{++++}(s_{kl},s_{k3})
=\Phi_{\bar T},
\label{eq:gravity-phi}
\end{align}
we obtain the master equation
\begin{align}
[12]^2[45]^2\Phi_{123\mid456}+[14]^2[25]^2\Phi_{143\mid256}+[15]^2[24]^2\Phi_{153\mid246}=0.
\label{eq:gravity-master}
\end{align}

To separate the two momentum orientations, we introduce the kinematic invariant
\begin{align}
\Omega_T\equiv s_{i3}s_{j3}+s_{k3}s_{l3}=\Omega_{\bar T}.
\label{eq:gravity-omega}
\end{align}
Using the spinors in~\eqref{eq:collinear-spinors}, we find
\begin{align}
\frac{[14][25]}{[12][45]}=-\frac{\Omega_{153\mid246}+\KinEps_{1234}}{s_{12}^2},\qquad
\frac{[15][24]}{[12][45]}=\frac{\Omega_{143\mid256}-\KinEps_{1234}}{s_{12}^2}.
\end{align}
Substituting into~\eqref{eq:gravity-master} and clearing the common denominator gives
\begin{align}
s_{12}^4\Phi_{123\mid456}
+(\Omega_{153\mid246}+\KinEps_{1234})^2\Phi_{143\mid256}
+(\Omega_{143\mid256}-\KinEps_{1234})^2\Phi_{153\mid246}=0.
\end{align}
The odd equation gives
\begin{align}
\Omega_{153\mid246}\Phi_{143\mid256}
=\Omega_{143\mid256}\Phi_{153\mid246}.
\end{align}
Permuting the spectator legs $1,2,4,5$, we obtain the quadratic constraints
\begin{align}
\boxed{\Omega_T\Phi_{T'}=\Omega_{T'}\Phi_T,\qquad T,T'\in\mathcal I.}
\label{eq:phi-omega}
\end{align}
The even equation imposes no further constraints.
\footnote{Since $\Phi_T/\Omega_T$ is independent of the channel at generic kinematics, the even equation follows from the kinematic identity
\begin{align}
s_{12}^4\Omega_{123\mid456}
+(\Omega_{143\mid256}+\Omega_{153\mid246})
(\Omega_{143\mid256}\Omega_{153\mid246}+\KinEps_{1234}^2)=0,
\end{align}
which follows from~\eqref{eq:epsilon-square} and~\eqref{eq:gravity-omega}.}

\subsubsection*{Solving the pure-gravity master equations}

Eliminating $\bar{B}_{-+++}$ from the linear constraints~\eqref{eq:gravity-relations} gives
\begin{align}
\bar{B}_{--++}(s,t)=1+\frac{tu}{s}\bigl[\bar{B}_{++++}(s,t)-\beta\bar{B}^{\DT}(t)-\beta\bar{B}^{\DT}(u)\bigr].
\label{eq:mmpp-reduction}
\end{align}
At generic kinematics, the quadratic constraints~\eqref{eq:phi-omega} require $\Phi_T/\Omega_T$ to be independent of the channel $T$.
Substituting~\eqref{eq:mmpp-reduction}, the coefficient of $\bar{B}_{++++}(s_{ij},s_{i3})\bar{B}_{++++}(s_{kl},s_{k3})$ vanishes identically,
\begin{align}
s_{i3}s_{j3}s_{k3}s_{l3}\left(\frac{1}{s_{ij}}+\frac{1}{s_{kl}}\right)=0.
\end{align}
Regularity of~\eqref{eq:mmpp-reduction} at $s=0$ requires
\begin{align}
\bar{B}_{++++}(0,t)=\beta\bigl[\bar{B}^{\DT}(t)+\bar{B}^{\DT}(-t)\bigr]=\frac{2\beta}{1-\beta^2t^2}.
\end{align}
By Bose symmetry and analyticity, we may therefore parametrize the remaining freedom by a single symmetric function $G(s,t)$,
\begin{align}
\bar{B}_{++++}(s,t)=\frac{2\beta-stu\,G(s,t)}{(1+\beta s)(1+\beta t)(1+\beta u)},
\label{eq:all-plus-ansatz}
\end{align}
where $G$ is analytic near the origin.

To determine $G$, we first evaluate~\eqref{eq:gravity-phi} on the $123\mid456$ channel.
Substituting~\eqref{eq:mmpp-reduction} and~\eqref{eq:all-plus-ansatz}, we obtain
\begin{align}
\left[\prod_{r=1}^4(1+\beta x_r)\right]\Phi_{123\mid456}
={}&2\beta\Omega_{123\mid456}\nonumber\\
&-x_1^2x_4^2(x_2+x_3+2\beta x_2x_3)G(x_1,x_4)\nonumber\\
&-x_2^2x_3^2(x_1+x_4+2\beta x_1x_4)G(x_2,x_3).
\label{eq:g-equation}
\end{align}
The other two channel pairs follow by permuting $x_1,x_2,x_3$.

We now exploit the channel independence of $\Phi_T/\Omega_T$ by comparing $123\mid456$ and $143\mid256$, related by $x_1\leftrightarrow x_2$.
Near $x_1=0$, the terms proportional to $G(x_1,x_4)$ and $G(x_1,x_3)$ in the respective channels are $O(x_1^2)$.
The remaining terms involve $G(x_2,x_3)$ and $G(x_2,x_4)=G(x_2,x_3+x_1)$, respectively.
Expanding to first order in $x_1$ at fixed $x_2,x_3$, we find
\begin{align}
0&=\left[\prod_{r=1}^4(1+\beta x_r)\right]
\left(\frac{\Phi_{143\mid256}}{\Omega_{143\mid256}}
-\frac{\Phi_{123\mid456}}{\Omega_{123\mid456}}\right)\nonumber\\
&=x_1x_2x_3(x_2+x_3)\partial_{x_3}G(x_2,x_3)+O(x_1^2).
\end{align}
Hence $\partial_{x_3}G(x_2,x_3)=0$, and Bose symmetry implies that $G$ is a constant.

For constant $G$,~\eqref{eq:g-equation} simplifies to
\begin{align}
\frac{\Phi_T}{\Omega_T}
=\frac{2\beta+G\bigl[(x_1+x_2)(x_1+x_3)(x_2+x_3)-2\beta x_1x_2x_3x_4\bigr]}
{\prod_{r=1}^4(1+\beta x_r)},
\end{align}
which is independent of $T$ for arbitrary $G$.
The six-point master equations therefore leave precisely one undetermined constant.

Substituting back into~\eqref{eq:gravity-relations}, we obtain
\begin{align}
\bar{B}_{-+++}(s,t)&=\beta-\frac{(\beta^4-G)stu}{(1+\beta s)(1+\beta t)(1+\beta u)},\nonumber\\
\bar{B}_{--++}(s,t)&=1-\frac{\beta^2tu}{1+\beta s}
+\frac{(\beta^4-G)(tu)^2}{(1+\beta s)(1+\beta t)(1+\beta u)}.
\label{eq:gravity-family}
\end{align}
Massless factorization of $\widehat{\mathcal A}_{--++}$ requires
\footnote{On the branch $[12]=\langle34\rangle=0$, the two minimal gravitational vertices give the unit term.
Dividing the product of the $--00$ and $00++$ residues by the double-trace $0000$ residue cancels the gauge vertices and gives the curvature-squared contribution $-tu\,\bar{B}_{00--}(0,t)\bar{B}_{00++}(0,t)=-\beta^2tu$ by~\eqref{eq:gauge-functions} and~\eqref{eq:two-gravity}.}
\begin{align}
\left.\bar{B}_{--++}(s,t)\right|_{s=0}=1-\beta^2tu.
\label{eq:mmpp-residue}
\end{align}
Comparing with~\eqref{eq:gravity-family} fixes $G=\beta^4$, yielding the unique analytic solution
\begin{align}
\boxed{\begin{aligned}
\bar{B}_{-+++}(s,t)&=\beta,\\
\bar{B}_{--++}(s,t)&=1-\beta^2tu\,\bar{B}^{\DT}(s),\\
\bar{B}_{++++}(s,t)&=\beta\bigl[\bar{B}^{\DT}(s)+\bar{B}^{\DT}(t)+\bar{B}^{\DT}(u)-1\bigr].
\end{aligned}}
\end{align}

\subsection{Complete four-point solution}

Combining the gauge, mixed and pure-gravity sectors gives the four-point solution in the $\SO(N)$ trace decomposition with $N\ge6$.
All four-point functions share a universal exponential factor,
\begin{align}
B^{\ST}(s,t)=\exp\bigl[F(s)+F(t)+F(u)\bigr],\qquad
F(s)=\sum_{k\ge1}\frac{a_{2k,2k}^{\DT}}{2k+1}s^{2k+1},
\end{align}
where $u=-s-t$.
The remaining rational prefactors depend only on $\beta\equiv a_{0,0}^{\DT}$,
\begin{align}
\boxed{\begin{aligned}
B^{\DT}(s,t)&=\frac{B^{\ST}(s,t)}{1+\beta s},\\[4pt]
B_{000+}=B_{000-}&=B^{\ST}(s,t),\\
B_{00+-}=B_{00-+}&=B^{\ST}(s,t),\\
B_{00++}=B_{00--}&=\frac{\beta}{1+\beta s}B^{\ST}(s,t),\\[4pt]
B_{--++}&=\left(1-\frac{\beta^2tu}{1+\beta s}\right)B^{\ST}(s,t),\\
B_{-+++}=B_{+---}&=\beta B^{\ST}(s,t),\\
B_{++++}=B_{----}&=\beta\left(\frac{1}{1+\beta s}+\frac{1}{1+\beta t}
+\frac{1}{1+\beta u}-1\right)B^{\ST}(s,t).
\end{aligned}}
\label{eq:four-point-solution}
\end{align}
All other multiplet assignments follow by Bose permutation. For fixed $\beta$ and $F$, this solution is unique at every EFT order.

\paragraph{General semisimple gauge algebras.}
Appendix~\ref{app:semisimple} derives the solution for any compact semisimple gauge algebra $\mathfrak g=\bigoplus_i\mathfrak g_i$ with independent nonzero gauge couplings $g_{\mathrm{YM},i}$.
In an orthonormal basis, let $\widehat f^{abc}=(g_{\mathrm{YM},i}/g_{\DT})f_i^{abc}$ for $a,b,c\in\mathfrak g_i$ and zero otherwise.
The mixed and pure-gravity functions remain~\eqref{eq:four-point-solution}; the full four-gauge tensor is
\begin{align}
\frac{\omega^{-2}\widehat{\mathcal A}_{0000}}{g_{\DT}^2 B^{\ST}(s,t)}
={}&\underbrace{
\frac{\widehat f^{a_1a_2m}\widehat f^{a_3a_4m}}{st}
+\frac{\widehat f^{a_1a_3m}\widehat f^{a_2a_4m}}{ut}
}_{\text{structure-constant terms}}\nonumber\\[4pt]
&-\underbrace{
\left[
\delta^{a_1a_2}\delta^{a_3a_4}\frac{\bar B^{\DT}(s)}{s}
+\delta^{a_1a_3}\delta^{a_2a_4}\frac{\bar B^{\DT}(u)}{u}
+\delta^{a_1a_4}\delta^{a_2a_3}\frac{\bar B^{\DT}(t)}{t}
\right]
}_{\text{metric pairings}},
\label{eq:gauge-tensor}
\end{align}
where $\bar B^{\DT}(s)=1/(1+\beta s)$.
The proof shows that the gravity sector identifies the same $F$ and $\beta$ across the simple ideals and excludes additional quartic invariant tensors, without a trace ansatz.
In particular the metric pairings determine scattering between distinct simple ideals, which is essential for the collective unitarity bound in Section~\ref{sec:semisimple-positivity}.

\section{Consequences of dispersive sum rules}
\label{sec:dispersion}

Since $\beta$ and $F$ are common to all sectors, we constrain them using the four-gauge amplitudes~\eqref{eq:gauge-solution} for $N\ge4$.
Dispersive positivity identifies the diagonal forward coefficients as moments of a nonnegative spectral measure; tree-level meromorphy then yields the canonical product for $B^{\ST}$.
Appendix~\ref{app:semisimple} shows that the same reconstruction works for a general compact semisimple algebra using a physical elastic channel with a nonempty gapped spectrum, under the corresponding contour and convergence assumptions.

\subsection{Color decomposition and sum rules}
\label{sec:color-sum-rules}

Since each external gauge-multiplet state transforms in the adjoint representation of $\SO(N)$, the two-particle color space is $\mathcal H\equiv\mathrm{Adj}\otimes\mathrm{Adj}$.
For $N\ge4$, we decompose $\mathcal H$ into six mutually orthogonal color sectors $\mathcal H_{\Rep}$, labeled by $\Rep=\mathbf 1,\ldots,\mathbf 6$ as in Table~\ref{tab:adjoint-product}.
For certain values of $N$, a sector may split into several irreducible $\SO(N)$ representations, all of which carry the same coefficient in the trace decomposition~\eqref{eq:gauge-traces}.

\begin{table}[htbp]
\papertablestyle
\begin{tabular}{@{}clcc@{}}
\toprule
$\Rep$ & \textbf{Color sector} & \textbf{Dimension} & \textbf{Exchange} \\
\midrule
$\mathbf 1$ & Singlet & $1$ & $+$ \\
$\mathbf 2$ & Symmetric traceless & $(N-1)(N+2)/2$ & $+$ \\
$\mathbf 3$ & Traceless Riemann & $N(N+1)(N+2)(N-3)/12$ & $+$ \\
$\mathbf 4$ & Antisymmetric four-index & $N(N-1)(N-2)(N-3)/24$ & $+$ \\
$\mathbf 5$ & Adjoint & $N(N-1)/2$ & $-$ \\
$\mathbf 6$ & Mixed-symmetry four-index & $N(N-1)(N-3)(N+2)/8$ & $-$ \\
\bottomrule
\end{tabular}
\caption{The six color sectors of $\mathrm{Adj}\otimes\mathrm{Adj}$ and their symmetry under exchange of the two adjoint factors.}
\label{tab:adjoint-product}
\end{table}

Let $\ColP_s^{\Rep}$ denote the orthogonal projector onto $\mathcal H_{\Rep}$.
To relate these projectors to the trace decomposition~\eqref{eq:gauge-traces}, we define the six color tensors
\begin{align}
\ColB_1&\equiv\tr(1234),&\ColB_4&\equiv\tr(12)\tr(34)=\delta^{a_1a_2}\delta^{a_3a_4},\nonumber\\
\ColB_2&\equiv\tr(1342),&\ColB_5&\equiv\tr(13)\tr(24)=\delta^{a_1a_3}\delta^{a_2a_4},\nonumber\\
\ColB_3&\equiv\tr(1423),&\ColB_6&\equiv\tr(14)\tr(23)=\delta^{a_1a_4}\delta^{a_2a_3}.
\label{eq:trace-basis}
\end{align}
We regard a four-index color tensor as a matrix with row and column indices $(a_1,a_2)$ and $(a_4,a_3)$, respectively, so that $\ColB_6$ is the identity on $\mathcal H$ and $\ColB_5$ exchanges the two adjoint factors.
The projectors satisfy
\begin{align}
(\ColP_s^{\Rep})^\dagger=\ColP_s^{\Rep},\qquad \ColP_s^{\Rep_1}\ColP_s^{\Rep_2}=\delta_{\Rep_1\Rep_2}\ColP_s^{\Rep_1},\qquad \sum_{\Rep=\mathbf 1}^{\mathbf 6}\ColP_s^{\Rep}=\ColB_6=\mathbbm{1}_{\mathcal H}.
\end{align}
In this convention, the standard $\SO(N)$ color projectors~\cite{Cvitanovic:2008zz,Boisvert:2026sfh,Chiang:2026ubv} take the following form in the trace basis,
\begingroup
\setlength{\arraycolsep}{4pt}
\begin{align}
\begin{pmatrix}
\ColP_s^{\mathbf 1}\\[4pt]
\ColP_s^{\mathbf 2}\\[4pt]
\ColP_s^{\mathbf 3}\\[4pt]
\ColP_s^{\mathbf 4}\\[4pt]
\ColP_s^{\mathbf 5}\\[4pt]
\ColP_s^{\mathbf 6}
\end{pmatrix}&=\begin{pmatrix}
0&0&0&\dfrac{2}{N(N-1)}&0&0\\[5pt]
\dfrac{2}{N-2}&\dfrac{2}{N-2}&0&-\dfrac{4}{N(N-2)}&0&0\\[5pt]
-\dfrac{2}{N-2}&-\dfrac{2}{N-2}&\dfrac23&\dfrac{2}{(N-1)(N-2)}&\dfrac13&\dfrac13\\[5pt]
0&0&-\dfrac23&0&\dfrac16&\dfrac16\\[5pt]
\dfrac{2}{N-2}&-\dfrac{2}{N-2}&0&0&0&0\\[5pt]
-\dfrac{2}{N-2}&\dfrac{2}{N-2}&0&0&-\dfrac12&\dfrac12
\end{pmatrix}\begin{pmatrix}
\ColB_1\\[4pt]
\ColB_2\\[4pt]
\ColB_3\\[4pt]
\ColB_4\\[4pt]
\ColB_5\\[4pt]
\ColB_6
\end{pmatrix}.
\label{eq:color-projectors}
\end{align}
\endgroup
The $u$-channel projectors are obtained by exchanging $2\leftrightarrow3$, which acts on the trace basis as $\ColB_1\leftrightarrow\ColB_3$ and $\ColB_4\leftrightarrow\ColB_5$, leaving $\ColB_2$ and $\ColB_6$ unchanged.

An intermediate state carries a spin $\ell$ and belongs to one of these color sectors.
Using~\eqref{eq:gauge-traces}, we define the scalar functions $A_{\Rep}(s,t)$ in the $s$-channel color sectors by
\begin{align}
\omega^{-2}\widehat{\mathcal A}_{0000}\equiv g_{\DT}^2\sum_{\Rep=\mathbf 1}^{\mathbf 6}\ColP_s^{\Rep}A_{\Rep}(s,t),
\end{align}
where $\Rep$ labels the six color sectors in Table~\ref{tab:adjoint-product}.
We define the spectral densities as the Legendre coefficients of the massive absorptive part divided by $\pi$ through
\begin{align}
\frac1\pi\operatorname{Im}A_{\Rep}(\mu+\mathrm i0,t)&\equiv\sum_\ell\rho_\ell^{(\Rep)}(\mu)P_\ell\!\left(1+\frac{2t}{\mu}\right),
\end{align}
where $\mu>0$ is a mass squared, and $P_\ell$ is a Legendre polynomial normalized by $P_\ell(1)\equiv1$.
For the elastic scalar component $(z^{12},z^{12},z^{34},z^{34})$, $\delta^8(Q)$ contributes $\langle12\rangle^2\langle34\rangle^2=s^2/\omega^2$.
Its spectral coefficients are therefore $g_{\DT}^2\mu^2\rho_\ell^{(\Rep)}(\mu)$.
Unitarity therefore gives $\rho_\ell^{(\Rep)}(\mu)\geq0$ as measures.
Bose symmetry permits even $\ell$ for $\Rep=\mathbf 1,\mathbf 2,\mathbf 3,\mathbf 4$ and odd $\ell$ for $\Rep=\mathbf 5,\mathbf 6$.

For a pole at mass square $\mu$, define the angular variable $z\equiv1+2t/\mu$, the color residues, and their partial-wave coefficients by
\begin{align}
\lim_{s\to\mu}(\mu-s)\omega^{-2}\widehat{\mathcal A}_{0000}\equiv g_{\DT}^2\sum_{\Rep=\mathbf 1}^{\mathbf 6}\ColP_s^{\Rep}\mathcal R_{\mu}^{(\Rep)}(z),\qquad \mathcal R_{\mu}^{(\Rep)}(z)\equiv\sum_\ell r_{\mu,\ell}^{(\Rep)}P_\ell(z).
\label{eq:color-waves}
\end{align}
Four-point unitarity requires $r_{\mu,\ell}^{(\Rep)}\geq0$.
In this normalization, a pole at $s=\mu_n$ contributes $r_{\mu_n,\ell}^{(\Rep)}\delta(\mu-\mu_n)$ to $\rho_\ell^{(\Rep)}(\mu)$. 
For the dispersive analysis, we consider meromorphic tree-level amplitudes with only simple physical poles and a nonempty, gapped massive spectrum.
Finite spin support at the first massive level will be imposed only in Section~\ref{sec:string-branches}.\footnote{Dispersive positivity alone allows infinitely many spins at a single mass~\cite{Caron-Huot:2020cmc}.
Finite spin support at each mass level is physically motivated by locality~\cite{Cheung:2022mkw}.}

We focus on the coefficient of $\tr(14)\tr(23)$ in $\widehat{\mathcal A}_{0000}/(g_{\DT}^2\omega^2)$, which is $A^{\DT}(t,s)$.
The $u$-channel projectors follow from crossing as $\ColP_u^{\Rep}\equiv\left.\ColP_s^{\Rep}\right|_{2\leftrightarrow3}$.
Under this exchange, $\tr(14)\tr(23)$ becomes $\tr(14)\tr(32)=\tr(14)\tr(23)$ by cyclicity of the two-generator trace.
The other five tensors in~\eqref{eq:trace-basis} are permuted among themselves, so none contributes to the selected double trace after crossing.
Its coefficient is therefore unchanged: in both $\ColP_s^{\Rep}$ and $\ColP_u^{\Rep}$ it equals the weight $w_{\Rep}$, with $(w_{\mathbf 1},\ldots,w_{\mathbf 6})=(0,0,1/3,1/6,0,1/2)$ read off from~\eqref{eq:color-projectors}.
Thus $A^{\DT}(t,s)=\sum_{\Rep}w_{\Rep}A_{\Rep}(s,t)$.
In the forward limit, $P_\ell(1)=1$ gives the nonnegative spectral measure $\rho_+(\mu)\equiv\sum_{\ell,\Rep}w_{\Rep}\rho_\ell^{(\Rep)}(\mu)\ge0$.
We use the propagator convention $(\mu-s)^{-1}$.

Removing its massless pole gives $\bar{A}^{\DT}(t,s)\equiv A^{\DT}(t,s)+1/t$.
The double-trace crossing symmetry gives $\bar{A}^{\DT}(t,s)=\bar{A}^{\DT}(t,-s-t)$.
For $t\le0$ sufficiently close to zero, define $\rho_+(\mu,t)\equiv\sum_{\ell,\Rep}w_{\Rep}\rho_\ell^{(\Rep)}(\mu)P_\ell(1+2t/\mu)$.
Let $\mu_0>0$ be a lower bound on the massive spectral support.
The subtracted dispersion relation takes the form
\begin{align}
&\bar{A}^{\DT}(t,s)-\bar{A}^{\DT}(t,0) =\int_{\mu_0}^{\infty}\dd\mu\, \rho_+(\mu,t)\,\mathcal K(\mu;s,t),
\label{eq:fixed-t}\\
& \mathcal K(\mu;s,t) \equiv\frac{1}{\mu-s}+\frac{1}{\mu+s+t} -\frac{1}{\mu}-\frac{1}{\mu+t}.
\end{align}
Applying the forward Cauchy relation to the $s^2$ coefficient gives the finite inverse third moment\footnote{We use $\sup_{z\in C_R}|\bar A^{\DT}(t,z)|/R\to0$ as $R\to\infty$ for fixed $t\le0$ near zero, on crossing-symmetric pole-avoiding contours $C_R$ of length $O(R)$ satisfying $|z|\ge cR$ for some $c>0$.
At $t=0$, Cauchy's formula and spectral positivity make the truncated third inverse moments converge to $a_{2,2}^{\DT}/2$, which is finite by analyticity.
For small $t<0$, the bound $|P_\ell(1+2t/\mu)|\le1$ and the uniform $O(\mu^{-3})$ bound on the kernel then justify the forward limit by dominated convergence.}
\begin{align}
\int_{\mu_0}^{\infty}\dd\mu\,\frac{\rho_+(\mu)}{\mu^3}=\frac{a_{2,2}^{\DT}}2<\infty.
\label{eq:third-moment}
\end{align}
This integrability permits the forward limit of~\eqref{eq:fixed-t}, yielding
\begin{align}
\bar{A}^{\DT}(0,s)-\beta&=2s^2\int_{\mu_0}^{\infty}\dd\mu\, \frac{\rho_+(\mu)}{\mu(\mu^2-s^2)}.
\end{align}
The subtraction removes the massless $t$-channel pole and its constant term.
Comparing with the regular EFT expansion $\bar{A}^{\DT}(0,s)-\beta=\sum_{k\ge1}a_{2k,2k}^{\DT}s^{2k}$ yields
\begin{align}
a_{2k,2k}^{\DT}&=2\int_{\mu_0}^{\infty}\dd\mu\,\frac{\rho_+(\mu)}{\mu^{2k+1}},\qquad k\ge1.
\label{eq:forward-moments}
\end{align}

The subtracted dispersion relation~\eqref{eq:fixed-t} allows $\bar A^{\DT}(t,s)=O(1)$ at fixed $t$, as in the finite-product examples below.
Requiring the full scalar amplitude to be $o(s^2)$ would instead force the reduced trace coefficient to vanish at large $s$.
The subtraction agrees with Ref.~\cite{Chiang:2026ubv}, eq.~(5.11).

\subsection{Product representation of $B^{\ST}$}

Inserting~\eqref{eq:forward-moments} into the odd generating function~\eqref{eq:dressing-generator} gives
\begin{align}
\log B^{\ST}(s,t) &=\int_{\mu_0}^{\infty}\dd\mu\,\rho_+(\mu)\log\frac{(\mu+s)(\mu+t)(\mu+u)}{(\mu-s)(\mu-t)(\mu-u)},\qquad u=-s-t.
\end{align}
The linear terms cancel, and the remaining logarithm is $O(\mu^{-3})$, so~\eqref{eq:third-moment} ensures convergence near the origin.
This reconstruction follows the strategy of Ref.~\cite{Huang:2026ghg}.

Tree-level meromorphy makes the positive spectral measure discrete.
At generic fixed $t$, each atom contributes a pole exponent equal to its weight.
Single-valuedness requires an integer exponent, and positivity together with the simple-pole assumption fixes it to one.
Let $\mathcal S\equiv\{\mu_n\}$ denote the nonempty set of distinct mass squares visible in this projection, with no finite accumulation point.
The projected spectral measure is $\rho_+(\mu)=\sum_n\delta(\mu-\mu_n)$.
We write the reconstructed factor as
\begin{align}
B^{\ST}(s,t,u;\mathcal S)\equiv\prod_{\mu\in\mathcal S}\frac{(\mu+s)(\mu+t)(\mu+u)}{(\mu-s)(\mu-t)(\mu-u)}.
\label{eq:spectral-product}
\end{align}
The unit weight refers to the projected spectral measure, not the degeneracy of physical states.
We call this family the positive-product class, with
$m_1^2\equiv\min\mathcal S>0$.
To see that the infinite product converges, note that
$s+t+u=0$ implies
\begin{align}
\frac{(\mu+s)(\mu+t)(\mu+u)}
     {(\mu-s)(\mu-t)(\mu-u)}
=1+\frac{2stu}{(\mu-s)(\mu-t)(\mu-u)}.
\end{align}
Convergence away from the poles therefore follows directly
from the dispersive sum rule~\eqref{eq:forward-moments},
\begin{align}
\sum_{\mu\in\mathcal S}\frac{1}{\mu^3}
=\frac12 a_{2,2}^{\DT}<\infty.
\end{align}
Since the product reproduces the Taylor expansion of
$B^{\ST}$ around the origin, their equality extends by
analytic continuation.

\subsection{\texorpdfstring{Constraints on $\beta$}{Constraints on beta}}
\label{sec:beta-poles}

The remaining double-trace factor is
\begin{align}
A^{\DT}(s,t)&=-\frac{B^{\ST}(s,t)}{s(1+\beta s)}.
\end{align}

For $\beta<0$, the extra denominator vanishes at $s_*\equiv-\beta^{-1}>0$.
When $s_*\in\mathcal S$, this denominator turns the generic simple pole of $B^{\ST}$ into a double pole.
If $s_*\notin\mathcal S$, it instead introduces a new pole only in the direct double-trace coefficient, and hence in a positive multiple of the $s$-channel singlet projector.
For the coefficient $A^{\DT}$ in the normalization above, the residue in the $(s_*-s)^{-1}$ convention is $\lim_{s\to s_*}(s_*-s)A^{\DT}(s,t)=-B^{\ST}(s_*,t)$.
The identity $B^{\ST}(s_*,0)=1$ makes the forward residue negative.
The first case violates the assumed pole structure and the second violates unitarity, so $\beta\ge0$.

For $\beta>0$, the denominator $1+\beta s$ introduces
an unphysical pole at $s=-1/\beta$. This pole must be
cancelled by one of the zeros of $B^{\ST}$ in
\eqref{eq:spectral-product}, which occur at $s=-\mu$
for $\mu\in\mathcal S$. Thus,
\begin{align}
\beta=0\qquad\text{or}\qquad
\beta=\frac{1}{\mu_n},\quad \mu_n\in\mathcal S.
\end{align}
Since $m_1^2=\min\mathcal S$, we immediately obtain
\begin{align}
\boxed{0\le\beta\le m_1^{-2}.}
\end{align}
At this stage, the cancellation can occur at any
massive level. We will see in Section~\ref{sec:string-branches}
that finite spin support at the first massive level
further restricts $\beta$ to the two endpoints.

\section{Classification of finite-spin solutions}
\label{sec:string-branches}

The product representation of Section~\ref{sec:dispersion}
leaves the massive spectrum and $\beta$ undetermined.
In this section, we show that imposing finite spin support
at the first massive level uniquely fixes the spectrum and
restricts $\beta$ to two distinct branches. The first,
$\beta=m_1^{-2}$, reproduces the heterotic string amplitude,
while the second, $\beta=0$, reproduces the four-gluon
amplitude introduced by Bachu and Hillman~\cite{Bachu:2022gof}.
We identify the latter with the amplitude arising from an
asymmetric compactification of type-II string theory, as
discussed in Appendix~\ref{app:string-endpoints}.

Given the explicit meromorphic form of the amplitudes,
we can impose partial-wave unitarity on the residues at
each massive pole, yielding sharp bounds on $N$ and the
dimensionless coupling ratio
\begin{align}
\boxed{\chi\equiv\frac{g_{\ST}^2}{g_{\DT}^2m_1^2}>0.}
\end{align}
The mixed gauge--gravity amplitudes test positivity of the coupled two-particle residue matrices.
We derive the $\SO(N)$ constraints, establish their all-level sufficiency, and then extend the analysis to compact semisimple gauge algebras.
The resulting sharp $\SO(N)$ regions are summarized in Table~\ref{tab:so-bounds}.

\subsection{Emergence of two string branches}
\label{sec:linear-spectrum}

Following Refs.~\cite{Berman:2025owb,Wan:2026pjq,Xu:2026kix,Berman:2026ezk,Huang:2026ghg}, we use polynomiality and positivity of the first massive residue to fix the spectrum, keeping the additional EYM rational factor explicit.
Let $m_1^2\equiv\min\mathcal S>0$.
Local finiteness and the positive mass gap ensure that this minimum exists.
The first-pole residue of the selected positive trace coefficient is
\begin{align}
\lim_{s\to m_1^2}(m_1^2-s)A^{\DT}(t,s)=\sum_{\ell=0}^{\ell_{\max}}r_{m_1^2,\ell}^+ P_\ell\!\left(1+\frac{2t}{m_1^2}\right),\qquad r_{m_1^2,\ell}^+\ge0,
\end{align}
where $r_{m_1^2,\ell}^+\equiv\sum_{\Rep=\mathbf 1}^{\mathbf 6}w_{\Rep}r_{m_1^2,\ell}^{(\Rep)}$ is the nonnegative weighted sum of the color-sector coefficients defined in~\eqref{eq:color-waves}.
Finite spin support makes this residue a polynomial.
Since $P_\ell(z)>0$ for $z>1$ and $\sum_\ell r_{m_1^2,\ell}^+>0$ because $m_1^2$ is a real mass gap, the residue is strictly positive for all $t>0$.
It can therefore have neither a pole nor a zero on the positive $t$ axis.

At $s=m_1^2$ and $u=-m_1^2-t$, a mass square $\mu$ contributes the $t$-dependent factor
\begin{align}
\frac{(\mu+t)(\mu-m_1^2-t)} {(\mu-t)(\mu+m_1^2+t)}.
\label{eq:first-pole-factor}
\end{align}
The rational prefactor $-1/[t(1+\beta t)]$ is finite and nonzero for $t>0$ because $\beta\ge0$.
At $t=\mu$, the denominator in~\eqref{eq:first-pole-factor} can be canceled only by a numerator zero associated with a squared mass at $\mu+m_1^2$.
Polynomiality thus requires $\mu+m_1^2\in\mathcal S$ for every $\mu\in\mathcal S$.
Conversely, a squared mass $\mu>m_1^2$ produces a numerator zero at $t=\mu-m_1^2>0$.
Strict positivity requires a denominator at the same point, so $\mu-m_1^2\in\mathcal S$ whenever $\mu\in\mathcal S$ and $\mu>m_1^2$.

Starting from $m_1^2$ and repeatedly adding $m_1^2$, we find that $nm_1^2\in\mathcal S$ for every positive integer $n$.
Conversely, if $\mathcal S$ contained any other mass squared, repeatedly subtracting $m_1^2$ would yield a positive mass squared below $m_1^2$, contradicting the mass gap.
Therefore
\begin{align}
\mathcal S&=\mathcal S_{\mathbb N}(m_1^2)\equiv\{m_1^2,2m_1^2,3m_1^2,\ldots\}, & m_n^2&=nm_1^2,\quad n=1,2,\ldots.
\end{align}
The moments and the gamma-function product now determine
\begin{align}
a_{2k,2k}^{\DT}&=\frac{2\zeta(2k+1)}{m_1^{4k+2}},\qquad k\ge1,\\
B^{\ST}(s,t,u;\mathcal S_{\mathbb N}(m_1^2))&=\frac{\Gamma(1-s/m_1^2)\Gamma(1-t/m_1^2)\Gamma(1-u/m_1^2)}{\Gamma(1+s/m_1^2)\Gamma(1+t/m_1^2)\Gamma(1+u/m_1^2)},
\label{eq:vs-factor}
\end{align}
where $u=-s-t$.
We emphasize that finite spin support is assumed only at the first massive level, yet the residue of $B^{\ST}$ at every higher $s$-channel pole is automatically a polynomial in $t$.

\paragraph{Heterotic and type-II branches.} Applying the Gamma-function recurrence to the universal factor~\eqref{eq:vs-factor}, we find
\begin{align}
\lim_{s\to m_1^2}(m_1^2-s)A^{\DT}(t,s)=\frac{1+m_1^{-2}t}{1+\beta t}.
\end{align}
Polynomiality of this residue requires either $\beta=m_1^{-2}$ or $\beta=0$.
Substituting these values into the general solution~\eqref{eq:four-point-solution} yields two distinct branches.

For $\beta=m_1^{-2}$, the four-gauge amplitude reproduces the heterotic amplitude of Ref.~\cite{Chiang:2026ubv} with $\alpha'=m_1^{-2}$.
The pure-gravity amplitudes likewise agree with the heterotic four-graviton amplitude of Ref.~\cite{Gross:1985rr}.

For $\beta=0$, the universal factor $B^{\ST}$ multiplies the entire massless four-gluon amplitude.
This amplitude was originally proposed by Bachu and
Hillman~\cite{Bachu:2022gof} in their bottom-up study of
stringy completions of Standard Model scattering
(see Eq.~(3.3) therein).
Remarkably, we find that it admits a realization in a
compactification of type-II string theory.
This is particularly surprising since ordinary toroidal
compactifications of type-II strings yield only Abelian
gauge fields in the perturbative closed-string spectrum.
An asymmetric $\mathbb Z_4$ orbifold, however, gives rise
to a non-Abelian gauge sector containing
$\mathfrak{su}(4)\simeq\mathfrak{so}(6)$ at affine level
four~\cite{Dixon:1987yp,Bluhm:1986pv}.
In Appendix~\ref{app:ii-endpoint}, we explicitly compute
the corresponding four-point sphere amplitude and show
that it precisely reproduces the Bachu--Hillman amplitude
at $(N,\chi)=(6,1)$.
We therefore refer to this solution as the type-II branch.

\subsection{Positivity constraints on $N$ and $\chi$}
\label{sec:so-positivity}

In deriving the dispersive sum rules, we used positivity
only for a particular linear combination of the four-gauge
color amplitudes. Having determined the complete set of
four-point amplitudes on both branches, we can now impose
partial-wave unitarity in all color and helicity channels,
including those in which gauge and gravity states mix.
As we will see, this leads to sharp bounds on both $N$
and the coupling ratio $\chi$. Throughout this subsection, we consider $N\ge4$ and $\chi>0$.
For $\SO(4)$, we assume equal gauge couplings for the two
$\mathfrak{su}(2)$ factors of
$\mathfrak{so}(4)\simeq\mathfrak{su}(2)\oplus\mathfrak{su}(2)$.

Consider two normalized two-particle states $|\mathrm{in}\rangle$ and $|\mathrm{out}\rangle$ with the same color and flavor quantum numbers and helicity differences $h_{\mathrm{in}}$ and $h_{\mathrm{out}}$, respectively.
At a massive pole $s=\mu$, we define the partial-wave residue matrices by
\begin{align}
\lim_{s\to\mu}(\mu-s)\mathcal A_{4,\mathrm{in}\to\mathrm{out}}(s,z)
\equiv g_{\DT}^2\mu^2\sum_\ell\langle\mathrm{out}|\mathbf r_{\mu,\ell}|\mathrm{in}\rangle d^\ell_{h_{\mathrm{in}}h_{\mathrm{out}}}(\theta),
\label{eq:residue-matrix}
\end{align}
where $z=\cos\theta$ and $d^\ell_{h_{\mathrm{in}}h_{\mathrm{out}}}$ is a Wigner rotation matrix element.
The sum runs over $\ell\ge\max(|h_{\mathrm{in}}|,|h_{\mathrm{out}}|)$, with the positive factor $2\ell+1$ absorbed into the residue matrices.
Factorization through positive-norm intermediate states $\Phi$ implies
\begin{align}
\langle\mathrm{out}|\mathbf r_{\mu,\ell}|\mathrm{in}\rangle
=\sum_\Phi g_{\mathrm{out},\Phi}^*g_{\mathrm{in},\Phi},\qquad
\mathbf r_{\mu,\ell}\succeq0,
\end{align}
where the three-point couplings are normalized by $g_{\DT}\mu$.

Denoting the gauge and gravity multiplets by $\SFV$ and $\SFG$, respectively, the two-particle states fall into three classes,
\begin{align}
\SFV\SFV,\qquad \SFV\SFG,\qquad \SFG\SFG.
\end{align}
Since $\SFV$ transforms in the adjoint representation of $\SO(N)$ while $\SFG$ is a color singlet, the mixed amplitudes couple $\SFV\SFV$ to $\SFG\SFG$ and $\SFV\SFG$ through the color tensors $\delta^{ab}\in\mathcal H_{\mathbf 1}$ and $f^{ab}{}_e\in\mathcal H_{\mathbf 5}$, respectively.
Decomposing the two-gauge states into the six color sectors of Table~\ref{tab:adjoint-product}, we therefore obtain the block structure
\begin{align}
\mathbf r_{\mu,\ell}\simeq
\underbrace{
\begin{pmatrix}
\mathbf r^{(\mathbf 1)}_{\SFV\SFV,\SFV\SFV} & \mathbf r^{(\mathbf 1)}_{\SFV\SFV,\SFG\SFG}\\
\mathbf r^{(\mathbf 1)}_{\SFG\SFG,\SFV\SFV} & \mathbf r^{(\mathbf 1)}_{\SFG\SFG,\SFG\SFG}
\end{pmatrix}}_{\text{Singlet}}
\oplus
\underbrace{
\begin{pmatrix}
\mathbf r^{(\mathbf 5)}_{\SFV\SFV,\SFV\SFV} & \mathbf r^{(\mathbf 5)}_{\SFV\SFV,\SFV\SFG}\\
\mathbf r^{(\mathbf 5)}_{\SFV\SFG,\SFV\SFV} & \mathbf r^{(\mathbf 5)}_{\SFV\SFG,\SFV\SFG}
\end{pmatrix}}_{\text{Adjoint}}
\oplus
\bigoplus_{\Rep=\mathbf 2,\mathbf 3,\mathbf 4,\mathbf 6}
\mathbf r_{\SFV\SFV,\SFV\SFV}^{(\Rep)}
\succeq0,
\label{eq:color-blocks}
\end{align}
where we have suppressed the mass and spin labels on the right-hand side.

We first derive the upper bounds on $\chi$ from the four-gauge amplitudes and the adjoint sector.
We then turn to the singlet sector, which determines the lower bounds on $\chi$ and the maximal values of $N$ on both branches.

\paragraph{Four-gauge amplitudes.} At the $n$-th massive pole $s=nm_1^2$, the four-gauge residues on both branches can be expressed in terms of the Veneziano residue polynomial $V_n$ and its products,
\begin{align}
V_n(z)&\equiv\frac1{n!}\prod_{k=1}^{n-1}\left[\frac n2(z-1)+k\right],\qquad W_n\equiv nV_n^2,\qquad n\ge1,\nonumber\\
\widetilde V_n(z)&\equiv V_{n-2}\left(\frac{n}{n-2}z\right),\qquad W_n^{(+)}\equiv(n-2)V_n\widetilde V_n,\qquad W_n^{(-)}\equiv nzV_n\widetilde V_n,\qquad n\ge3,\nonumber\\
W_1^{(+)}&=W_2^{(+)}=W_1^{(-)}=0,\qquad W_2^{(-)}=z.
\end{align}
Using the color projectors~\eqref{eq:color-projectors} and the normalization of~\eqref{eq:color-waves} with $\Dadj=N(N-1)/2$, we obtain the following residues in the six color sectors:
\setlength{\arraycolsep}{4pt}
\begin{align}
&\!\!\!\!\!\!\!\!\!\begin{array}{c|cc}
\Rep & \mathcal R_{nm_1^2}^{(\Rep),\mathrm{het}}(z) & \mathcal R_{nm_1^2}^{(\Rep),\mathrm{II}}(z) \\[4pt]
\hline
\mathbf 1 & W_n^{(+)}+\left[2+\dfrac{N-2}{2}\chi+\dfrac{\Dadj n(z^2-1)}{4(n+1)}\right]W_n & \left[n+\dfrac{N-2}{2}\chi+\dfrac{\Dadj n(z^2-1)}4\right]W_n \\[8pt]
\mathbf 2 & W_n^{(+)}+\left[2+\dfrac{N-4}{4}\chi\right]W_n & \left[n+\dfrac{N-4}{4}\chi\right]W_n \\[8pt]
\mathbf 3 & W_n^{(+)}+\left(2-\dfrac{\chi}{2}\right)W_n & \left(n-\dfrac{\chi}{2}\right)W_n \\[8pt]
\mathbf 4 & W_n^{(+)}+(2+\chi)W_n & (n+\chi)W_n \\[6pt]
\mathbf 5 & W_n^{(-)}+\dfrac{N-2}{4}\chi zW_n & \left(n+\dfrac{N-2}{4}\chi\right)zW_n \\[8pt]
\mathbf 6 & W_n^{(-)} & nzW_n
\end{array}
\label{eq:gauge-residues}
\end{align}

A key observation is that the Veneziano residue polynomials $V_n(z)$ have nonnegative Legendre coefficients for every $n$.
This property follows from the no-ghost theorem~\cite{Goddard:1972iy} and was proved directly at the amplitude level for $D\le6$ by Ref.~\cite{Arkani-Hamed:2022gsa} and subsequently for $D\le10$ by Mansfield~\cite{Mansfield:2025gca}.
Since the rescaling $z\to az$ with $a\ge1$ preserves Legendre positivity, the same holds for $\widetilde V_n(z)$.
The Clebsch--Gordan product rule then guarantees that $W_n$ and $W_n^{(\pm)}$ also have nonnegative Legendre coefficients. For $N\ge4$ and $\chi>0$, positivity in sectors $\mathbf 2,\mathbf 4,\mathbf 5,\mathbf 6$ is therefore manifest at every massive level.
In sector $\mathbf 3$, positivity at the first massive level requires
\begin{align}
\chi\le4\quad\text{(heterotic)},\qquad \chi\le2\quad\text{(type-II)},
\label{eq:gauge-bounds}
\end{align}
which also guarantees positivity in this sector at all higher levels.
This leaves only the singlet sector in the four-gauge amplitude, where the direct double trace contributes a term proportional to $(z^2-1)W_n$.

\paragraph{Adjoint sector.}
Before turning to the singlet sector, we examine how the inclusion of gravity modifies the upper bounds in~\eqref{eq:gauge-bounds}.
Although the four-gauge residue in sector $\mathbf 5$ is manifestly positive, the full adjoint block in~\eqref{eq:color-blocks} imposes an additional constraint on the type-II branch.

For a fixed adjoint index $e$, consider the three $\mathrm{SU}(4)_{\Rsym}$-singlet states
\begin{align}
|gg\rangle_{\mathbf 5,e}\equiv\frac{f^{ab}{}_e}{\sqrt{N-2}}|g_a^+g_b^+\rangle,\qquad |gh\rangle_e\equiv|g_e^+h^+\rangle,\qquad |g\bar\phi\rangle_e\equiv|g_e^+\bar\phi\rangle,
\label{eq:adjoint-basis}
\end{align}
where $g_a^+$ and $h^+$ denote a positive-helicity gluon and graviton, respectively, and $\bar\phi$ is the lowest scalar component of $\SFG^-$.
The normalization follows from $\sum_{a,b}f^{abe}f^{abf}=(N-2)\delta^{ef}$.
The three states have helicity differences $0,-1,+1$, respectively.

On the type-II branch, both $|gh\rangle_e$ and $|g\bar\phi\rangle_e$ mix with $|gg\rangle_{\mathbf 5,e}$, while the transition between them vanishes since $B_{00--}=B_{00++}=0$.
Using the helicity prefactors~\eqref{eq:helicity-factors} and the solution~\eqref{eq:four-point-solution}, we find that the normalized residue at the $n$-th massive level takes the factorized form
\begin{align}
\langle\mathrm{out}|\boldsymbol{\mathcal R}_{nm_1^2}^{(\mathbf 5),\mathrm{II}}(z)|\mathrm{in}\rangle
=nW_n(z)\langle\mathrm{out}|\mathbf M_n^{(\mathbf 5),\mathrm{II}}|\mathrm{in}\rangle d^1_{h_{\mathrm{in}}h_{\mathrm{out}}}(\theta),
\label{eq:ii-adjoint-kernel}
\end{align}
where, in the basis~\eqref{eq:adjoint-basis},
\begin{align}
\mathbf M_n^{(\mathbf 5),\mathrm{II}}\equiv
\begin{pmatrix}
1+\chi_n&\sqrt{\chi_n}&\sqrt{\chi_n}\\
\sqrt{\chi_n}&1&0\\
\sqrt{\chi_n}&0&1
\end{pmatrix},\qquad
\chi_n\equiv\frac{(N-2)\chi}{4n}.
\label{eq:ii-adjoint-matrix}
\end{align}
At the first massive level, $W_1=1$, so the entire angular dependence of~\eqref{eq:ii-adjoint-kernel} is carried by the spin-one Wigner functions.
Comparing with the partial-wave expansion~\eqref{eq:residue-matrix}, we therefore have $\mathbf r_{m_1^2,1}^{(\mathbf 5),\mathrm{II}}=\mathbf M_1^{(\mathbf 5),\mathrm{II}}$.
Unitarity then requires this matrix to be positive semidefinite and the only nontrivial constraint is
\begin{align}
\det\mathbf M_1^{(\mathbf 5),\mathrm{II}}=1-\chi_1\ge0
\qquad\Longrightarrow\qquad
\boxed{\chi\le\frac4{N-2}}.
\label{eq:adjoint-bound}
\end{align}

We return to the heterotic adjoint in Section~\ref{sec:all-levels},
where we treat both coupled sectors together.

\paragraph{Singlet sector.}
It remains to analyze the singlet sector, which determines the lower bounds on $\chi$ and, together with the upper bounds derived above, the maximal values of $N$.
At the first massive level, $W_1=1$ and $W_1^{(\pm)}=0$.
Using $z^2-1=\frac23[P_2(z)-1]$ in~\eqref{eq:gauge-residues}, we obtain the spin-zero four-gauge residues
\begin{align}
r_{m_1^2,0}^{(\mathbf 1),\mathrm{het}}&=2+\frac{N-2}{2}\chi-\frac{\Dadj}{12},&
r_{m_1^2,0}^{(\mathbf 1),\mathrm{II}}&=1+\frac{N-2}{2}\chi-\frac{\Dadj}{6}.
\label{eq:spin-zero-singlets}
\end{align}

On the heterotic branch, the lower bound on $\chi$ is further strengthened by mixing with the two-graviton state.
Consider the two states
\begin{align}
|gg\rangle_{\mathbf 1}\equiv\frac{\delta^{ab}}{\sqrt{\Dadj}}|g_a^+g_b^+\rangle,\qquad |hh\rangle\equiv|h^+h^+\rangle,
\label{eq:singlet-basis}
\end{align}
both of which have vanishing helicity difference.
Using $B_{00--}$ and $B_{--++}$ in~\eqref{eq:four-point-solution}, we find that the normalized first-level residues of $gg\to hh$ and $hh\to hh$ are $\sqrt{\Dadj}(1-z^2)/8$ and $(7+z^2)/8$, respectively.
Taking their spin-zero projections and combining them with~\eqref{eq:spin-zero-singlets}, we obtain the residue matrix in the basis~\eqref{eq:singlet-basis},
\begin{align}
\mathbf r_{m_1^2,0}^{(\mathbf 1),\mathrm{het}}=
\begin{pmatrix}
2+\dfrac{N-2}{2}\chi-\dfrac{\Dadj}{12}&\dfrac{\sqrt{\Dadj}}{12}\\[6pt]
\dfrac{\sqrt{\Dadj}}{12}&\dfrac{11}{12}
\end{pmatrix}\succeq0.
\end{align}
Its determinant gives
\begin{align}
\det\mathbf r_{m_1^2,0}^{(\mathbf 1),\mathrm{het}}
=\frac{44+11(N-2)\chi-N(N-1)}{24}\ge0.
\label{eq:het-singlet-det}
\end{align}
Combining this with $\chi\le4$ from sector $\mathbf 3$ gives $(N-1)(44-N)\ge0$.
We therefore obtain the following bounds on the heterotic branch,
\begin{align}
\boxed{4\le N\le44,\qquad \max\left(0,\frac{N(N-1)-44}{11(N-2)}\right)\le\chi\le4}.
\label{eq:het-so-bounds}
\end{align}
At $N=44$, the two bounds coincide and fix $\chi=4$.

On the type-II branch, the transition $gg\to hh$ vanishes since $B_{00--}=0$.
Although the two-gluon singlet can mix with $|h^+\bar\phi\rangle$, the latter has helicity difference two and hence contributes only for $\ell\ge2$.
The spin-zero constraint therefore follows directly from~\eqref{eq:spin-zero-singlets},
\begin{align}
\chi\ge\frac{N(N-1)-12}{6(N-2)}.
\end{align}
Combining this with the adjoint bound~\eqref{eq:adjoint-bound} gives $N(N-1)\le36$.
The resulting bounds on the type-II branch are
\begin{align}
\boxed{4\le N\le6,\qquad \max\left(0,\frac{N(N-1)-12}{6(N-2)}\right)\le\chi\le\frac4{N-2}}.
\label{eq:ii-so-bounds}
\end{align}
At $N=6$, the coupling ratio is restricted to $3/4\le\chi\le1$.

\subsection{Positivity at higher massive levels}
\label{sec:all-levels}

The first massive level gives the necessary bounds~\eqref{eq:het-so-bounds} and~\eqref{eq:ii-so-bounds}.
The string compactifications of Appendix~\ref{app:string-amplitudes}
establish positivity at specific points. To show that the bounds
are sharp, we must establish positivity at every mass and spin
throughout the allowed regions.
The Clebsch--Gordan product rule used below extends the analysis
to all supermultiplet components, as explained in
Appendix~\ref{app:positivity}.

\paragraph{Heterotic branch.}
We compare both coupled sectors with the heterotic string amplitude
at $(N,\chi)=(44,4)$. The mixed matrix elements are proportional
to $\sqrt{\Dadj}$ in the singlet and $\sqrt{\chi_1}$ in the adjoint.
Rescaling the corresponding two-gluon states by $\Dadj^{-1/2}$
and $\chi_1^{-1/2}$ therefore leaves only the two-gluon diagonals
dependent on $N$ and $\chi$.
By~\eqref{eq:gauge-residues}, their differences from the
similarly rescaled string residues are
\begin{align}
\Delta_{\mathbf 1}
&=\left(\frac1{\Dadj}-\frac1{946}\right)W_n^{(+)}
+\left(\frac{2+2\chi_1}{\Dadj}-\frac1{11}\right)W_n,
\label{eq:het-singlet-shift}\\
\Delta_{\mathbf 5}
&=\left(\frac1{\chi_1}-\frac1{42}\right)W_n^{(-)}.
\end{align}
Throughout~\eqref{eq:het-so-bounds},
$\Dadj\le946$, $\chi_1\le42$ and $2+2\chi_1\ge\Dadj/11$.
Both corrections thus have nonnegative Legendre coefficients,
so positivity follows from that of the string amplitude.

\paragraph{Type-II branch.}
Since $\chi_n=\chi_1/n\le1$, the adjoint matrix
\eqref{eq:ii-adjoint-matrix} is positive semidefinite for
every $n$. Multiplication by $nW_n$ preserves partial-wave positivity.
The equal-sign gravity pairs scatter elastically with kernel $nW_n$.

The remaining singlet channels are $|gg\rangle_{\mathbf 1}$ and
$|h^+\bar\phi\rangle$, with helicity differences $0$ and $2$.
Rescaling the two-gluon state by $\Dadj^{-1/2}$ gives the angular kernel
\begin{align}
nW_n(z)\begin{pmatrix}
\dfrac{1+2\chi_n}{\Dadj}-\dfrac{1-z^2}{4}&\dfrac{1-z^2}{4}\\[6pt]
\dfrac{1-z^2}{4}&\dfrac{(1+z)^2}{4}
\end{pmatrix}.
\label{eq:ii-singlet-kernel}
\end{align}
The compactification of Appendix~\ref{app:ii-endpoint} realizes
the upper endpoint $(N,\chi)=(6,1)$. At $N=6$, lowering $\chi$
from $1$ subtracts $2(1-\chi)W_n(z)/15$ from the two-gluon
diagonal while leaving the other entries unchanged. Since $W_n$
has nonnegative Legendre coefficients, positivity at the string
point alone cannot establish positivity at smaller $\chi$.

We can instead compare the full allowed region with the lower
endpoint $(6,3/4)$. Indeed, only the first diagonal entry depends
on $N$ and $\chi$. The bounds~\eqref{eq:ii-so-bounds}
give $\Dadj\le15$ and $1+2\chi_1\ge\Dadj/6$, so
\begin{align}
\frac{1+2\chi_n}{\Dadj}
=\frac{n-1}{n\Dadj}+\frac{1+2\chi_1}{n\Dadj}
\ge\frac{n-1}{15n}+\frac1{6n}
=\frac{2n+3}{30n},
\end{align}
with equality at $(N,\chi)=(6,3/4)$ for every $n$.
Moving away from this endpoint therefore adds a nonnegative
multiple of $W_n$ to the two-gluon diagonal. In
Appendix~\ref{app:positivity} we prove positivity at
$(6,3/4)$ for every mass and spin, establishing
sufficiency throughout the type-II region.

\subsection{Constraints on general gauge algebras}
\label{sec:semisimple-positivity}

The general color tensor~\eqref{eq:gauge-tensor} also fixes scattering between distinct simple ideals, allowing us to derive collective bounds for $\mathfrak g=\bigoplus_{i=1}^r\mathfrak g_i$.
We write $d_i\equiv\dim\mathfrak g_i$ and define the dimensionless adjoint coupling $q_i$ by
\begin{align}
\sum_{c,d\in\mathfrak g_i}\widehat f^{acd}\widehat f^{bcd}
=2m_1^2 q_i\,\delta^{ab},\qquad a,b\in\mathfrak g_i,
\label{eq:adjoint-coupling}
\end{align}
where $\widehat f^{abc}=(g_{\mathrm{YM},i}/g_{\DT})f_i^{abc}$ is the coupling-weighted structure constant of Appendix~\ref{app:semisimple}.
For a simple $\mathfrak{so}(N_i)$ in the vector-trace normalization, $q_i=(N_i-2)\chi_i/4$ with $\chi_i\equiv2g_{\mathrm{YM},i}^2/(g_{\DT}^2m_1^2)$.
In particular, $\mathfrak{so}(3)\simeq\mathfrak{su}(2)$ has $q=\chi/4$ and $h^\vee=2$.
An $\mathfrak{so}(4)$ factor is counted as two simple ideals.

\paragraph{Heterotic branch.}
Consider the normalized two-gluon singlets of each ideal and the common graviton pair,
\begin{align}
|S_i\rangle&\equiv\frac{1}{\sqrt{d_i}}\sum_{a\in\mathfrak g_i}|g_a^+g_a^+\rangle,
& |hh\rangle&\equiv|h^+h^+\rangle,
& v_i&\equiv\sqrt{d_i}.
\end{align}
The states $|S_i\rangle$ are all singlets of the full gauge algebra and therefore can mix with each other and with $|hh\rangle$.
To evaluate the joint residue, contract the four-gauge amplitude~\eqref{eq:gauge-tensor} against the two normalized singlets.
The $s$-channel metric pairing contracts to $v_iv_j$ even for $i\ne j$, while each crossed metric pairing contracts to $\delta_{ij}$.
The structure-constant term contributes only for $i=j$ and its contraction is fixed by~\eqref{eq:adjoint-coupling}.

Using~\eqref{eq:vs-factor}, at $s=m_1^2$ the universal factor satisfies $\lim_{s\to m_1^2}(m_1^2-s)B^{\ST}(s,t)=tu/m_1^2$.
On the heterotic branch the two crossed metric pairings each contribute unity to the normalized residue, the direct pairing contributes $-v_iv_j tu/(2m_1^4)$, and the structure-constant term contributes $2q_i\delta_{ij}$.
Thus in the normalization of~\eqref{eq:residue-matrix},
\begin{align}
\mathcal R^{\mathrm{het}}_{S_i\to S_j}(z)
&=(2+2q_i)\delta_{ij}+\frac{z^2-1}{8}v_iv_j,\nonumber\\
\mathcal R^{\mathrm{het}}_{S_i\to hh}(z)
&=\frac{1-z^2}{8}v_i,\nonumber\\
\mathcal R^{\mathrm{het}}_{hh\to hh}(z)
&=\frac{7+z^2}{8}.
\end{align}
Here $z=\cos\theta$ as before. The last two expressions follow from the same mixed and pure-gravity amplitudes used in the single-factor singlet analysis, with $\delta^{ab}$ contracted against the normalized pair in ideal $i$.
The spin-zero projection, using $z^2-1=2[P_2(z)-1]/3$, gives
\begin{align}
\boxed{
\mathbf r^{(\mathbf1),\mathrm{het}}_{m_1^2,0}
=\begin{pmatrix}
\operatorname{diag}(2+2q_i)-vv^{\mathsf T}/12 & v/12\\
v^{\mathsf T}/12 & 11/12
\end{pmatrix}\succeq0.}
\label{eq:het-singlet-matrix}
\end{align}
Unlike a separate application of the single-factor bound, this matrix tests coherent superpositions of singlets belonging to different ideals.

Taking the Schur complement of the graviton entry gives
\begin{align}
D-\frac{vv^{\mathsf T}}{11}\succeq0,
\qquad D\equiv\operatorname{diag}\bigl(2(1+q_i)\bigr).
\end{align}
Since $D>0$, this is equivalent to positivity of
$I-D^{-1/2}vv^{\mathsf T}D^{-1/2}/11$.
Only its eigenvalue along $D^{-1/2}v$ can become negative.
Consequently the full singlet submatrix is positive semidefinite if and only if
\begin{align}
\boxed{\sum_i\frac{d_i}{1+q_i}\le22.}
\label{eq:het-singlet-bound}
\end{align}
For a single $\SO(N)$ this reduces exactly to~\eqref{eq:het-singlet-det}.
If the gravity channel is omitted, the analogous rank-one test of the gauge block alone gives the weaker bound $\sum_i d_i/(1+q_i)\le24$. The reduction from $24$ to $22$ is thus a direct consequence of mixing the gauge singlets with the common gravity channel.

\paragraph{The central charge bound.}
In the affine-current normalization, choose $f_i^{abc}$ such that $f_i^{acd}f_i^{bcd}=h_i^\vee\delta^{ab}$, and normalize the currents to have unit double-pole coefficient.
Their OPE on each simple ideal is
\begin{align}
\widehat J^a(z)\widehat J^b(0)
\sim\frac{\delta^{ab}}{z^2}
+\mathrm i\sqrt{\frac{2}{k_i}}\frac{f_i^{ab}{}_c\widehat J^c(0)}{z}.
\end{align}
The matching of the structure-constant term relative to the metric pairings in the sphere amplitude is the same as in~\eqref{eq:sphere-normalization}--\eqref{eq:het-matching}.
It depends only on the double- and simple-pole coefficients of the current OPE, so on each ideal it identifies $\widehat f^{abc}/m_1=\sqrt{2/k_i}\,f_i^{abc}$, or equivalently $q_i=h_i^\vee/k_i$.
This is a matching of cubic couplings; no bound on the current-algebra central charge has been imposed.
Substituting into~\eqref{eq:het-singlet-bound} yields
\begin{align}
\boxed{c_G\equiv\sum_i\frac{k_i\dim\mathfrak g_i}{k_i+h_i^\vee}\le22.}
\end{align}
The left-hand side is the total central charge of the commuting bosonic current algebras, and $22=26-4$ is the left-moving internal central charge of the heterotic string~\cite{Dienes:1996yh}.
We thus recover the Sugawara bound from spacetime positivity through mixing with the common graviton pair.
Here $c_G$ counts the retained semisimple current sector, not any omitted Abelian or other internal currents.
For example, at level one a simple $\mathfrak{so}(N)$ with $N\ge5$ has $c_G=N/2$, giving $N\le44$; for a product of such factors at level one the same condition becomes $\sum_i N_i\le44$.

\paragraph{Type-II branch.}
For $\beta=0$, the crossed metric residues sum to unity and the direct metric contribution is $v_iv_j(z^2-1)/4$.
Since $B_{00--}=0$, the gauge singlets have no transition to $|hh\rangle$.
The spin-zero gauge block is therefore
\begin{align}
\mathbf r^{(\mathbf1),\mathrm{II}}_{m_1^2,0}
&=\operatorname{diag}(1+2q_i)-vv^{\mathsf T}/6\succeq0,
& \sum_i\frac{d_i}{1+2q_i}&\le6.
\label{eq:ii-singlet-bound}
\end{align}
For each ideal, the antisymmetric adjoint state defined by its structure constants mixes with the two gauge--gravity states. With normalized states the first-level spin-one matrix~\eqref{eq:ii-adjoint-matrix} applies with $\chi_1$ replaced by $q_i$, since the color contraction is precisely~\eqref{eq:adjoint-coupling}.
Its determinant requires $q_i\le1$ for every ideal. Hence
\begin{align}
\boxed{\dim\mathfrak g=\sum_i d_i\le18,}
\label{eq:ii-dimension}
\end{align}
with equality requiring $q_i=1$ on all factors. At the minimal super-affine levels $k_i=h_i^\vee$, this reproduces $c_G=\sum_i d_i/2\le9$ for the adjoint-fermion current algebras.

On the heterotic branch, positivity in the symmetric non-singlet channels further requires $q_i\le h_i^\vee$ for each simple factor, where $h_i^\vee$ is the dual Coxeter number of $\mathfrak g_i$.
In Appendix~\ref{app:positivity} we prove that four-point residue positivity at every massive level and spin is equivalent to
\begin{align}
\boxed{\begin{aligned}
\mathrm{Heterotic}\qquad &0<q_i\le h_i^\vee, &\sum_i\frac{d_i}{1+q_i}&\le22,\\[3pt]
\mathrm{Type\text{-}II}\qquad &0<q_i\le1, &\sum_i\frac{d_i}{1+2q_i}&\le6.
\end{aligned}}
\label{eq:semisimple-region}
\end{align}
For $N\ge4$, these conditions reproduce the sharp $\SO(N)$ bounds derived in Sections~\ref{sec:so-positivity} and~\ref{sec:all-levels}.
For $\SO(3)$, they further give $0<\chi\le8$ on the heterotic branch and $0<\chi\le4$ on the type-II branch, completing the non-Abelian results summarized in Table~\ref{tab:so-bounds}.

\section{Discussion}

Six-point $\Rsym$-charge conjugation invariance determines the relative form of the gauge, mixed and pure-gravity amplitudes for compact semisimple gauge algebras with closed massless factorization channels.
With the dispersive assumptions and finite spin support at the first massive level, it selects two branches, realized by heterotic and asymmetric type-II string compactifications.
A central consequence is that a constraint conventionally associated with the worldsheet theory emerges from spacetime unitarity: on the heterotic branch, mixing between the gauge singlets of all simple factors and the common graviton pair recovers the total Sugawara bound $c_G\le22$ at affine-current couplings.
On the type-II branch, positivity requires $\dim\mathfrak g\le18$, reproducing the internal central-charge ceiling at minimal super-affine levels.

These results suggest several directions for refining the connection between the amplitude bootstrap and the string compactification landscape.
A natural next step is to extend the bootstrap to higher points and investigate whether higher-point positivity can further narrow the allowed ranges of $\chi$ in Table~\ref{tab:so-bounds}.
Another open question is whether the master equations can be extended to Abelian factors, for which the commutator-based argument for uniqueness does not apply.

There is also a direct scattering interpretation of central-charge saturation.
Writing $D=\operatorname{diag}(2(1+q_i))$ and $v_i=\sqrt{d_i}$ as in Section~\ref{sec:semisimple-positivity}, the first-level spin-zero residue matrix~\eqref{eq:het-singlet-matrix} has, when the bound~\eqref{eq:het-singlet-bound} is saturated, the null vector
\begin{align}
\begin{pmatrix}D^{-1}v\\-1\end{pmatrix}.
\end{align}
Thus a specific coherent superposition of the gauge singlets and the graviton pair decouples from the spin-zero intermediate states at the first massive level.
In a worldsheet description at $c_G=22$, the internal stress tensor is exhausted by the Sugawara sector, leaving a coset stress tensor of vanishing norm.
It would be interesting to understand whether the null direction of the spacetime residue matrix provides a scattering-amplitude realization of this statement, and whether its consequences can be traced at higher points or higher massive levels.

A further target is the super-affine central-charge bound at nonminimal levels on the type-II branch.
For a super-affine realization at total level $k_i$, the bosonic currents at level $k_i-h_i^\vee$ and adjoint fermions contribute a combined central charge $d_i(3/2-h_i^\vee/k_i)$.
The full internal central-charge condition would therefore read, at the affine-current identification $q_i=h_i^\vee/k_i$,
\begin{align}
\sum_i d_i\left(\frac32-q_i\right)\le9.
\end{align}
Our dimension bound reproduces this condition at minimal super-affine levels, but does not establish it at arbitrary couplings.
Recovering this stronger inequality directly from scattering consistency would be a useful next step.

More generally, it remains to determine which of the continuous families of four-point solutions admit a consistent higher-point completion.
In particular, can higher-point factorization and unitarity recover the quantization of affine levels, rather than taking it as an independent worldsheet input?
The type-II $\SO(6)$ solution provides a sharp test: four-point positivity permits $3/4\le\chi\le1$, whereas the compactification exhibited here realizes $\chi=1$.
If both the super-affine central-charge bound and integral affine levels were recovered, the interval would indeed collapse to this endpoint: $d=15$, $q=\chi$ imply $\chi\ge9/10$, while $\chi=4/k$ at positive integer level $k$ leaves only $k=4$.
The remaining consistency conditions, including the existence of an internal conformal field theory and a suitable modular-invariant completion, are not implied by our four-point analysis.

Finally, it would be valuable to understand the origin and domain of validity of the infrared reflection symmetry itself.
The string sphere provides a mechanism by which the two-derivative selection rule survives higher-derivative corrections, through common internal contractions that constrain the single- and double-trace residues at each massive level.
The genus-one and geometric tree examples in Appendix~\ref{app:string-amplitudes} show why the same low-energy spectrum and two-derivative symmetries need not guarantee this property in a different perturbative expansion.
Identifying the additional physical principles that protect the reflection, and determining how its violation is accommodated by higher-point consistency, may clarify which features of the string landscape can be derived from spacetime scattering alone.

A further interesting direction is to investigate what can be learned from the violation, rather than the preservation, of six-point charge conjugation. Since this symmetry gives rise to nonlinear relations among four-point amplitudes, its violation provides a natural probe of departures from the tree-level string solutions. In particular, one may ask whether the parity-odd six-point data can be used to constrain deformations of the master equations, and whether unitarity bounds the magnitude of such deformations. The spectral interpretation of charge conjugation in terms of conjugate polarization sectors provides a possible starting point for this analysis. Furthermore, since the symmetry can be violated both by string loop corrections and by tree-level exchanges in higher-dimensional geometric descriptions, its violation may offer a means of probing the transition between different regimes of the string compactification landscape.

\smallskip

\noindent{\bf Acknowledgments}
SYZ acknowledges support from the National Natural Science Foundation of China under Grant Nos.~12475074 and 12247103.
The research of Y-t H is supported by Taiwan NSTC Grant No.~112-2628-M-002-003-MY3.
ZHW is grateful to Claudia de Rham and Andrew J. Tolley for their hospitality at Imperial College London, where most of his work on this project was carried out.
We acknowledge the use of ChatGPT in facilitating the derivations. The authors have carefully checked all contents of the manuscript and take full responsibility for the work.

\appendix

\section{Spinor-helicity prefactors}
\label{app:spinor-factors}

In this appendix, we use the spinor-helicity formalism to derive the four-point decomposition of section~\ref{sec:conventions} for each independent color structure,
\begin{align}
\mathcal A_{\bsig_4}=
\underbrace{\PrefC_{\bsig_4}}_{\text{Normalization}}
\quad
\underbrace{\delta^8(Q)}_{\text{Grassmann dependence}}
\quad
\underbrace{\frac{\PrefN_{\bsig_4}}{\PrefD_{\bsig_4}}}_{\text{Spinor prefactor }\PrefK_{\bsig_4}}
\quad
\underbrace{B_{\bsig_4}(s,t)}_{\text{Scalar function}},
\label{eq:spinor-factor}
\end{align}
where we suppress the color tensors and absorb the couplings and overall numerical factors into $\PrefC_{\bsig_4}$.
We choose the numerator $\PrefN_{\bsig_4}$ to carry the required little-group weights and the denominator $\PrefD_{\bsig_4}$ to account for all allowed massless poles.
The resulting scalar function $B_{\bsig_4}$ is analytic near $s=t=0$, and we fix the normalization such that it equals unity at each massless pole whose residue is determined by the minimal cubic couplings.
For a review of the spinor-helicity formalism, see Ref.~\cite{Elvang:2013cua}.

\subsection{Grassmann dependence}

We first show that after extracting $\delta^8(Q)$ as in~\eqref{eq:spinor-factor}, the supersymmetry Ward identities leave no further Grassmann dependence.
Following the argument in section~\ref{sec:six-point-nmhv}, for each flavor $A$, the $\bar Q$ Ward identities restrict the Grassmann dependence to polynomials in linear forms $\theta^A(v)$ with $v\in\ker\widetilde\lambda$, while the factor $\delta^2(Q^A)$ identifies $v\sim v+\lambda^{\mathsf T}w$.
At generic four-point kinematics, both spinor matrices have rank two, so momentum conservation implies
\begin{align}
\operatorname{im}\lambda^{\mathsf T}=\ker\widetilde\lambda,\qquad \dim E=4-2-2=0.
\end{align}
Thus $\widehat{\mathcal A}_4$ is independent of the Grassmann variables.
Since $\delta^8(Q)$ transforms by the square of the flavor determinant, four-point $\mathrm{SU}(4)_{\Rsym}$ invariance follows from supersymmetry alone.

For later use, we recall how to extract component amplitudes from the superamplitude.
Taking the degree-four components on legs $i,j$ selects one factor of $\langle ij\rangle$ from each of the four flavors in $\delta^8(Q)$, giving
\begin{align}
\left.\mathcal A_4\right|_{\xi_i^1\xi_i^2\xi_i^3\xi_i^4\xi_j^1\xi_j^2\xi_j^3\xi_j^4}=\langle ij\rangle^4\widehat{\mathcal A}_4,
\label{eq:component-extraction}
\end{align}
where the other two legs are taken at degree zero.

\subsection{Little-group scaling and spinor numerators}

It remains to determine how the reduced amplitude depends on the spinors.
For each independent color structure, we will take the spinor prefactor in~\eqref{eq:spinor-factor} to be
\begin{align}
\PrefK_{\bsig_4}\equiv\frac{\PrefN_{\bsig_4}}{\PrefD_{\bsig_4}},
\end{align}
where $\PrefN_{\bsig_4}$ is chosen to carry the required little-group weights, while $\PrefD_{\bsig_4}$ is taken to depend only on $s,t$ and is therefore unconstrained by the little group.
We first construct $\PrefN_{\bsig_4}$ and then use massless factorization to determine $\PrefD_{\bsig_4}$ and fix the relative normalization of the amplitudes.

Before determining $\PrefN_{\bsig_4}$, let us briefly recall how the little group acts on spinor-helicity variables.
The little group of a momentum is the subgroup of Lorentz transformations that leave it fixed.
For a massless leg $i$, the corresponding rescaling in chiral superspace is
\begin{align}
\lambda_i\mapsto\tau_i\lambda_i,\qquad \widetilde\lambda_i\mapsto\tau_i^{-1}\widetilde\lambda_i,\qquad \xi_i^A\mapsto\tau_i^{-1}\xi_i^A,
\end{align}
where $\tau_i$ is an arbitrary nonzero complex number.
This rescaling leaves both $p_i$ and $Q^{\alpha A}$ invariant.
Since $\delta^8(Q)$ is invariant, the reduced amplitude inherits the little-group weights of the external superfields in~\eqref{eq:superfields},
\begin{align}
w(\SFV_i)=-2,\qquad w(\SFG_i^+)=-4,\qquad w(\SFG_i^-)=0,
\end{align}
where $w(\SFF_i)\equiv-2h_i$ and $h_i$ is the highest helicity in $\SFF_i$.

We now show why the reduced amplitude depends only on $s,t$ once $\PrefN_{\bsig_4}$ is factored out.
Dividing the reduced amplitude by any nonzero $\PrefN_{\bsig_4}$ with the required weights leaves a Lorentz and little-group invariant.
Since little-group rescalings exhaust the freedom in factorizing each massless momentum into spinors, this invariant depends on the spinors only through the momenta.
At four points, it can therefore depend only on $s,t$, since $u=-s-t$ and momentum conservation implies $\epsilon_{\mu\nu\rho\sigma}p_1^\mu p_2^\nu p_3^\rho p_4^\sigma=0$.

We can therefore choose a numerator that makes the little-group weights manifest.
For four gauge multiplets, we can equivalently define the factor $\omega$ of section~\ref{sec:conventions} by
\begin{align}
\omega\equiv\operatorname{sgn}(i,j,k,l)\frac{[kl]}{\langle ij\rangle},
\end{align}
where $\operatorname{sgn}(i,j,k,l)$ is the sign of the permutation of $(1,2,3,4)$.
Four-point momentum conservation ensures that this definition is consistent for all permutations.\footnote{
Contracting momentum conservation with $\langle i|$ and $|l]$ gives $\langle ij\rangle[jl]+\langle ik\rangle[kl]=0$.
Thus $[kl]/\langle ij\rangle$ changes sign under $j\leftrightarrow k$, while bracket antisymmetry gives the same sign change under $i\leftrightarrow j$ and $k\leftrightarrow l$.
These three exchanges generate all permutations.}
Since $\omega$ is totally antisymmetric and carries weight $-1$ on each leg, we take $\PrefN_{0000}\equiv\omega^2$ as the permutation-invariant numerator for both color structures.

For mixed and pure-gravity amplitudes, we choose representatives with at least one $\SFG^-$ leg and construct $\PrefN_{\bsig_4}$ solely from nonnegative powers of square brackets $[ij]$.
Let $n_{ij}$ denote the number of factors of the form $[ij]$ or $[ji]$ in the monomial.
Since each bracket contributes weight $-1$ to both legs, we require
\begin{align}
\sum_{j\ne i} n_{ij}=-w_i,\qquad i=1,2,3,4,
\end{align}
where $w_i\equiv w(\SFF_i)$.
Choosing a representative with a $\SFG^-$ leg allows us to fix all the exponents from the weights alone.
Label this leg $4$ for convenience.
Since $w_4=0$, we have $n_{14}+n_{24}+n_{34}=0$.
All three exponents are nonnegative, so each must vanish.
Thus $\PrefN_{\bsig_4}\propto[12]^{n_{12}}[13]^{n_{13}}[23]^{n_{23}}$, and the remaining weight equations reduce to
\begin{align}
n_{12}+n_{13}=-w_1,\qquad n_{12}+n_{23}=-w_2,\qquad n_{13}+n_{23}=-w_3.
\end{align}
Solving these equations gives
\begin{align}
n_{12}=\frac{w_3-w_1-w_2}{2},\qquad n_{13}=\frac{w_2-w_1-w_3}{2},\qquad n_{23}=\frac{w_1-w_2-w_3}{2},
\end{align}
which fixes the numerator up to an overall constant.
The following table lists the resulting numerators, with the legs relabeled as needed, together with their CPT conjugates.
\begin{align}
\paperarraystyle
\begin{array}{@{}ccccc@{}}
\toprule
\bsig_4 & (w_1,w_2,w_3,w_4) & \PrefN_{\bsig_4}
& \overline{\bsig}_4 & \PrefN_{\overline{\bsig}_4}\\
\midrule
0000 & (-2,-2,-2,-2) & \omega^2
& 0000 & \omega^4\omega^{-2}=\omega^2\\
\midrule
000- & (-2,-2,-2,0) & [12][13][23]
& 000+ & \omega^4\langle12\rangle\langle13\rangle\langle23\rangle\\
00-- & (-2,-2,0,0) & [12]^2
& 00++ & \omega^4\langle12\rangle^2\\
00-+ & (-2,-2,0,-4) & [14]^2[24]^2
& 00+- & \omega^4\langle14\rangle^2\langle24\rangle^2=[13]^2[23]^2\\
\midrule
--++ & (0,0,-4,-4) & [34]^4
& ++-- & \omega^4\langle34\rangle^4=[12]^4\\
-+++ & (0,-4,-4,-4) & [23]^2[24]^2[34]^2
& +--- & \omega^4\langle23\rangle^2\langle24\rangle^2\langle34\rangle^2\\
---- & (0,0,0,0) & 1
& ++++ & \omega^4\\
\bottomrule
\end{array}
\label{eq:spinor-numerators}
\end{align}

To obtain the CPT-conjugate numerators in the last column, consider the bracket exchange $\mathscr X:\langle ij\rangle\leftrightarrow[ij]$.
This exchange reverses all little-group weights at fixed leg order, whereas the weights of CPT-conjugate superfields sum to $-4$ on each leg.
Since $\omega$ carries weight $-1$ on each leg, we choose $\PrefN_{\overline{\bsig}_4}\equiv\omega^4\,\mathscr X(\PrefN_{\bsig_4})$,
where $\overline{\bsig}_4$ denotes the CPT-conjugate assignment obtained by exchanging $+$ and $-$ while keeping $0$ fixed.

\subsection{Massless factorization}

Having fixed the numerators $\PrefN_{\bsig_4}$ by little-group scaling, we now use massless factorization to determine the denominators $\PrefD_{\bsig_4}$ and constrain the relative normalizations $\PrefC_{\bsig_4}$.
For each color structure, we include one factor of $s$, $t$ or $u$ in $\PrefD_{\bsig_4}$ for each allowed massless channel, setting $\PrefD_{\bsig_4}\equiv1$ if none is allowed.

A massless channel is allowed if the four-point amplitude can factorize into two three-point amplitudes through conjugate internal multiplets.
Since sewing removes $4$ Grassmann variables, the four-point Grassmann degree $8$ requires one three-point MHV amplitude of degree $8$ and one three-point anti-MHV amplitude of degree $4$.

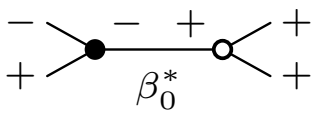
\begin{figure}[htbp]
\centering
\begingroup
\small
\newcommand{\cutpair}[5]{\cutdraw#1{#2}{#3}#4{#5}}
\newcommand{\cutdraw}[7]{
  \begin{tikzpicture}[baseline=-.5ex,x=1pt,y=1pt,line cap=round,
                      every node/.style={inner sep=0pt}]
    \draw[line width=.45pt] (-21,5) -- (-12,0) -- (-21,-5)
      (21,5) -- (12,0) -- (21,-5) (-12,0) -- (12,0);
    \fill (-12,0) circle (1.95pt);
    \draw[fill=white,line width=.7pt] (12,0) circle (1.65pt);
    \node at (-26,5) {$\scriptstyle#1$};
    \node at (-26,-5) {$\scriptstyle#2$};
    \node at (26,5) {$\scriptstyle#5$};
    \node at (26,-5) {$\scriptstyle#6$};
    \node at (-6,4.8) {$\scriptstyle#3$};
    \node at (6,4.8) {$\scriptstyle#4$};
    \if\relax\detokenize{#7}\relax
      \path (-30,-8.5) rectangle (30,8.5);
    \else
      \node at (0,-7.5) {$\scriptstyle#7$};
      \path (-30,-12) rectangle (30,8.5);
    \fi
  \end{tikzpicture}
}
\newcommand{\cutstack}[2]{\vcenter{\hbox{#1}\kern4pt\hbox{#2}}}
\newcommand{\cutnone}{\text{---}}
$
\paperarraystyle
\setlength{\arraycolsep}{5pt}
\setlength{\aboverulesep}{3pt}
\setlength{\belowrulesep}{3pt}
\begin{array}{@{}cccccc@{}}
\toprule
\bsig_4 & \text{Overall factor} & s & t & u & \PrefD_{\bsig_4}\\
\midrule
0000 & -g_{\ST}^2\tr(1234)
& \cutpair{00}{0}{0}{00}{}
& \cutpair{00}{0}{0}{00}{}
& \cutnone & st\\
\midrule[.25pt]
0000 & -g_{\DT}^2\tr(12)\tr(34)
& \cutpair{00}{-}{+}{00}{}
& \cutnone & \cutnone & s\\
\midrule
000- & -\i\sqrt2\,g_{\ST}g_{\DT}\tr(123)
& \cutpair{0-}{0}{0}{00}{}
& \cutpair{0-}{0}{0}{00}{}
& \cutpair{0-}{0}{0}{00}{} & stu\\
\midrule[.25pt]
00{-}{-} & g_{\DT}^2\delta^{a_1a_2}
& \cutpair{--}{-}{+}{00}{\beta_0}
& \cutnone & \cutnone & s\\
\midrule[.25pt]
00{-}{+} & g_{\DT}^2\delta^{a_1a_2}
& \cutstack{\cutpair{00}{-}{+}{-+}{}}{\cutpair{-+}{-}{+}{00}{}}
& \cutpair{0-}{0}{0}{0+}{}
& \cutpair{0-}{0}{0}{0+}{} & stu\\
\midrule
{-}{-}{+}{+} & g_{\DT}^2
& \cutstack{\cutpair{--}{+}{-}{++}{}}{\cutpair{--}{-}{+}{++}{-|\beta_0|^2tu}}
& \cutpair{-+}{-}{+}{-+}{}
& \cutpair{-+}{-}{+}{-+}{} & stu\\
\midrule[.25pt]
{-}{+}{+}{+} & -g_{\DT}^2
& \cutpair{-+}{-}{+}{++}{\beta_0^*}
& \cutpair{-+}{-}{+}{++}{\beta_0^*}
& \cutpair{-+}{-}{+}{++}{\beta_0^*} & stu\\
\midrule[.25pt]
{-}{-}{-}{-} & g_{\DT}^2
& \cutnone & \cutnone & \cutnone & 1\\
\bottomrule
\end{array}
$
\par
\endgroup
\caption{Massless factorization of the four-point amplitudes.
The second column includes the color tensor and the normalization $\PrefC_{\bsig_4}$.
Filled and open circles denote MHV and anti-MHV three-point vertices, respectively.
The labels above each propagator identify the conjugate internal multiplets.
The factors below give the curvature-squared contributions to $B_{\bsig_4}$ on the corresponding pole.}
\label{fig:massless-poles}
\end{figure}

Among the three-point MHV vertices, the Yang--Mills vertex $(000)$ carries the coupling $g_{\mathrm{YM}}$, while the minimal gravitational vertices $(00-)$ and $(--+)$ share the coupling $g_{\DT}$.
For the curvature-squared vertex $(---)$, we write the coupling as $g_{\DT}\beta_0$, where $\beta_0$ has mass dimension $-2$.
The anti-MHV vertices and their couplings follow by CPT conjugation.
For example, the $s$ channel of $(00--)$ admits $(---)\times(00+)$, whereas either crossed channel would require two MHV vertices $(00-)$.
Figure~\ref{fig:massless-poles} summarizes the possible factorizations in each channel and the resulting denominators.

Two points concerning the normalizations in figure~\ref{fig:massless-poles} deserve comment.
First, the $s$-channel gauge exchange carries the color factor $f^{a_1a_2m}f^{a_3a_4m}=2[\tr(1342)-\tr(1234)]$, so comparison with~\eqref{eq:gauge-traces} gives $g_{\mathrm{YM}}=g_{\ST}/\sqrt2$ up to a sign.
Using $\tr(123)=\i f^{a_1a_2a_3}/2$, we thus obtain the overall factor $g_{\mathrm{YM}}g_{\DT}f^{a_1a_2a_3}=-\i\sqrt2\,g_{\ST}g_{\DT}\tr(123)$ for $000\pm$ in~\eqref{eq:helicity-factors}.
Second, the six-point master equation in the mixed sector fixes $\beta_0=\beta_0^*=\beta\equiv a_{0,0}^{\DT}$, as shown in~\eqref{eq:two-gravity}.
The spinor prefactors entering the sewing formula~\eqref{eq:sewn-residue} are obtained by dividing $\PrefK_{\bsig_4}$ by $\omega^2$, with CPT conjugation simply exchanging angle and square brackets.

It remains to establish analyticity of $B_{\bsig_4}$ by showing that, for each massless channel, there exists a component amplitude whose numerator is generically nonzero on one of the two kinematic branches.
For each mixed or pure-gravity representative in~\eqref{eq:spinor-numerators}, the numerator is a product of square brackets involving at most three legs.
For any partition $(ij)\mid(kl)$, we may therefore choose $i$ to be a leg absent from the numerator, so that $[ij]$ does not appear.
At a generic point on the branch $[ij]=\langle kl\rangle=0$, all other square brackets and $\langle ij\rangle$ are nonzero.
Extracting the degree-$4$ components on legs $i,j$ as in~\eqref{eq:component-extraction} thus gives a nonvanishing numerator $\langle ij\rangle^4\PrefN_{\bsig_4}$.
For the CPT conjugate, we instead choose the opposite branch $\langle ij\rangle=[kl]=0$ and extract the degree-$4$ components on legs $k,l$, using $\langle kl\rangle^4\omega^4=[ij]^4$.
Any massless pole of $B_{\bsig_4}$ would therefore produce either a higher-order pole in an allowed channel or a pole in a forbidden channel, contrary to tree-level locality.
Meromorphicity and the mass gap then imply analyticity near $s=t=0$.

\section{Discrete symmetries of six-point amplitudes}
\label{app:six-point-symmetries}

In this appendix, we establish the implications among the three discrete symmetries in~\eqref{eq:symmetry-chain}. We also show that $\Cha$ invariance makes the $(3,3,3,3)$ sector an $\mathrm{SU}(4)_{\Rsym}$ singlet and give local counterexamples to both converse implications. Finally, we examine how $\Cha$ invariance constrains massive pole residues at six and four points.

\subsection{\texorpdfstring{$\Cha\Rightarrow\mathrm{SU}(4)_{\Rsym}\Rightarrow\ZtwoR$}{C implies SU(4) R-symmetry and hence Z2 R-symmetry}}
\label{app:c-implies-su4}

In Section~\ref{sec:regular-cancellation}, we used the signed flavor exchange $\Rflip$ to eliminate regular contributions in the collinear limit. We now show that $\Rflip$ invariance follows from $\Cha$ invariance, supersymmetry and Bose symmetry. At first sight, the charge-conjugation condition~\eqref{eq:c-invariance} gives only one equation for the sixteen independent Ward coefficients $C_{abcd}$ in~\eqref{eq:nmhv-ward}. The key observation is that Bose symmetry allows us to obtain many more equations for the same sixteen coefficients by permuting the six flavor pairs. As we will see, these equations are sufficiently restrictive to make the entire $(3,3,3,3)$ sector of the six-point superamplitude an $\mathrm{SU}(4)_{\Rsym}$ singlet.

To see this, let $\rho\in S_6$ be a permutation of the six external legs. Since~\eqref{eq:c-invariance} holds for arbitrary external data, Bose symmetry allows us to permute the six flavor pairs at fixed momenta, multiplet labels and colors, giving
\begin{align}
\mathcal A_{\bsig_6}[\rho\overline S](\bp)
&=\mathcal A_{\bsig_6}[\rho S](\bp),
\qquad \rho\in S_6,
\end{align}
where $(\rho X)_{\rho(i)}=X_i$. Since all these components are extracted from the same superamplitude at fixed external data, they share the same Ward coefficients $C_{abcd}$. Only the minors entering the flavor projection~\eqref{eq:flavor-products} change under the permutation, according to $d_{ijk}\to d_{\rho(i)\rho(j)\rho(k)}$. We thus obtain a system of linear equations for the same sixteen coefficients,
\begin{align}
C_{abcd}\bigl[F_{\rho\overline S}(v^a,v^b,v^c,v^d)
-F_{\rho S}(v^a,v^b,v^c,v^d)\bigr]&=0.
\label{eq:c-constraints}
\end{align}

Recall from~\eqref{eq:r-flip} that $\Rflip$ invariance requires $C_{abcd}=C_{abdc}$. Our strategy is to first combine the equations in~\eqref{eq:c-constraints} into a system involving only the four differences $C_{ab12}-C_{ab21}$, and then show that this system has full rank. To obtain these differences by subtraction, we look for a permutation that exchanges the last two arguments of both $F_S$ and $F_{\overline S}$. Let $\kappa=(2\,3)(4\,6)\in S_6$ denote the permutation of external leg labels that exchanges $2\leftrightarrow3$ and $4\leftrightarrow6$. Its action on the minors can be read off directly from~\eqref{eq:flavor-products}. For both $S$ and $\overline S$, it reverses the sign of each of the first two minors. It also exchanges the last two minors according to $d_{245}\leftrightarrow-d_{356}$ for $S$ and $d_{136}\leftrightarrow d_{124}$ for $\overline S$. The signs therefore cancel in both products, giving
\begin{align}
F_{\rho\kappa X}(v^a,v^b,v^c,v^d)
&=F_{\rho X}(v^a,v^b,v^d,v^c),
\qquad X=S,\overline S.
\end{align}
Subtracting the equation for $\rho\kappa$ from that for $\rho$ in~\eqref{eq:c-constraints} and relabeling the summation indices $c\leftrightarrow d$ in the former, we obtain
\begin{align}
(C_{abcd}-C_{abdc})
\bigl[F_{\rho\overline S}(v^a,v^b,v^c,v^d)
-F_{\rho S}(v^a,v^b,v^c,v^d)\bigr]&=0.
\end{align}
We are thus left with a homogeneous system of linear equations for the four differences $C_{ab12}-C_{ab21}$, with $a,b=1,2$.

It remains to show that the system has full rank at generic kinematics. In the Ward basis $v^1=\nu_{345}$ and $v^2=\nu_{346}$, each $4\times4$ minor is a polynomial in the external spinors. Hence a minor that is nonzero at one momentum-conserving point is generically nonzero. We choose
\begin{align}
\lambda&=\begin{pmatrix}1&0&0&1&0&1\\0&1&-1&0&1&-1\end{pmatrix},
&
\widetilde\lambda&=\begin{pmatrix}1&0&1&0&0&-1\\-1&1&0&1&-1&0\end{pmatrix}.
\label{eq:rank-test}
\end{align}
Taking $\rho=(3\,5),(1\,5),\mathrm{id},(1\,2)$, we find that the corresponding minor has determinant $2$. Thus $C_{ab12}=C_{ab21}$ at generic kinematics, establishing the $\Rflip$ invariance required for the master equation.

Although $\Rflip$ invariance suffices for the master equation, the same argument actually establishes the full $\mathrm{SU}(4)_{\Rsym}$ invariance of the $(3,3,3,3)$ sector. Indeed, since $S$ contains all six flavor pairs, relabeling the four flavors permutes the entries of $S$ and $\overline S$ in the same way. For each adjacent flavor transposition, the sign from exchanging two Grassmann blocks of degree three cancels the sign from reversing the corresponding flavor pair. Thus permuting the four indices of $C_{abcd}$ simply permutes the equations in~\eqref{eq:c-constraints}. Applying the same argument to every pair of indices gives $C_{abcd}=C_{(abcd)}$. By Grassmann antisymmetry, we can therefore write
\begin{align}
\widehat{\mathcal A}_6
&=\frac{1}{4!}C_{abcd}\,\varepsilon_{ABCD}\,
\theta^A(v^a)\theta^B(v^b)\theta^C(v^c)\theta^D(v^d),
\label{eq:su4-singlet}
\end{align}
which is manifestly $\mathrm{SU}(4)_{\Rsym}$ invariant. At generic kinematics, $\Cha$ imposes one further constraint on the five $\mathrm{SU}(4)_{\Rsym}$ singlet coefficients, leaving four independent structures.

\subsection{\texorpdfstring{$\Par\Rightarrow\Cha$}{P implies C}}

We now show that spacetime parity $\Par$ implies $\Rsym$-charge conjugation $\Cha$. This may seem surprising since $\Par$ leaves the flavor assignments unchanged. The implication holds because supersymmetry relates different flavor components of the same superamplitude.

To make use of supersymmetry, we would like to express the parity condition~\eqref{eq:parity} as a constraint on a single supersymmetric polynomial. Simply subtracting the two superamplitudes does not work, since $\Par$ exchanges $\lambda$ and $\widetilde\lambda$ and hence changes the Ward identities. We can compensate for this exchange by introducing the Grassmann Fourier transform $\star$, which interchanges Grassmann multiplication and differentiation. For each flavor $A$, $\star$ maps a Grassmann monomial to its complement, up to a sign determined by the ordering of the variables.\footnote{For the cubic monomials of interest, we choose the convention $\star(\xi_l^A\xi_m^A\xi_n^A)=\varepsilon_{ijklmn}\xi_i^A\xi_j^A\xi_k^A$, where $ijk$ and $lmn$ are complementary ordered triples of external legs, with $\varepsilon_{123456}=1$ and no summation over repeated indices. For example, $\star(\xi_2^A\xi_3^A\xi_5^A)=-\xi_1^A\xi_4^A\xi_6^A$.} This motivates us to consider the difference
\begin{align}
\Delta&\equiv\mathcal A_{\bsig_6}(\bp)
-\star\mathcal A_{\overline{\bsig}_6}(\Par\bp).
\end{align}
Here $\star$ acts on the full superamplitude, including the supercharge delta function. Since it maps degree $k$ to $6-k$ for each flavor, it preserves the $(3,3,3,3)$ sector. Thus $\Delta$ satisfies the same Ward identities as $\mathcal A_{\bsig_6}(\bp)$ in this sector.

Let us now examine what $\Par$ invariance implies for $\Delta$. The signs from the four flavors cancel, so $\star$ simply exchanges the two components, $(\star\mathcal A)[S]=\mathcal A[\overline S]$. Using Bose symmetry as in Appendix~\ref{app:c-implies-su4}, we find for any $\rho\in S_6$
\begin{align}
\Delta[\rho S]
&=\mathcal A_{\bsig_6}[\rho S](\bp)
-\mathcal A_{\overline{\bsig}_6}[\rho\overline S](\Par\bp)\nonumber\\
&\overset{\Par}{=}\mathcal A_{\bsig_6}[\rho S](\bp)
-\mathcal A_{\bsig_6}[\rho\overline S](\bp)
=-\Delta[\rho\overline S].
\label{eq:parity-pair}
\end{align}
On the other hand, $\Cha$ invariance amounts to $\Delta[S]=0$, since $\Delta[S]=-\PC[\mathcal A_{\bsig_6}(\bp)]$. For a general Grassmann polynomial, the two complementary components could sum to zero without vanishing individually. Here, however, supersymmetry relates all these components through the same sixteen Ward coefficients of $\Delta$. We now show that~\eqref{eq:parity-pair} forces all sixteen coefficients to vanish.

Denoting the Ward coefficients of $\Delta$ by $D_{abcd}$, we can rewrite~\eqref{eq:parity-pair} using~\eqref{eq:flavor-products} as
\begin{align}
D_{abcd}\bigl[F_{\rho S}(v^a,v^b,v^c,v^d)
+F_{\rho\overline S}(v^a,v^b,v^c,v^d)\bigr]&=0.
\end{align}
As in Appendix~\ref{app:c-implies-su4}, it suffices to establish full rank at a single momentum-conserving point. At~\eqref{eq:rank-test}, we choose the sixteen permutations
\begin{align}
\rho_{rs}&=(1\,2\,6\,3\,5)^r(1\,5\,4\,2\,3\,6)^s,\qquad 0\leq r,s\leq3,
\end{align}
with the rightmost permutation acting first. The resulting coefficient matrix has determinant $-16$ when the rows $(r,s)$ and columns $(a,b,c,d)$ are ordered lexicographically. Hence $\Delta=0$ at generic kinematics throughout the $(3,3,3,3)$ sector. In particular, $\PC[\mathcal A_{\bsig_6}(\bp)]=-\Delta[S]=0$, establishing $\Cha$ invariance. 

\subsection{\texorpdfstring{$\mathrm{SU}(4)_{\Rsym}\nRightarrow\Cha$ and $\Cha\nRightarrow\Par$}{SU(4) R-symmetry does not imply C and C does not imply P}}

We now show that neither implication can be reversed in general. Both counterexamples can be constructed from the same family of local superamplitudes with six external gauge multiplets.

For each triple $I=(i,j,k)$, let $J=(l,m,n)$ denote its complement. Using $\Gamma_{ijk}^A$ defined in~\eqref{eq:grassmann-triple}, we construct
\begin{align}
\mathcal V[w]&=\delta^8(Q)\sum_{I|J}w(I,J)\,f_I f_J L_I\widetilde L_J\prod_{A=1}^4\Gamma_I^A,
\label{eq:contact-family}
\end{align}
where $f_I=f^{a_i a_j a_k}$, $L_I=\langle ij\rangle\langle jk\rangle\langle ki\rangle$ and $\widetilde L_I=[ij][jk][ki]$, and similarly for $J$. We take $w(I,J)$ to be a polynomial in the Mandelstam invariants symmetric within each triple. The Grassmann factor ensures supersymmetry and $\mathrm{SU}(4)_{\Rsym}$ invariance, while the spinor factors supply the correct little-group weights and compensate for the antisymmetry of the color factors. Summing over all twenty choices of $I$ ensures Bose symmetry without requiring $w(I,J)=w(J,I)$.

To see how the choice of $w$ affects $\Cha$ invariance, we evaluate $\PC\mathcal V[w]$. The Grassmann structure is precisely the one appearing in~\eqref{eq:cut-projection}. Combining the contributions from $I|J$ and $J|I$, we obtain
\begin{align}
\PC\mathcal V[w]
&=\frac12\sum_{I|J}\operatorname{sgn}(I,J)
\bigl[w(I,J)-w(J,I)\bigr]f_I f_J\,s_I
\prod_{a<b\in I}s_{ab}\prod_{a<b\in J}s_{ab}.
\label{eq:contact-projection}
\end{align}
where $\operatorname{sgn}(I,J)$ is the sign of the permutation $(i,j,k,l,m,n)$ and $s_I=s_{ijk}=s_J$. Thus any symmetric choice of $w$ preserves $\Cha$, while an antisymmetric choice can violate it.

We next check that the sum in~\eqref{eq:contact-family} does not vanish identically. We choose the six external colors $(J_{12},J_{23},J_{31},J_{45},J_{56},J_{64})$ in two commuting $\mathfrak{so}(3)$ subalgebras, where $J_{ab}=E_{ab}-E_{ba}$ up to an overall normalization. Only $123|456$ and its reverse contribute, the former to $S$ and the latter to $\overline S$. For $w=1$, we find
\begin{align}
\mathcal V[1][S]=\mathcal V[1][\overline S]
&=-f_{123}f_{456}\,s_{123}
\prod_{a<b\in\{1,2,3\}}s_{ab}
\prod_{a<b\in\{4,5,6\}}s_{ab}.
\label{eq:contact-components}
\end{align}

\smallskip
\noindent\emph{Continuous R-symmetry does not imply charge conjugation.}
Choose $w(I,J)=h_I-h_J$ with $h_I=s_{ij}^2+s_{jk}^2+s_{ki}^2$. The two components in~\eqref{eq:contact-components} then acquire opposite weights. Thus $\mathcal V[w]$ violates $\Cha$ at generic kinematics while preserving the full $\mathrm{SU}(4)_{\Rsym}$ symmetry.

\smallskip
\noindent\emph{Charge conjugation does not imply spacetime parity.}
For $w=1$, $\mathcal V[1]$ preserves $\Cha$ for arbitrary colors by~\eqref{eq:contact-projection}. We multiply it by the permutation-invariant pseudoscalar
\begin{align}
\Omega(\bp)&=\sum_{\substack{i,j,k,l\\\mathrm{distinct}}}
s_{ij}s_{jk}s_{kl}\,
\varepsilon_{\mu\nu\rho\sigma}p_i^\mu p_j^\nu p_k^\rho p_l^\sigma,
\end{align}
where the sum runs over all ordered quadruples. This preserves supersymmetry, Bose symmetry and $\Cha$ invariance. Since the component in~\eqref{eq:contact-components} is parity even and generically nonzero, $\Omega\mathcal V[1]$ violates $\Par$ invariance.\footnote{To verify that both counterexamples are nonzero, consider the outgoing null momenta
\[
(p_1,\ldots,p_6)=
\begin{pmatrix}
-1&-1&-3&1&1&3\\
0&0&2&0&1&-3\\
0&-1&2&-1&0&0\\
-1&0&1&0&0&0
\end{pmatrix}.
\]
At this point, the component in~\eqref{eq:contact-components} is nonzero, $h_{123}-h_{456}=-16$ and $\Omega=27136$ for $\varepsilon_{0123}=1$.}

\section{Consistency checks for mixed six-point amplitudes}

The remaining equations for two and four external gravity multiplets follow from the mixed solution~\eqref{eq:two-gravity} and the linear constraints~\eqref{eq:gravity-relations}.

\subsection{Two external gravity multiplets}
\label{app:two-gravity}

\paragraph{The $\tr(12)\tr(34)$ projection.}
Section~\ref{sec:mixed} used only the odd equation for $\widehat{\mathcal A}_{0000+-}$ in this projection.
In the even equation of~\eqref{eq:cuts-0000pm}, the $143\mid256$ and $243\mid156$ contributions sum to $-(x_2+x_3)^2\bar{B}^{\DT}(x_2)$.
Using $\bar{B}_{00+-}=\bar{B}_{00-+}=1$ and $\bar{B}^{\DT}(s)=1/(1+\beta s)$, the equation reduces to
\begin{align}
\bar{B}_{00++}(x_2,x_3)\bar{B}_{00--}(x_2+x_3,x_1)=\beta^2\bar{B}^{\DT}(x_2)\bar{B}^{\DT}(x_2+x_3),
\end{align}
as required by $\bar{B}_{00++}(s,t)=\bar{B}_{00--}(s,t)=\beta\bar{B}^{\DT}(s)$.

For $\widehat{\mathcal A}_{0000++}$, the same cuts give
\begin{align}
\paperarraystyle
\setlength{\arraycolsep}{3pt}
\begin{array}{@{}ccccccc@{}}
\toprule
\multicolumn{7}{c}{\widehat{\mathcal A}_{0000++}\qquad \ColC=\tr(12)\tr(34)\qquad \text{\textbf{Prefactor}}\quad -\dfrac{g_{\DT}^4[56]^2}{x_2x_3}}\\[5pt]
\midrule
T & w_T & \tau & \bar{B}_{\mathrm L} & \bar{B}_{\mathrm R} & P_{T,\tau} & \KinEps_{1234}Q_{T,\tau}\\
\midrule
123\mid456 & x_2+x_3 & 0 & \DT[2+3] & (00++)[3,2] & x_2 & 0\\
143\mid256 & x_1+x_3 & 0 & \DT[2] & (00++)[3,1] & x_1+x_3 & 0\\
243\mid156 & x_3+x_4 & 0 & \DT[2] & (00++)[3,4] & x_3+x_4 & 0\\
\midrule
453\mid126 & x_1+x_4 & + & 1 & (00++)[2+3,1] & x_1+x_4 & 0\\
453\mid126 & x_1+x_4 & - & (00++)[2,3] & 1 & x_2 & 0\\
\bottomrule
\end{array}
\label{eq:cuts-0000pp}
\end{align}
The odd equation vanishes term by term.
In the even equation, the three gauge exchanges sum to
\begin{align}
\beta\bar{B}^{\DT}(x_3)\bigl[x_2\bar{B}^{\DT}(x_2+x_3)+(x_3-x_2)\bar{B}^{\DT}(x_2)\bigr]=\beta x_3\bar{B}^{\DT}(x_2)\bar{B}^{\DT}(x_2+x_3).
\end{align}
The two gravity exchanges give the opposite contribution.

\paragraph{The $\tr(1423)$ projection.}
The single-trace projection provides an independent check of the relative normalization of the four-point amplitudes.
In contrast to the double-trace projection, it also receives contributions from gauge cuts with legs $5,6$ on opposite sides.
The master equation for $\widehat{\mathcal A}_{0000+-}$ thus relates $\widehat{\mathcal A}_{0000}\widehat{\mathcal A}_{00+-}$ to $\widehat{\mathcal A}_{000+}\widehat{\mathcal A}_{000-}$.
We show a representative cut for each product below.

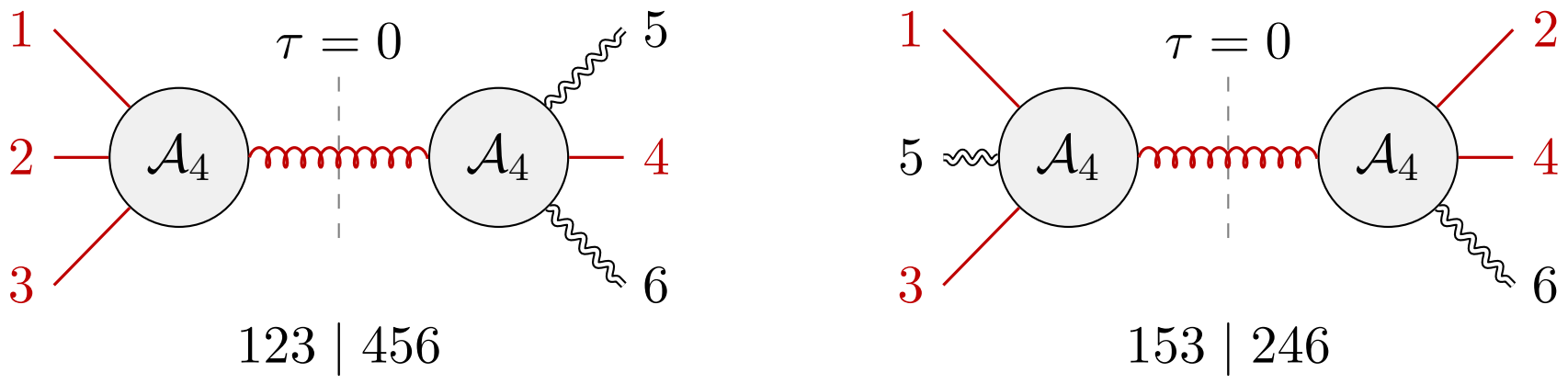
\begin{center}
\begin{tikzpicture}[
  blob/.style={circle,draw,fill=black!6,minimum size=10mm,inner sep=0pt},
  gauge/.style={red!75!black,semithick},
  gluon/.style={gauge,decorate,decoration={coil,aspect=.55,segment length=3.6pt,amplitude=2pt}},
  grav/.style={double,double distance=.8pt,decorate,decoration={snake,amplitude=1pt,segment length=4pt}}]
\foreach \dx/\legL/\styleL/\legR/\styleR/\cut in
  {0/2/gauge/5/grav/{123\mid456},6.4/5/grav/2/gauge/{153\mid246}}{
  \begin{scope}[xshift=\dx cm]
    \node[blob] (L) at (-1.15,0) {$\mathcal A_4$};
    \node[blob] (R) at (1.15,0) {$\mathcal A_4$};
    \draw[dashed,gray] (0,-.58)--(0,.58);
    \draw[gauge] (L)--(-2.05,.92) node[left] {$1$};
    \draw[\styleL] (L.west)--(-2.05,0) node[left] {$\legL$};
    \draw[gauge] (L)--(-2.05,-.92) node[left] {$3$};
    \draw[\styleR] (R)--(2.05,.92) node[right] {$\legR$};
    \draw[gauge] (R.east)--(2.05,0) node[right] {$4$};
    \draw[grav] (R)--(2.05,-.92) node[right] {$6$};
    \draw[gluon] (L.east)--(R.west);
    \node[above] at (0,.58) {$\tau=0$};
    \node at (0,-1.38) {$\cut$};
  \end{scope}
}
\end{tikzpicture}
\end{center}

It suffices to consider $\tr(1423)$, since permutations of legs $1,2,4$ generate the other two single traces.
For the $i53\mid jk6$ cuts with internal gauge leg $m$, sewing the color factors in~\eqref{eq:helicity-factors} gives
\begin{align}
-2\sum_{a_m}\tr(i3m)\tr(jkm)=\tr(ijk3)-\tr(i3jk).\nonumber
\end{align}
Thus the coefficient of $\tr(1423)$ is $-1$ for the $153$ and $253$ cuts and vanishes for the $453$ cut.

After removing the common dressing factor~\eqref{eq:cut-dressing}, we obtain the following weighted contributions, with $k_h^\pm(i,j)$ defined in~\eqref{eq:one-gravity-factors}.\footnote{For $(i,j)=(1,2),(2,1)$, the $i53\mid j46$ cut gives $-k_5^+(i,3)k_6^{\sigma_6}(j,4)/s_{i5}$ since $s_{i5}=-s_{j4}$.
For $\sigma_6=-$, Schouten and momentum conservation give $k_5^+(i,3)k_6^-(j,4)=x_2\langle6|p_i|5]^2+s_{i5}\langle6|p_i|5]\langle6|p_4|5]$.
For $\sigma_6=+$, use~\eqref{eq:cut-weight} with $j43\mid i56$.}
\begin{align}
\paperarraystyle
\begin{array}{@{}cccc@{}}
\toprule
\multicolumn{4}{c}{\widehat{\mathcal A}_{0000\sigma_5\sigma_6}\qquad \ColC=\tr(1423)\qquad \text{\textbf{Prefactor}}\quad -\dfrac{g_{\ST}^2g_{\DT}^2}{x_1x_2x_3x_4}}\\[5pt]
\midrule
T & w_T & 0000+- & 0000++\\
\midrule
123\mid456 & x_2+x_3 & -\langle64\rangle^2[45]^2 & \beta x_2s_{12}[56]^2\bar B^{\DT}(x_3)\\[3pt]
143\mid256 & x_1+x_3 & \dfrac{x_2\langle62\rangle^2[25]^2}{s_{25}} & \beta x_2x_1[56]^2\bar B^{\DT}(x_3)\\[7pt]
243\mid156 & x_3+x_4 & \dfrac{x_2\langle61\rangle^2[15]^2}{s_{15}} & \beta x_2x_4[56]^2\bar B^{\DT}(x_3)\\[5pt]
\midrule
153\mid246 & x_1+x_2 & -\dfrac{k_5^+(1,3)k_6^-(2,4)}{s_{15}} & -\dfrac{[56]^2\KinEps_{1234}}{2x_3}\\[7pt]
253\mid146 & x_2+x_4 & -\dfrac{k_5^+(2,3)k_6^-(1,4)}{s_{25}} & \dfrac{[56]^2\KinEps_{1234}}{2x_3}\\[5pt]
\bottomrule
\end{array}\nonumber
\end{align}
For $0000+-$, the $1/s_{15}$ and $1/s_{25}$ terms cancel pairwise, leaving $-\langle6|p_4|5]\langle6|p_1+p_2+p_4|5]=0$ by momentum conservation and $p_3=p_6$.
For $0000++$, the first three rows sum to zero by $s_{12}+x_1+x_4=0$, while the last two cancel by antisymmetry.
The remaining helicity assignments in both projections follow by exchanging angle and square brackets.
This confirms the relative normalization of the mixed and pure-gauge amplitudes.
In Appendix~\ref{app:semisimple}, we exploit the same cancellation to constrain the four-gauge amplitude for general semisimple gauge algebras, without relying on a trace decomposition.

\subsection{Four external gravity multiplets}
\label{app:four-gravity}

In the $\tr(12)$ projection of $\widehat{\mathcal A}_{00\sigma_3\sigma_4\sigma_5\sigma_6}$, the cuts $123\mid456$ and $453\mid126$ keep both gauge legs on the same side and exchange a gravity multiplet.
The other four cuts exchange a gauge multiplet.

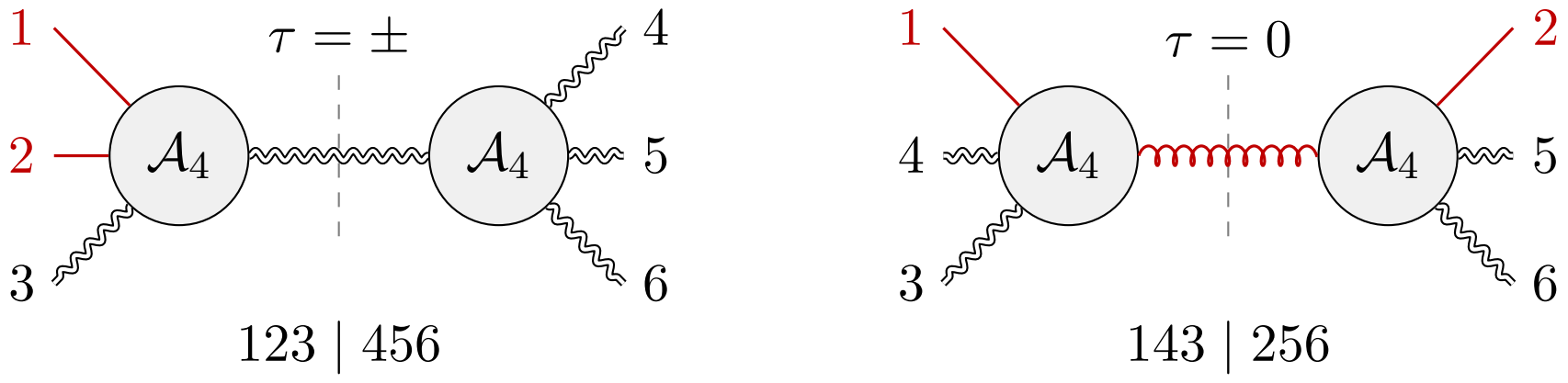
\begin{center}
\begin{tikzpicture}[
  blob/.style={circle,draw,fill=black!6,minimum size=10mm,inner sep=0pt},
  gauge/.style={red!75!black,semithick},
  gluon/.style={gauge,decorate,decoration={coil,aspect=.55,segment length=3.6pt,amplitude=2pt}},
  grav/.style={double,double distance=.8pt,decorate,decoration={snake,amplitude=1pt,segment length=4pt}}]
  \begin{scope}[xshift=0cm]
    \node[blob] (L) at (-1.15,0) {$\mathcal A_4$};
    \node[blob] (R) at (1.15,0) {$\mathcal A_4$};
    \draw[dashed,gray] (0,-.58)--(0,.58);
    \draw[gauge] (L)--(-2.05,.92) node[left] {$1$};
    \draw[gauge] (L)--(-2.05,0) node[left] {$2$};
    \draw[grav] (L)--(-2.05,-.92) node[left] {$3$};
    \draw[grav] (R)--(2.05,.92) node[right] {$4$};
    \draw[grav] (R)--(2.05,0) node[right] {$5$};
    \draw[grav] (R)--(2.05,-.92) node[right] {$6$};
    \draw[grav] (L.east)--(R.west);
    \node[above] at (0,.58) {$\tau=\pm$};
    \node at (0,-1.38) {$123\mid456$};
  \end{scope}
  \begin{scope}[xshift=6.4cm]
    \node[blob] (L) at (-1.15,0) {$\mathcal A_4$};
    \node[blob] (R) at (1.15,0) {$\mathcal A_4$};
    \draw[dashed,gray] (0,-.58)--(0,.58);
    \draw[gauge] (L)--(-2.05,.92) node[left] {$1$};
    \draw[grav] (L)--(-2.05,0) node[left] {$4$};
    \draw[grav] (L)--(-2.05,-.92) node[left] {$3$};
    \draw[gauge] (R)--(2.05,.92) node[right] {$2$};
    \draw[grav] (R)--(2.05,0) node[right] {$5$};
    \draw[grav] (R)--(2.05,-.92) node[right] {$6$};
    \draw[gluon] (L.east)--(R.west);
    \node[above] at (0,.58) {$\tau=0$};
    \node at (0,-1.38) {$143\mid256$};
  \end{scope}
\end{tikzpicture}
\end{center}

For $\sigma_3=\sigma_6$, exchanging legs $3$ and $6$ pairs equal residues with opposite weights.
For $\sigma_3\ne\sigma_6$, the exchanges $3\leftrightarrow6$, $4\leftrightarrow5$ and helicity reversal with $\langle ij\rangle\leftrightarrow[ij]$ leave two cases to check, $00+++-$ and $00++--$.
We use the same invariants as in~\eqref{eq:gravity-relations},
\begin{align}
s=s_{45}=x_1+x_4,\qquad t=s_{46}=x_2,\qquad u=s_{56}=x_3,\qquad s+t+u=0.
\end{align}
The one-minus terms cancel between the two gravity cuts, using $\bar{B}_{-+++}=\bar{B}_{+---}$ and $\bar{B}_{00++}=\bar{B}_{00--}$ for $00++--$.
Grouping the gauge cuts by the pairing of the gravity legs gives
\begin{align}
\paperarraystyle
\setlength{\arraycolsep}{3pt}
\begin{array}{@{}ccc@{}}
\toprule
\multicolumn{3}{c}{\widehat{\mathcal A}_{00\sigma_3\sigma_4\sigma_5\sigma_6}\qquad \ColC=\tr(12)}\\
\midrule
T & 00+++- & 00++--\\
\text{\textbf{Prefactor}} & -\dfrac{g_{\DT}^4}{tu} & \dfrac{g_{\DT}^4}{st^2}\\[5pt]
\midrule
123\mid456 & -\beta s\,\bar{B}^{\DT}(-s)\bar{B}_{--++}(s,t) & u^2\bar{B}_{--++}(u,t)\\
453\mid126 & \beta tu\,\bar{B}^{\DT}(-s)\bar{B}_{++++}(s,t) & -t^2\bar{B}_{--++}(t,u)\\
\midrule
143\mid256,\ 243\mid156 & -\beta t\,\bar{B}^{\DT}(t) & (t^2-u^2)\beta^2tu\,\bar{B}^{\DT}(t)\bar{B}^{\DT}(u)\\
153\mid246,\ 253\mid146 & -\beta u\,\bar{B}^{\DT}(u) & t^2-u^2\\
\bottomrule
\end{array}
\end{align}
For $00+++-$, eliminating $\bar{B}_{-+++}$ as in~\eqref{eq:mmpp-reduction} gives
\begin{align}
-s\,\bar{B}_{--++}(s,t)+tu\,\bar{B}_{++++}(s,t)
&=-s+\beta tu\bigl[\bar{B}^{\DT}(t)+\bar{B}^{\DT}(u)\bigr]\nonumber\\
&=(1-\beta s)\bigl[t\bar{B}^{\DT}(t)+u\bar{B}^{\DT}(u)\bigr].
\end{align}
Multiplying by $\beta\bar{B}^{\DT}(-s)$ cancels the gauge contributions in the first column.

For $00++--$, evaluate $s\,\bar{B}_{--++}(s,t)+tu\,\bar{B}_{-+++}(s,t)=s+\beta tu\,\bar{B}^{\DT}(s)$ at $(u,t,s)$ and $(t,u,s)$.
Multiplying by $u$ and $t$, respectively, and subtracting eliminates $\bar{B}_{-+++}$ by Bose symmetry,
\begin{align}
u^2\bar{B}_{--++}(u,t)-t^2\bar{B}_{--++}(t,u)
&=u^2-t^2+\beta stu\bigl[\bar{B}^{\DT}(u)-\bar{B}^{\DT}(t)\bigr]\nonumber\\
&=(u^2-t^2)\bigl[1+\beta^2tu\,\bar{B}^{\DT}(t)\bar{B}^{\DT}(u)\bigr].
\end{align}
This cancels the gauge contributions in the second column.
Thus the $\tr(12)$ projection imposes no further constraints, including at $\beta=0$.

\section{Uniqueness for semisimple gauge algebras}
\label{app:semisimple}

In this appendix, we prove four-point uniqueness for a general compact semisimple gauge algebra $\mathfrak g=\bigoplus_i\mathfrak g_i$ using only six-point master equations with external gravity multiplets.
We assume that only the gauge and gravity multiplets under consideration contribute as massless intermediate states in the six-point factorization channels used below.
We impose~\eqref{eq:c-invariance} for arbitrary external colors.

Each simple subalgebra $\mathfrak g_i$ has its own nonzero gauge coupling $g_{\mathrm{YM},i}$, while the gravitational coupling $g_{\DT}>0$ is universal.
For each $\mathfrak g_i$, we choose Hermitian generators $\ColT^a$ normalized by $\tr(\ColT^a\ColT^b)=\delta^{ab}$.
We absorb the coupling ratios into the structure constants,
\begin{align}
[\ColT^a,\ColT^b]=\mathrm i f_i^{abm}\ColT^m,\qquad
\widehat f^{abc}\equiv\frac{g_{\mathrm{YM},i}}{g_{\DT}}f_i^{abc}.
\end{align}
Generators of different simple subalgebras commute, and $\widehat f^{abc}=0$ unless all three generators belong to the same simple subalgebra.

We prove that the mixed and pure-gravity functions are given by~\eqref{eq:four-point-solution} and that the full four-gauge tensor is~\eqref{eq:gauge-tensor}, with no independent invariant remainder.

\subsection{Color structure of mixed amplitudes}

In Section~\ref{sec:master-solution}, we started with the gauge sector because of the simplicity of its spinor-helicity prefactors.
However, this approach relies on the independence of certain color structures, which may fail for small gauge groups.
For a product gauge group, one must also account for color structures involving gauge multiplets from different gauge subgroups.
To establish uniqueness for general semisimple gauge algebras, it is therefore desirable to proceed without assuming any particular color decomposition of the four-gauge amplitude.

This motivates us to start with the mixed four-point amplitudes.
Although their spinor-helicity prefactors are more involved, their color structures are considerably simpler, since all gauge multiplets couple to the same colorless gravity multiplet.
Among these amplitudes, only $\widehat{\mathcal A}_{000\sigma}$ can admit additional color structures beyond those fixed by massless factorization.
We therefore first ask whether such additional structures are compatible with the six-point master equation.

To address this question, we consider six-point amplitudes with three gauge and three gravity multiplets.
This choice allows us to probe the full color structure of $\widehat{\mathcal A}_{000\sigma}$ without involving the unknown four-gauge amplitude.
Indeed, sewing a four-gauge amplitude would require a four-point amplitude with a single gauge multiplet on the other side of the cut, which vanishes by gauge invariance.

As discussed in Section~\ref{sec:gravity}, there are only two types of nonvanishing cuts, illustrated below.
In both cases, precisely one of the two four-point amplitudes contains three gauge multiplets, as highlighted in blue.

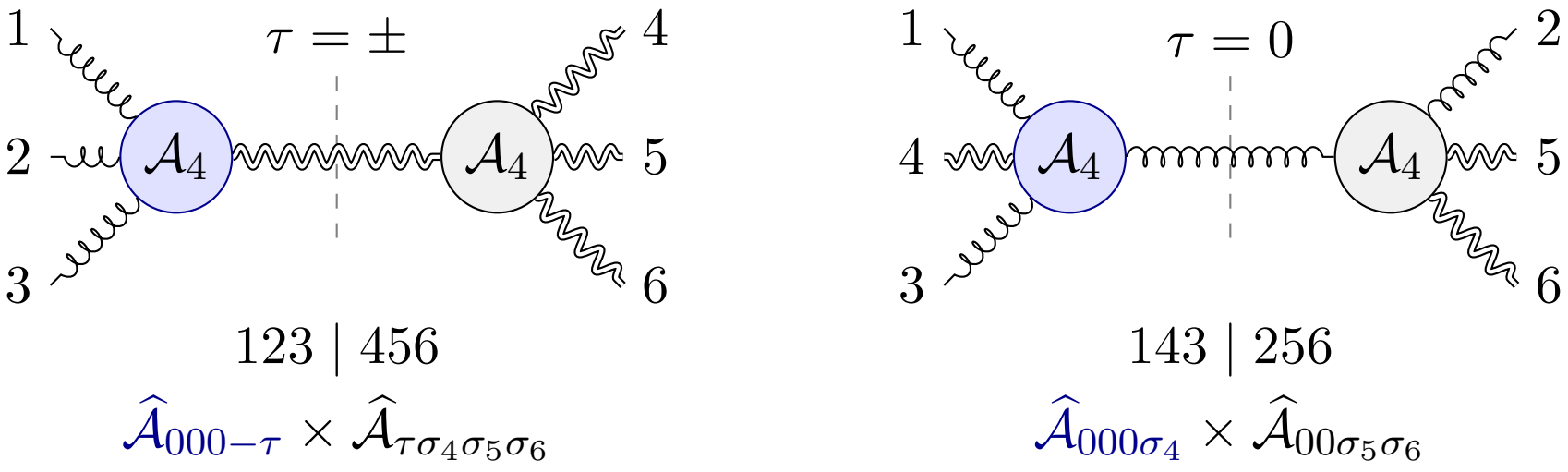
\begin{center}
\begin{tikzpicture}[
  blob/.style={circle,draw,fill=black!6,minimum size=8mm,inner sep=0pt},
  mixed/.style={circle,draw=blue!55!black,fill=blue!12,minimum size=8mm,inner sep=0pt},
  gluon/.style={decorate,decoration={coil,aspect=.55,amplitude=2pt,segment length=3.6pt}},
  grav/.style={double,double distance=.8pt,decorate,decoration={snake,amplitude=2pt,segment length=5pt}}
]
  \begin{scope}[shift={(0,0)}]
    \node[mixed] (L) at (-1.15,0) {$\mathcal A_4$};
    \node[blob] (R) at (1.15,0) {$\mathcal A_4$};
    \draw[dashed,gray] (0,-.58)--(0,.58);

    \draw[gluon] (L)--(-2.05,.92) node[left] {$1$};
    \draw[gluon] (L)--(-2.05,0) node[left] {$2$};
    \draw[gluon] (L)--(-2.05,-.92) node[left] {$3$};

    \draw[grav] (R)--(2.05,.92) node[right] {$4$};
    \draw[grav] (R)--(2.05,0) node[right] {$5$};
    \draw[grav] (R)--(2.05,-.92) node[right] {$6$};

    \draw[grav] (L.east)--(R.west);
    \node[above] at (0,.58) {$\tau=\pm$};

    \node at (0,-1.38) {$123\mid456$};
    \node at (0,-1.94)
      {$\textcolor{blue!55!black}{\widehat{\mathcal A}_{000{-\tau}}}
      \times\widehat{\mathcal A}_{\tau\sigma_4\sigma_5\sigma_6}$};
  \end{scope}

  \begin{scope}[shift={(6.4,0)}]
    \node[mixed] (L) at (-1.15,0) {$\mathcal A_4$};
    \node[blob] (R) at (1.15,0) {$\mathcal A_4$};
    \draw[dashed,gray] (0,-.58)--(0,.58);

    \draw[gluon] (L)--(-2.05,.92) node[left] {$1$};
    \draw[grav] (L)--(-2.05,0) node[left] {$4$};
    \draw[gluon] (L)--(-2.05,-.92) node[left] {$3$};

    \draw[gluon] (R)--(2.05,.92) node[right] {$2$};
    \draw[grav] (R)--(2.05,0) node[right] {$5$};
    \draw[grav] (R)--(2.05,-.92) node[right] {$6$};

    \draw[gluon] (L.east)--(R.west);
    \node[above] at (0,.58) {$\tau=0$};

    \node at (0,-1.38) {$143\mid256$};
    \node at (0,-1.94)
      {$\textcolor{blue!55!black}{\widehat{\mathcal A}_{000\sigma_4}}
      \times\widehat{\mathcal A}_{00\sigma_5\sigma_6}$};
  \end{scope}
\end{tikzpicture}
\end{center}
The master equation is therefore linear in $\widehat{\mathcal A}_{000\sigma}$.

\paragraph{Allowed color structures.}
Let $C^{ab}$ and $C^{abc}$ denote the invariant color tensors appearing in the mixed four-point amplitudes with two and three gauge multiplets, respectively.
Since there is no invariant with a single gauge index, both tensors vanish unless all their indices belong to the same simple subalgebra $\mathfrak g_i$.
Within each $\mathfrak g_i$, the most general color structures are
\begin{align}
C^{ab}=c_{2,i}\delta^{ab},\qquad C^{abc}=c_{3,i}f_i^{abc}+d^{abc},
\end{align}
where $c_{2,i}$ and $c_{3,i}$ are arbitrary constants and $d^{abc}$ is a totally symmetric invariant tensor.
The second decomposition follows from the fact that the adjoint representation occurs only once in the antisymmetric product of two adjoint representations~\cite[Theorem~1.4]{LeFloch:2024adjoints}.
Thus antisymmetrizing any pair of indices of $C^{abc}$ gives a multiple of $f_i^{abc}$, leaving a totally symmetric remainder.

Consequently, in addition to $\widehat f^{abc}$, the amplitude $\widehat{\mathcal A}_{000\sigma}$ may contain a totally symmetric invariant tensor $d^{abc}$.
After stripping the spinor prefactors in~\eqref{eq:helicity-factors}, we therefore parametrize the color dependence of $\widehat{\mathcal A}_{000\sigma}$ by
\begin{align}
g_{\DT}^2\left[\widehat f^{abc}B_{000\sigma}(s,t)+\widehat d^{abc}B_{000\sigma}^{(d)}(s,t,u)\right],\qquad \sigma=\pm.
\end{align}
For $\SO(6)$, the convention of Section~\ref{sec:conventions} corresponds to $\widehat d^{abc}=-\mathrm i\sqrt2\,g_{\ST}d^{abc}/g_{\DT}$.
Here and below, we suppress the dependence of the scalar functions on the choice of $\mathfrak g_i$.

As in Section~\ref{sec:conventions}, Bose symmetry requires $B_{000\sigma}$ and $B_{000\sigma}^{(d)}$ to be totally symmetric and antisymmetric in $s,t,u$, respectively.
Since massless factorization involves only the color structure $\widehat f^{abm}\delta^{mc}=\widehat f^{abc}$, we have $B_{000\sigma}(s,0)=1$, while $B_{000\sigma}^{(d)}$ is divisible by $stu$.

\paragraph{Eliminating the symmetric invariant.}
The argument for $\SO(6)$ in Section~\ref{sec:gravity} extends directly to any simple subalgebra admitting a symmetric invariant tensor $\widehat d^{abc}$.
Since the two-gauge amplitudes carry only the color metric, gauge exchange simply contracts one index of $\widehat d^{abc}$ with an external color, while gravity exchange leaves the tensor unchanged.
For example, the $243\mid156$ cut gives
\begin{align}
\left[\widehat f^{ma_2a_3}B_{000+}+\widehat d^{ma_2a_3}B_{000+}^{(d)}\right]\delta^{ma_1}
=\widehat f^{a_1a_2a_3}B_{000+}+\widehat d^{a_1a_2a_3}B_{000+}^{(d)}.
\end{align}
We can therefore project the $000++-$ master equation onto $\widehat d^{a_1a_2a_3}$, orthogonally to $\widehat f^{a_1a_2a_3}$.
The resulting kinematic equation is identical to that for $\SO(6)$, and the same $x_4\to0$ limit leading to~\eqref{eq:so6-pfaffian} gives $B_{000+}^{(d)}=0$.
Reversing the gravity helicities gives $B_{000-}^{(d)}=0$ as well.

Thus the six-point master equation fixes the color structure of the mixed amplitudes to be the same as that of their massless residues.
On each simple subalgebra, we can use~\eqref{eq:helicity-factors} with the three-gauge color coefficient $g_{\DT}^2\widehat f^{abc}$.

\subsection{The common dressing factor}

Having fixed the color structure of $\widehat{\mathcal A}_{000\sigma}$, we now turn to its kinematic dependence.
We first restrict the external colors to a single simple subalgebra $\mathfrak g_i$.
\footnote{Every gauge cut considered below contains at least one mixed amplitude, whose color tensor $\delta^{ab}$ or $\widehat f^{abc}$ keeps the internal color within $\mathfrak g_i$.
The same argument applies to the $\mathfrak{su}(3)\subset\mathfrak{su}(4)$ restriction in Table~\ref{tab:compactifications}.}

In the previous subsection, we exploited master equations linear in $\widehat{\mathcal A}_{000\sigma}$ to determine its color structure.
To constrain the remaining scalar functions $B_{000\sigma}$, it is natural to seek a closed functional equation by sewing two such amplitudes together.
Sewing through a gravity multiplet leads back to the six-gauge amplitude, whose master equation also involves products of two unknown four-gauge amplitudes.
We therefore sew through a gauge multiplet, obtaining a six-point amplitude with four gauge and two gravity multiplets.
In this sector, the unknown four-gauge amplitude enters the master equation at most linearly.

\paragraph{Two external gravity multiplets.}
The key observation is that the unknown four-gauge amplitude can appear only when both gravity legs lie on the same side of the cut.
When they lie on opposite sides, gauge exchange gives precisely the desired product of two mixed amplitudes, highlighted in blue below.
We illustrate the two possibilities for gauge exchange in $\widehat{\mathcal A}_{0000\sigma_5\sigma_6}$.

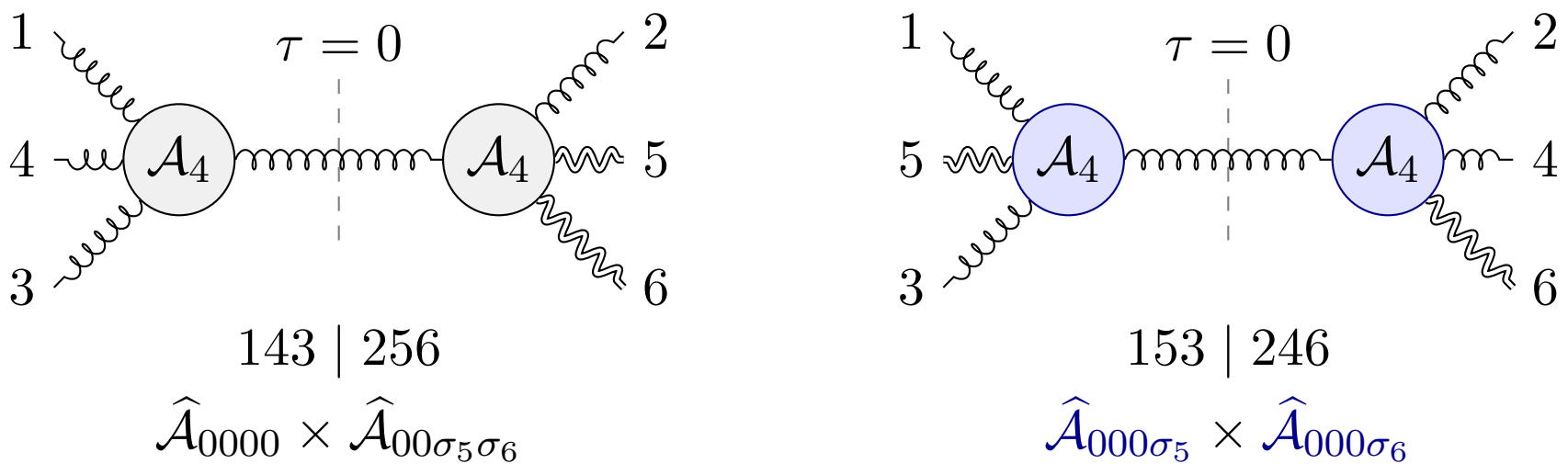
\begin{center}
\begin{tikzpicture}[
  blob/.style={circle,draw,fill=black!6,minimum size=8mm,inner sep=0pt},
  mixed/.style={circle,draw=blue!55!black,fill=blue!12,minimum size=8mm,inner sep=0pt},
  gluon/.style={decorate,decoration={coil,aspect=.55,amplitude=2pt,segment length=3.6pt}},
  grav/.style={double,double distance=.8pt,decorate,decoration={snake,amplitude=2pt,segment length=5pt}}
]
  \begin{scope}[shift={(0,0)}]
    \node[blob] (L) at (-1.15,0) {$\mathcal A_4$};
    \node[blob] (R) at (1.15,0) {$\mathcal A_4$};
    \draw[dashed,gray] (0,-.58)--(0,.58);

    \draw[gluon] (L)--(-2.05,.92) node[left] {$1$};
    \draw[gluon] (L)--(-2.05,0) node[left] {$4$};
    \draw[gluon] (L)--(-2.05,-.92) node[left] {$3$};

    \draw[gluon] (R)--(2.05,.92) node[right] {$2$};
    \draw[grav] (R)--(2.05,0) node[right] {$5$};
    \draw[grav] (R)--(2.05,-.92) node[right] {$6$};

    \draw[gluon] (L.east)--(R.west);
    \node[above] at (0,.58) {$\tau=0$};

    \node at (0,-1.38) {$143\mid256$};
    \node at (0,-1.94)
      {$\widehat{\mathcal A}_{0000}
      \times\widehat{\mathcal A}_{00\sigma_5\sigma_6}$};
  \end{scope}

  \begin{scope}[shift={(6.4,0)}]
    \node[mixed] (L) at (-1.15,0) {$\mathcal A_4$};
    \node[mixed] (R) at (1.15,0) {$\mathcal A_4$};
    \draw[dashed,gray] (0,-.58)--(0,.58);

    \draw[gluon] (L)--(-2.05,.92) node[left] {$1$};
    \draw[grav] (L)--(-2.05,0) node[left] {$5$};
    \draw[gluon] (L)--(-2.05,-.92) node[left] {$3$};

    \draw[gluon] (R)--(2.05,.92) node[right] {$2$};
    \draw[gluon] (R)--(2.05,0) node[right] {$4$};
    \draw[grav] (R)--(2.05,-.92) node[right] {$6$};

    \draw[gluon] (L.east)--(R.west);
    \node[above] at (0,.58) {$\tau=0$};

    \node at (0,-1.38) {$153\mid246$};
    \node at (0,-1.94)
      {$\textcolor{blue!55!black}{\widehat{\mathcal A}_{000\sigma_5}}
      \times\textcolor{blue!55!black}{\widehat{\mathcal A}_{000\sigma_6}}$};
  \end{scope}
\end{tikzpicture}
\end{center}

Our strategy is to isolate the second type of contribution by suitable color and kinematic projections.
In Section~\ref{sec:mixed}, the double-trace projection eliminated precisely the gauge cuts we now wish to retain.
We instead choose external colors $(a,a,b,b)$ with two orthonormal, noncommuting generators $\ColT^a,\ColT^b$, so that
\begin{align}
\widehat c_{ab}\equiv\sum_m(\widehat f^{abm})^2>0.
\end{align}
For $a_1=a_2=a$ and $a_3=a_4=b$, Bose symmetry and massless factorization give
\begin{align}
A_{0000}^{aabb}(s,t)\equiv\frac{\omega^{-2}\widehat{\mathcal A}_{0000}^{aabb}}{g_{\DT}^2}
=A_{0000}^{aabb}(s,u)=\frac{\widehat c_{ab}}{tu}-\frac1s+\text{regular terms}.
\label{eq:aabb-poles}
\end{align}

We consider the odd parts of the master equations for $\widehat{\mathcal A}_{0000++}$ and $\widehat{\mathcal A}_{0000+-}$ under $\eta\to-\eta$.
The $123$ cut and all gravity exchanges are even, while the $453$ gauge cut vanishes since $\widehat f^{aam}=\widehat f^{bbm}=0$.
Using~\eqref{eq:cuts-0000pm}, \eqref{eq:cuts-0000pp} and Appendix~\ref{app:two-gravity}, we obtain the following nonvanishing contributions.
We use the shorthand $A^{aabb}_{0000}[i,j]\equiv A^{aabb}_{0000}(x_i,x_j)$ and $B_{\bsig_4}[i,j]\equiv B_{\bsig_4}(x_i,x_j)$.
The coefficients in the last column include the channel weights $w_T$ and color contractions.

\begin{align}
\paperarraystyle
\setlength{\arraycolsep}{5pt}
\begin{array}{@{}ccccc@{}}
\toprule
\multicolumn{5}{c}{
\widehat{\mathcal A}_{0000++}\qquad
(a,a,b,b)\qquad
\text{\textbf{Prefactor}}\quad
-\dfrac{g_{\DT}^4[56]^2}{x_2x_3}
}\\[5pt]
\midrule
T & w_T & \text{\textbf{Left}} & \text{\textbf{Right}}
& \text{\textbf{Odd coefficient}}\\
\midrule
153\mid246 & x_1+x_2
& B_{000+}[4,3] & B_{000+}[1,2]
& -\dfrac{\widehat c_{ab}\KinDelta}{x_3\eta(x_2+x_3)}\\[8pt]
253\mid146 & x_2+x_4
& B_{000+}[1,3] & B_{000+}[4,2]
& \dfrac{\widehat c_{ab}\KinDelta}{x_3\eta(x_2+x_3)}\\[5pt]
\midrule
\multicolumn{5}{c}{
\widehat{\mathcal A}_{0000+-}\qquad
(a,a,b,b)\qquad
\text{\textbf{Prefactor}}\quad
\dfrac{g_{\DT}^4\KinEps_{1234}}{x_3(x_2+x_3)^2}
}\\[5pt]
\midrule
T & w_T & \text{\textbf{Left}} & \text{\textbf{Right}}
& \text{\textbf{Coefficient}}\\
\midrule
143\mid256 & x_1+x_3
& A^{aabb}_{0000}[2,4] & B_{00+-}[3,1]
& -x_2\\[4pt]
243\mid156 & x_3+x_4
& A^{aabb}_{0000}[2,1] & B_{00+-}[3,4]
& x_2\\[4pt]
\midrule
153\mid246 & x_1+x_2
& B_{000+}[4,3] & B_{000-}[1,2]
& \dfrac{\widehat c_{ab}(x_1x_3+x_2x_4)}{2x_1x_4(x_1+x_2)}\\[8pt]
253\mid146 & x_2+x_4
& B_{000+}[1,3] & B_{000-}[4,2]
& -\dfrac{\widehat c_{ab}(x_1x_2+x_3x_4)}{2x_1x_4(x_2+x_4)}\\[5pt]
\bottomrule
\end{array}
\label{eq:aabb-odd}
\end{align}

For $\widehat{\mathcal A}_{0000++}$, the unknown four-gauge amplitude drops out entirely.
The two remaining cuts have opposite coefficients, so the odd equation and its helicity reverse immediately give
\begin{align}
B_{000\sigma}[4,3]B_{000\sigma}[1,2]=B_{000\sigma}[1,3]B_{000\sigma}[4,2],\qquad \sigma=\pm.
\label{eq:cocycle-000h}
\end{align}

For $\widehat{\mathcal A}_{0000+-}$, the four-gauge amplitude still contributes through the $143$ and $243$ cuts.
To eliminate its unknown regular part, we take the residue of the odd equation after removing the common prefactor at $x_4=0$ with $x_2,x_3$ fixed.
By~\eqref{eq:aabb-poles}, the $143$ cut has residue $\widehat c_{ab}B_{00+-}[3,1]$, while the $243$ cut remains regular.
The coefficients of the $153$ and $253$ cuts both have residue $-\widehat c_{ab}/2$.
Using the massless boundary conditions~\eqref{eq:pole-normalization}, we obtain
\begin{align}
0=\widehat c_{ab}\left[B_{00+-}[3,1]-\frac12 B_{000-}[1,2]-\frac12 B_{000+}[1,3]\right].
\end{align}
Since $x_1+x_2+x_3=0$ on this locus, the permutation symmetry of $B_{000\sigma}$ gives
\begin{align}
\boxed{B_{00+-}(s,t)=\frac12\bigl[B_{000+}(s,t)+B_{000-}(s,t)\bigr].}
\label{eq:helicity-average}
\end{align}
In particular, $B_{00+-}$ is symmetric in all three Mandelstam variables.

\paragraph{Three external gravity multiplets.}
To show that the two terms in~\eqref{eq:helicity-average} coincide, we return to the $000++-$ master equation, now projected onto $\widehat f^{abc}$.
We use the kinematic coefficients of~\eqref{eq:cuts-000ppm} before substituting the mixed solutions.
After removing the common prefactor, the $123$ and $453$ cuts are even under $\eta\to-\eta$, so the pure-gravity amplitudes drop out of the odd equation.

Averaging the odd equation with its helicity reverse after exchanging angle and square brackets in the latter replaces $B_{000+}$ by $B_{00+-}$ according to~\eqref{eq:helicity-average}.
This step uses both master equations and requires no parity assumption.
By permutation symmetry of $B_{00+-}$, the remaining four cuts combine pairwise,
\begin{align}
0=\Big[&
\underbrace{x_3(x_2+\eta)^2B_{00+-}[4,2]B_{00+-}[3,1]}_{143\,+\,253}
\nonumber\\[4pt]
&+\underbrace{x_2(x_3-\eta)^2B_{00+-}[1,2]B_{00+-}[3,4]}_{243\,+\,153}
\Big]_{\mathrm{odd}},
\end{align}
where the odd part is taken under $\eta\to-\eta$.
Since the two coefficients have opposite odd parts, we obtain
\begin{align}
B_{00+-}[4,2]B_{00+-}[3,1]=B_{00+-}[1,2]B_{00+-}[3,4].
\label{eq:cocycle-00pm}
\end{align}

\paragraph{Solving the cocycle equations.}
By permutation symmetry and $\sum_i x_i=0$, both~\eqref{eq:cocycle-000h} and~\eqref{eq:cocycle-00pm} reduce to the same cocycle equation,
\begin{align}
B(x_1,x_2)B(x_1+x_2,x_3)=B(x_1,x_2+x_3)B(x_2,x_3),
\label{eq:cocycle}
\end{align}
where $B$ stands for any of $B_{000+},B_{000-},B_{00+-}$.
Setting $(x_1,x_2,x_3)=(s,t,-t)$ and using permutation symmetry and the massless boundary conditions, we obtain
\begin{align}
B(s,t)B(-s,-t)=B(s,0)B(t,-t)=1.
\end{align}
Applying~\eqref{eq:helicity-average} at $(s,t)$ and $(-s,-t)$ therefore gives
\begin{align}
1=\frac{B_{000+}+B_{000-}}2\,
\frac{B_{000+}^{-1}+B_{000-}^{-1}}2
=1+\frac{(B_{000+}-B_{000-})^2}{4B_{000+}B_{000-}},
\end{align}
where we have suppressed the arguments $(s,t)$.
Hence all three functions coincide.

Finally, differentiating the logarithm of~\eqref{eq:cocycle} at $x_3=0$ and using $B(s,0)=1$ gives the standard exponential solution~\cite{Wan:2026zss},
\begin{align}
\log B(s,t)=F(s)+F(t)-F(s+t).
\end{align}
Since $B(s,-s)=1$, the function $F$ is odd.
We thus recover the common dressing factor of Section~\ref{sec:master-solution},
\begin{align}
\boxed{B_{000+}=B_{000-}=B_{00+-}=B_{00-+}\equiv B^{\ST}(s,t)=\exp[F(s)+F(t)+F(u)].}
\label{eq:common-dressing}
\end{align}
At this stage, $F$ may still depend on the choice of $\mathfrak g_i$.
As in the main text, a bar denotes removal of this common dressing factor.

\subsection{The rational factor and the gravity amplitudes}
\label{app:rational-factor}

\paragraph{The four-gauge projection.}
Having determined the common dressing factor~\eqref{eq:common-dressing}, we now return to the four-gauge amplitude with external colors $(a,a,b,b)$.
Recall that in deriving~\eqref{eq:helicity-average}, we used only the massless residue of the odd $0000+-$ equation.
We can now make use of the full equation.

For arbitrary external colors, we first remove the common dressing factor and subtract the Yang--Mills poles fixed by massless factorization and the Jacobi identity,
\begin{align}
\widetilde A_{0000}^{abcd}(s,t)\equiv\frac{A_{0000}^{abcd}(s,t)}{B^{\ST}(s,t)}
-\frac{\widehat f^{abm}\widehat f^{cdm}}{st}
-\frac{\widehat f^{acm}\widehat f^{bdm}}{ut}.
\label{eq:ym-subtraction}
\end{align}
For the color assignment $(a,a,b,b)$, we substitute~\eqref{eq:ym-subtraction} into the odd $0000+-$ equation in~\eqref{eq:aabb-odd} and divide out the common dressing factor~\eqref{eq:cut-dressing}.
The $153$ and $253$ cuts then cancel the Yang--Mills pole terms in the $143$ and $243$ cuts.\footnote{Using $x_1+x_2+x_3+x_4=0$, the last two coefficients in~\eqref{eq:aabb-odd} sum to $\widehat c_{ab}x_2[1/(x_1(x_1+x_2))-1/(x_4(x_2+x_4))]$.}
The remaining terms give
\begin{align}
\widetilde A_{0000}^{aabb}(x_2,x_4)=\widetilde A_{0000}^{aabb}(x_2,x_1).
\end{align}
Since $x_1$ and $x_4$ vary independently at fixed $x_2$, the remaining function depends only on $s$.
Together with massless factorization~\eqref{eq:aabb-poles}, this gives
\begin{align}
\boxed{A_{0000}^{aabb}(s,t)=B^{\ST}(s,t)\left[\frac{\widehat c_{ab}}{tu}-\frac{\bar B_{ab}^{\DT}(s)}s\right],}
\qquad \bar B_{ab}^{\DT}(0)=1.
\label{eq:aabb-amplitude}
\end{align}
At this stage, $\bar B_{ab}^{\DT}$ may still depend on the choice of external colors.

\paragraph{Five gauge legs and one gravity multiplet.}
To relate $\bar B_{ab}^{\DT}$ to the remaining mixed amplitudes, we consider $\widehat{\mathcal A}_{00000\sigma}$.
Gauge exchange sews a four-gauge amplitude to $\widehat{\mathcal A}_{000\sigma}$, while gravity exchange sews a three-gauge amplitude to a two-gauge amplitude.
Since $B_{000\pm}$ is already known, the master equation is linear in both the four-gauge amplitude and the remaining mixed functions $\bar B_{00\sigma\sigma}$.

The main difficulty is that gauge exchange generally probes four-gauge amplitudes with color assignments beyond the projection~\eqref{eq:aabb-amplitude}.
We therefore seek a choice of five external colors for which all gauge cuts reduce to this single projection.

Choose two orthonormal, noncommuting generators $\ColFont{X},\ColFont{Z}\in\mathfrak g_i$ and define
\begin{align}
\ColFont{Y}\equiv-\frac{\mathrm i}{\kappa}[\ColFont{Z},\ColFont{X}],\qquad
\kappa\equiv\sqrt{-\tr\bigl([\ColFont{Z},\ColFont{X}]^2\bigr)}>0.
\label{eq:color-triple}
\end{align}
By cyclicity of the trace, the three generators are orthonormal.
We complete them to an orthonormal basis and use $X,Y,Z$ as their respective color indices.
It follows that
\begin{align}
\widehat f^{ZXm}=\widehat f^{XYZ}\delta^{mY},\qquad
\widehat f^{XYZ}=\frac{g_{\mathrm{YM},i}}{g_{\DT}}\kappa\ne0.
\end{align}
In particular, $\widehat c_{XY}>0$, so that~\eqref{eq:aabb-amplitude} applies.

We now take the external colors to be $(X,X,X,Y,Z)$.
The advantage of this choice is that the internal color sum in one of the gauge cuts immediately reduces to
\begin{align}
\widehat f^{ZXm}\widetilde A_{0000}^{XXYm}
=\widehat f^{XYZ}\widetilde A_{0000}^{XXYY}.
\end{align}
The remaining contractions can be reduced to the same projection by gauge invariance.

Indeed, applying color invariance to $\widetilde A_{0000}^{XXZY}$ and $\widetilde A_{0000}^{XXXY}$ with generators $\ColFont{X}$ and $\ColFont{Z}$, respectively, while keeping the momentum in each slot fixed, gives
\begin{align}
\widehat f^{XYm}\widetilde A_{0000}^{XXZm}
&=\widehat f^{ZXm}\widetilde A_{0000}^{XXYm},\nonumber\\
\widehat f^{YZm}\widetilde A_{0000}^{XXXm}
&=\widehat f^{ZXm}\left(
\widetilde A_{0000}^{mXXY}
+\widetilde A_{0000}^{XmXY}
+\widetilde A_{0000}^{XXmY}\right).
\end{align}
Using~\eqref{eq:aabb-amplitude} and crossing symmetry, we thus obtain
\begin{align}
\frac{\widehat f^{XYm}\widetilde A_{0000}^{XXZm}}{\widehat f^{XYZ}}
&=\frac{\widehat f^{ZXm}\widetilde A_{0000}^{XXYm}}{\widehat f^{XYZ}}
=-\frac{\bar B_{XY}^{\DT}(s)}s,\nonumber\\
\frac{\widehat f^{YZm}\widetilde A_{0000}^{XXXm}}{\widehat f^{XYZ}}
&=-\frac{\bar B_{XY}^{\DT}(s)}s
-\frac{\bar B_{XY}^{\DT}(t)}t
-\frac{\bar B_{XY}^{\DT}(u)}u,
\label{eq:color-invariance}
\end{align}
where only $m$ is summed over.

We can now evaluate the master equation.
After removing the common dressing factor~\eqref{eq:cut-dressing}, the Yang--Mills pole terms cancel separately, since they give the leading homogeneous part of the equation under $x_i\to\lambda x_i$.
On a gauge cut $ij3\mid kl6$, the weight $s_{ij}=-s_{kl}$ leaves the spinor factor $\widetilde k_{kl}^\sigma$, where
\begin{align}
\widetilde k_{ij}^\sigma\equiv\frac{k_6^\sigma(i,j)}{s_{i6}s_{j6}},\qquad
\widetilde k_{ij}^\sigma+\widetilde k_{jk}^\sigma+\widetilde k_{ki}^\sigma=0.
\label{eq:schouten}
\end{align}
The second identity follows from Schouten.

Setting $s=x_2+x_3$ and $t=x_1$, we find from~\eqref{eq:color-invariance} that the contributions proportional to $\bar B_{XY}^{\DT}(x_4)$ and $\bar B_{XY}^{\DT}(x_1)$ cancel separately by
\begin{align}
\widetilde k_{45}^\sigma+\widetilde k_{52}^\sigma+\widetilde k_{24}^\sigma=0,\qquad
\widetilde k_{45}^\sigma+\widetilde k_{51}^\sigma+\widetilde k_{14}^\sigma=0.
\label{eq:cut-cancellation}
\end{align}
The remaining gauge contribution is proportional to $-\widetilde k_{45}^\sigma\bar B_{XY}^{\DT}(s)/s$.
For gravity exchange, only the $453\mid126$ cut survives, since the two gauge legs on the right must carry the same color.
Combining the two contributions as in~\eqref{eq:cuts-00000h} and using $\bar B_{00+-}=1$, we obtain
\begin{align}
\boxed{1-s\bar B_{00\sigma\sigma}(s,t)=\bar B_{XY}^{\DT}(s),\qquad \sigma=\pm.}
\label{eq:mixed-dt}
\end{align}
It follows that $\bar B_{00++}=\bar B_{00--}$ depends only on $s$.
Moreover, since the two-gauge amplitudes carry only the color metric, the left-hand side is independent of the choice of generators within $\mathfrak g_i$.
We therefore denote the common function obtained from these color projections by $\bar B_i^{\DT}(s)$.

\paragraph{Determining the rational factor.}
To determine the remaining function, we return to the $0000+-$ master equation with external colors $(X,X,Y,Y)$.
While its odd part led to~\eqref{eq:aabb-amplitude}, its even part also contains products of the same-helicity mixed amplitudes, which are now related to $\bar B_i^{\DT}$ by~\eqref{eq:mixed-dt}.

As in the odd equation, the terms proportional to $\widehat c_{XY}$ cancel against the gauge cuts with the gravity legs on opposite sides.
Setting $s=x_2$ and $v=x_2+x_3$, the remaining terms in~\eqref{eq:cuts-0000pm} give
\begin{align}
0=s\bar B_i^{\DT}(v)-v\bar B_i^{\DT}(s)+v-s-sv(v-s)\bar B_{00++}(s)\bar B_{00++}(v).
\end{align}
Substituting~\eqref{eq:mixed-dt}, we obtain
\begin{align}
\bar B_{00++}(s)-\bar B_{00++}(v)=(v-s)\bar B_{00++}(s)\bar B_{00++}(v).
\end{align}
Taking $v=0$ and defining $\beta_i\equiv\bar B_{00++}(0)$ fixes both functions,
\begin{align}
\boxed{\bar B_i^{\DT}(s)=\frac1{1+\beta_i s},\qquad
\bar B_{00++}(s)=\bar B_{00--}(s)=\frac{\beta_i}{1+\beta_i s}.}
\label{eq:factor-beta}
\end{align}

\paragraph{Universality across simple subalgebras.}
So far, we have restricted the external colors to a single simple subalgebra $\mathfrak g_i$.
Both the dressing factor, which we now denote by $B_i^{\ST}$, and the parameter $\beta_i$ could therefore depend on $i$.
To relate different simple subalgebras, we exploit the fact that they all couple to the same gravity multiplet.

With the mixed amplitudes determined, the master equations with three and six external gravity multiplets reduce to those of Section~\ref{sec:gravity}.
Together with massless factorization~\eqref{eq:mmpp-residue}, they give the pure-gravity amplitudes in~\eqref{eq:four-point-solution}.
In particular, for every $\mathfrak g_i$, we have
\begin{align}
B_{-+++}(s,t)&=\beta_i B_i^{\ST}(s,t),\nonumber\\
B_{--++}(s,t)&=\left(1-\frac{\beta_i^2tu}{1+\beta_i s}\right)B_i^{\ST}(s,t).
\end{align}
Since the left-hand sides are independent of $i$, evaluating the first equation at the origin gives $\beta_i=B_{-+++}(0,0)\equiv\beta$.
The second equation then fixes a common dressing factor $B_i^{\ST}=B^{\ST}$ for all simple subalgebras, including the case $\beta=0$.

We have thus recovered all mixed and pure-gravity amplitudes in~\eqref{eq:four-point-solution}, together with the four-gauge amplitude for the special color projections constructed above.
It remains to determine the four-gauge amplitude for arbitrary external colors, including those belonging to different simple subalgebras.

\subsection{The full four-gauge color tensor}

After determining all mixed and pure-gravity amplitudes, we can now return to the four-gauge amplitude with arbitrary external colors.
Since the master equations with external gravity multiplets are linear in the four-gauge amplitude, it suffices to determine whether any additional color structures can be consistently added to~\eqref{eq:gauge-tensor}.

\paragraph{Subtracting the known contributions.}
Using~\eqref{eq:ym-subtraction}, we write
\begin{align}
\widetilde A_{0000}^{abcd}(s,t)
={}&-\delta^{ab}\delta^{cd}\frac{\bar B^{\DT}(s)}s
-\delta^{ac}\delta^{bd}\frac{\bar B^{\DT}(u)}u
-\delta^{ad}\delta^{bc}\frac{\bar B^{\DT}(t)}t
+\mathcal T^{abcd}(s,t),
\end{align}
where $\bar B^{\DT}(s)=1/(1+\beta s)$.
By massless factorization, the remainder $\mathcal T^{abcd}(s,t)$ is analytic near the origin.
We impose no further assumptions on its color structure beyond gauge invariance and Bose symmetry.

We again consider the $0000+-$ and $00000+$ master equations used in Appendix~\ref{app:rational-factor}, now with arbitrary external colors.
After removing the common dressing factor~\eqref{eq:cut-dressing}, the terms quadratic and cubic in $\widehat f$, respectively, cancel separately as the leading homogeneous terms of the two equations under $x_i\to\lambda x_i$.

The contributions from the three metric pairings also cancel separately.
In the $0000+-$ equation, the cancellation of the terms proportional to $\delta^{a_1a_2}\delta^{a_3a_4}$ follows from~\eqref{eq:cuts-0000pm} and~\eqref{eq:factor-beta}.
Permuting legs $1,2,4$ gives the other two pairings.
In the $00000+$ equation, with $\{i,j,k,l\}=\{1,2,4,5\}$, the terms proportional to
\begin{align}
\delta^{a_i a_j}\widehat f^{a_3a_ka_l}
\qquad\text{and}\qquad
\delta^{a_i a_3}\widehat f^{a_ja_ka_l}
\end{align}
cancel between gauge and gravity exchange by~\eqref{eq:mixed-dt} and among three gauge cuts by~\eqref{eq:schouten}, respectively.
None of these cancellations requires linear independence of the color tensors.

Both master equations therefore reduce to homogeneous equations for $\mathcal T^{abcd}(s,t)$.

\paragraph{Kinematic dependence of the remainder.}
We first consider the odd part of the $0000+-$ master equation.
As in~\eqref{eq:aabb-odd}, only the $143\mid256$ and $243\mid156$ cuts involving the four-gauge amplitude contribute.
For fixed external colors $(a,b,c,d)$, we obtain
\begin{align}
\mathcal T^{abcd}(x_2,x_1+x_3)=\mathcal T^{abcd}(x_2,x_1).
\end{align}
Since the two second arguments vary independently at fixed $x_2$, the remainder is independent of $t$.
Crossing symmetry then implies
\begin{align}
\mathcal T^{abcd}(s,t)=\mathcal T^{adcb}(t,s),
\end{align}
so it is independent of $s$ as well.
Bose symmetry thus reduces the remaining ambiguity to a constant, totally symmetric invariant tensor,
\begin{align}
\mathcal T^{abcd}(s,t)=\mathcal T^{abcd}=\mathcal T^{(abcd)}.
\end{align}

\paragraph{Eliminating the contact term.}
To constrain this remaining contact term, we return to the $00000+$ master equation with external colors
\begin{align}
(\ColFont{X},\ColFont{X},\ColFont{X},\ColFont{Y},\ColFont{Z}).
\end{align}
The advantage of having established the complete permutation symmetry of $\mathcal T$ is that we no longer need the special choice of generators~\eqref{eq:color-triple}.
We now allow $\ColFont{X}$ to be an arbitrary element of $\mathfrak g$ and $\ColFont{Y},\ColFont{Z}$ to be arbitrary elements of any one simple subalgebra $\mathfrak g_i$.

We regard $\mathcal T$ as a symmetric multilinear function of its four color arguments.
Since $[\ColFont{X},\ColFont{X}]=0$, every nonvanishing gauge cut contains at least one of $\ColFont{Y},\ColFont{Z}$ at the mixed vertex.
The corresponding structure constants therefore carry the same coupling ratio $g_{\mathrm{YM},i}/g_{\DT}$, which we divide out.

As in~\eqref{eq:color-invariance}, gauge invariance relates the three possible color contractions.
Using the full symmetry of $\mathcal T$, we obtain
\begin{align}
\mathcal T(\ColFont{X},\ColFont{X},\ColFont{Z},-\mathrm i[\ColFont{X},\ColFont{Y}])
&=\mathcal T(\ColFont{X},\ColFont{X},\ColFont{Y},-\mathrm i[\ColFont{Z},\ColFont{X}])\nonumber\\
&=\frac13\mathcal T(\ColFont{X},\ColFont{X},\ColFont{X},-\mathrm i[\ColFont{Y},\ColFont{Z}]).
\end{align}
The factor of $1/3$ arises from the action of $\ColFont{Z}$ on the three identical color arguments $\ColFont{X}$.

All surviving gauge cuts are therefore proportional to the same color tensor.
Their sum gives
\begin{align}
0={}&\left[\widetilde k_{45}^+
+\frac13\left(\widetilde k_{52}^++\widetilde k_{24}^+
+\widetilde k_{51}^++\widetilde k_{14}^+\right)\right]\nonumber\\
&\times\mathcal T(\ColFont{X},\ColFont{X},\ColFont{X},-\mathrm i[\ColFont{Y},\ColFont{Z}]).
\end{align}
Using the two Schouten identities~\eqref{eq:cut-cancellation}, this reduces to
\begin{align}
0=\frac{\widetilde k_{45}^+}{3}\,
\mathcal T(\ColFont{X},\ColFont{X},\ColFont{X},-\mathrm i[\ColFont{Y},\ColFont{Z}]).
\label{eq:contact-constraint}
\end{align}

Since $\widetilde k_{45}^+$ is generically nonzero, the color contraction must vanish for arbitrary $\ColFont{X}$.
Substituting $\ColFont{X}=\lambda_1\ColFont{X}_1+\lambda_2\ColFont{X}_2+\lambda_3\ColFont{X}_3$ and extracting the coefficient of $\lambda_1\lambda_2\lambda_3$, we find
\begin{align}
\mathcal T(\ColFont{X}_1,\ColFont{X}_2,\ColFont{X}_3,-\mathrm i[\ColFont{Y},\ColFont{Z}])=0
\end{align}
for arbitrary $\ColFont{X}_1,\ColFont{X}_2,\ColFont{X}_3\in\mathfrak g$.

Finally, since each $\mathfrak g_i$ is simple, the commutators $-\mathrm i[\ColFont{Y},\ColFont{Z}]$ span $\mathfrak g_i$ as $\ColFont{Y},\ColFont{Z}$ vary within it.
Varying $i$ then spans the full semisimple gauge algebra $\mathfrak g$.
Consequently,
\begin{align}
\boxed{\mathcal T^{abcd}=0.}
\end{align}
This establishes~\eqref{eq:gauge-tensor} for arbitrary external colors, including those belonging to different simple subalgebras.

\paragraph{Spectral reconstruction and finite spin.}

For any orthonormal pair $\ColT^a,\ColT^b$ in $\mathfrak g$,~\eqref{eq:gauge-tensor} gives~\eqref{eq:aabb-amplitude} with $\widehat c_{ab}=\sum_m(\widehat f^{abm})^2\ge0$.
The elastic scalar amplitude of Section~\ref{sec:color-sum-rules} with colors $(a,b,b,a)$, divided by $g_{\DT}^2s^2$, is $A_{0000}^{abba}(s,t)=A_{0000}^{aabb}(t,s)$ by crossing.
It suffices to use one such channel with a nonempty gapped spectrum of simple massive poles, for instance a channel in a root $\mathfrak{su}(2)$ if it has such a spectrum.
Subtracting the massless poles gives
\begin{align}
A_{0000}^{aabb}(t,s)+\frac1t-\frac{\widehat c_{ab}}{su} =\frac{1-\bar B^{\DT}(t)B^{\ST}(s,t)}t+\widehat c_{ab}\frac{B^{\ST}(s,t)-1}{su}.
\label{eq:elastic-subtraction}
\end{align}
The last term vanishes in the forward limit since $B^{\ST}-1$ is divisible by $stu$.
The first tends to $\beta+F'(s)-F'(0)$.
Thus commuting and noncommuting colors give the same forward coefficients.

The left-hand side of~\eqref{eq:elastic-subtraction} is invariant under $s\leftrightarrow u$ and has nonnegative massive partial-wave residues by unitarity.
Under the contour and convergence assumptions of Section~\ref{sec:color-sum-rules} for this projection, its dispersion relation gives~\eqref{eq:forward-moments} and the product representation~\eqref{eq:spectral-product}.
The pole test of Section~\ref{sec:beta-poles} applies to the direct metric pairing in~\eqref{eq:gauge-tensor}.
For $\beta<0$, the additional pole would either be double or have a negative forward residue on $(a,a,a,a)$, violating the simple-pole assumption or unitarity, respectively.
For $\beta>0$, $1/\beta$ must belong to the spectrum.

At the first massive pole $s=m_1^2$, the rational prefactor in $A_{0000}^{aabb}(t,s)$ is
\begin{align}
-\frac1{t(1+\beta t)}-\frac{\widehat c_{ab}}{m_1^2(m_1^2+t)}<0,\qquad t>0.
\end{align}
It has neither poles nor zeros there.
With finite spin support at this level, the polynomiality and strict positivity argument of Section~\ref{sec:linear-spectrum} therefore gives $m_n^2=nm_1^2$ and the Virasoro--Shapiro factor~\eqref{eq:vs-factor}.
The first residue is
\begin{align}
\lim_{s\to m_1^2}(m_1^2-s)A_{0000}^{aabb}(t,s)=\frac{1+t/m_1^2}{1+\beta t}+\frac{\widehat c_{ab} t}{m_1^4}.
\end{align}
The second term is polynomial, so the first must be polynomial as well.
This leaves precisely $\beta=m_1^{-2}$ and $\beta=0$.
At fixed branch, $m_1$ and cubic couplings, there is thus at most one coupled four-point solution.
Positivity in the remaining channels and the existence of higher-point completions are separate questions.

\paragraph{Applications to $\SO(N)$ at small $N$.}
The above derivation applies directly to $\SO(3)$, $\SO(4)$ and $\SO(5)$, despite the additional trace identities discussed in Section~\ref{sec:gauge}.
With the vector-trace normalization $g_{\mathrm{YM}}=g_{\ST}/\sqrt2$, the commutator identity
\begin{align}
\widehat f^{a_1a_2m}\widehat f^{a_3a_4m}
=-\frac{g_{\ST}^2}{g_{\DT}^2}\bigl[\tr(1234)-\tr(1342)\bigr]
\end{align}
and its permutations reproduce the four-gauge amplitude~\eqref{eq:gauge-traces} with~\eqref{eq:gauge-solution}.
For $\SO(4)$, this convention takes the gauge couplings of the two $\mathfrak{su}(2)$ factors to be equal, although the uniqueness proof allows them to differ.

For $\SO(2)$, all generators commute, so neither the derivation of~\eqref{eq:cocycle-000h} nor the elimination of the contact term in~\eqref{eq:contact-constraint} applies.
The two branches nevertheless give four-point candidates by restriction, with vanishing Yang--Mills contributions and no dependence on $\chi$.
Whether the six-point constraints uniquely determine the Abelian amplitudes remains open.

Finally, restricting the two endpoint sphere amplitudes of Appendix~\ref{app:string-amplitudes} to an $\mathfrak{so}(N)$ block preserves the vector trace and provides higher-point examples for $2\le N\le5$.

\section{Proof of all-level positivity}
\label{app:positivity}

We extend the positivity analysis of Section~\ref{sec:string-branches} to compact semisimple gauge algebras and prove the remaining type-II singlet bound.

\paragraph{Products of partial waves.}

To extend partial-wave positivity to all supermultiplet components, we use a more general form of the Clebsch--Gordan product rule used in Section~\ref{sec:all-levels},
\begin{align}
d^L_{aa'}d^j_{mm'}=\sum_J\langle La,jm|J,a+m\rangle\langle La',jm'|J,a'+m'\rangle d^J_{a+m,a'+m'}.
\label{eq:wigner-product}
\end{align}
At fixed total spin, the two Clebsch--Gordan coefficients act on the residue matrix by a congruence and hence preserve positivity.
Taking $m=m'=0$ gives the familiar result that multiplication by a polynomial with nonnegative Legendre coefficients preserves partial-wave positivity.

After crossing, each flavor in $\delta^8(Q)$ contributes a singlet for zero or double occupation and a spin-$1/2$ rotation for single occupation.
Up to phases, the latter is $(\langle ij\rangle/\sqrt{s})_{i=1,2;\,j=3,4}$, whose rows have unit norm and whose determinant has unit modulus by Schouten.
Applying~\eqref{eq:wigner-product} to each flavor in turn therefore establishes positivity for all supermultiplet components.

\subsection{Compact semisimple gauge algebras}

For $\mathfrak g=\bigoplus_i\mathfrak g_i$, we use $d_i$, $q_i$ and $v_i=\sqrt{d_i}$ as in Section~\ref{sec:semisimple-positivity}.
It remains to derive the heterotic bound $q_i\le h_i^\vee$ and to prove that the conditions in~\eqref{eq:semisimple-region} suffice at every massive level and spin.
In the normalization $f_i^{acd}f_i^{bcd}=h_i^\vee\delta^{ab}$, we have $q_i=h_i^\vee\chi_i/4$ with $\chi_i=2g_{\mathrm{YM},i}^2/(g_{\DT}^2m_1^2)$.
For example, $\mathfrak{su}(N)$ admits $N\le23$ on the heterotic branch and $N\le4$ on the type-II branch.
The maximal dimensions on the two branches are $946$ and $18$, respectively.\footnote{The heterotic maximum is attained only by $\mathfrak{so}(44)$ with $q=42$.
On the type-II branch, saturation requires $q_i=1$ for every factor and allows precisely $\mathfrak{su}(4)\oplus\mathfrak{su}(2)$, $\mathfrak{so}(5)\oplus\mathfrak{su}(3)$ and $\mathfrak{su}(2)^{\oplus6}$.}

\paragraph{Non-singlet channels.}
The analysis of Section~\ref{sec:so-positivity} carries over with the color projectors replaced by the quadratic Casimir.
On a non-singlet $R\subset\operatorname{Sym}^2(\mathrm{ad}_i)$, the operator $-\boldsymbol T_1\cdot\boldsymbol T_2$ has eigenvalue $h_i^\vee-C_2(R)/2$.
Thus~\eqref{eq:gauge-tensor} gives
\begin{align}
\mathcal R_{nm_1^2}^{(R),\mathrm{het}}&=W_n^{(+)}+\left[2+q_i\left(2-\frac{C_2(R)}{h_i^\vee}\right)\right]W_n,\nonumber\\
\mathcal R_{nm_1^2}^{(R),\mathrm{II}}&=\left[n+q_i\left(2-\frac{C_2(R)}{h_i^\vee}\right)\right]W_n.
\end{align}
The largest Casimir occurs at the highest weight $2\theta_i$, where $\theta_i$ is the highest root, with $C_2(2\theta_i)=2h_i^\vee+2$.
Since $W_1^{(+)}=0$, this gives $q_i\le h_i^\vee$ on the heterotic branch and $q_i\le h_i^\vee/2$ on the type-II branch, sufficient in these channels at every level.
The latter bound follows already from $q_i\le1$.

By the Jacobi identity, the antisymmetric color operator is $f_i^{abe}f_i^{cde}/2$, so only the adjoint selected by the Lie bracket couples to a gauge--gravity pair.
The adjoint comparisons in Section~\ref{sec:all-levels} therefore apply with $\chi_1$ replaced by $q_i$.
All remaining antisymmetric pairs and all pairs from distinct factors receive only the crossed metric contributions, which have nonnegative Legendre coefficients.

\paragraph{Heterotic singlets.}
The bounds imply $\operatorname{rank}\mathfrak g\le22$, $\dim\mathfrak g\le946$ and $q_i\le42$, as required for the adjoint comparison.\footnote{For rank $r_i$ and Coxeter number $h_i$, we have $d_i=r_i(h_i+1)\ge r_i(h_i^\vee+1)$.
Hence $\sum_i r_i\le22$.
Among simple algebras of rank at most $22$, only $\mathfrak{so}(45)$ has $h^\vee>42$, and it violates the singlet bound since $990/44>22$.
Thus $\sum_i d_i\le43\cdot22$.}
For a superposition $\sum_i a_i|S_i\rangle$, the direct metric pairing and the transitions to gravity depend only on $\boldsymbol v^{\mathsf T}\boldsymbol a$.
Comparing with the normalized $\SO(44)$ singlet of coefficient $\boldsymbol v^{\mathsf T}\boldsymbol a/\sqrt{946}$ as in~\eqref{eq:het-singlet-shift} leaves only the gauge block
\begin{align}
\left(\mathbf I-\frac{\boldsymbol v\boldsymbol v^{\mathsf T}}{946}\right)W_n^{(+)}
+\left[\operatorname{diag}_i(2+2q_i)-\frac{\boldsymbol v\boldsymbol v^{\mathsf T}}{11}\right]W_n.
\end{align}
Both matrices are positive semidefinite by the dimension bound and the Schur complement of~\eqref{eq:het-singlet-matrix}, respectively.

\paragraph{Type-II singlets.}
The same comparison reduces the coupled system to a single two-channel kernel.
Indeed, after extracting $nW_n$, the gauge block is $\operatorname{diag}_i(1+2q_i/n)-(1-z^2)\boldsymbol v\boldsymbol v^{\mathsf T}/4$, and the transition to $|h^+\bar\phi\rangle$ is $(1-z^2)\boldsymbol v/4$.
By~\eqref{eq:ii-singlet-bound} and~\eqref{eq:ii-dimension},
\begin{align}
\operatorname{diag}_i\left(1+\frac{2q_i}{n}\right)
=\frac{n-1}{n}\mathbf I+\frac1n\operatorname{diag}_i(1+2q_i)
\succeq\left(\frac{n-1}{18n}+\frac1{6n}\right)\boldsymbol v\boldsymbol v^{\mathsf T}.
\end{align}
Replacing the diagonal matrix by this lower bound subtracts a positive semidefinite matrix times $nW_n$.
It therefore suffices to prove positivity of~\eqref{eq:ii-singlet-kernel} with $(1+2\chi_n)/\Dadj$ replaced by $(n+2)/(18n)$ and gauge coefficient $\boldsymbol v^{\mathsf T}\boldsymbol a$.

\subsection{The type-II singlet kernel}

Positivity of this kernel also establishes positivity at the lower endpoint $(N,\chi)=(6,3/4)$ of Section~\ref{sec:all-levels}, since
\begin{align}
\frac{2n+3}{30n}-\frac{n+2}{18n}=\frac{n-1}{90n}\ge0
\end{align}
and $W_n$ has nonnegative Legendre coefficients.
We first reduce the coupled problem to a lower bound on the two-gluon diagonal and then prove this bound.

\paragraph{Reduction to a scalar bound.}
The kernel factorizes as $n^2V_n(z)\mathbf V_n(z)$, where
\begin{align}
\mathbf V_n(z)=V_n(z)
\begin{pmatrix}
\eta_n-\dfrac{1-z^2}{4}&\dfrac{1-z^2}{4}\\[5pt]
\dfrac{1-z^2}{4}&\dfrac{(1+z)^2}{4}
\end{pmatrix},
\qquad \eta_n=\frac{n+2}{18n}.
\end{align}
Since $V_n$ has nonnegative Legendre coefficients $\nu_\ell\equiv[P_\ell]V_n$, it suffices to prove partial-wave positivity of $\mathbf V_n$.
We write
\begin{align}
[\mathbf V_n(z)]_{ab}=\sum_{\ell\ge\max(a,b)}\nu_\ell^{ab}d^\ell_{ab}(\theta),\qquad a,b\in\{0,2\},
\end{align}
and claim that $\boldsymbol{\nu}_\ell\equiv(\nu_\ell^{ab})\succeq0$ follows from the scalar bound
\begin{align}
\boxed{\nu_\ell^{00}\ge
\begin{cases}
0,&\ell=0,1,\\[2pt]
\nu_\ell/36,&\ell\ge2.
\end{cases}}
\label{eq:gauge-diagonal}
\end{align}

For $\ell<2$, only the gauge channel is present.
For $\ell\ge2$, the gravity diagonal is nonnegative by~\eqref{eq:wigner-product}, since $(1+z)^2/4=d^2_{22}(\theta)$.
Moreover, $V_n(-z)=(-1)^{n-1}V_n(z)$ implies that $\nu_\ell^{00}=\nu_\ell^{02}=0$ unless $\ell\equiv n-1\pmod2$.

For the remaining spins, only the modes $\ell-2,\ell,\ell+2$ of $V_n$ contribute, since
\begin{align}
\frac{1-z^2}{4}=\frac{1-P_2(z)}6=\frac{d^2_{02}(\theta)}{\sqrt6}.
\end{align}
Writing $J_j\equiv j(j+1)$ and $J\equiv J_\ell$, we obtain from~\eqref{eq:wigner-product}
\begin{align}
(4J-3)\boldsymbol{\nu}_\ell
&=\nu_\ell
\begin{pmatrix}
\eta_n(4J-3)-\dfrac{J-1}{2}&-\dfrac{\sqrt{J(J-2)}}2\\[5pt]
-\dfrac{\sqrt{J(J-2)}}2&\dfrac32(J-2)
\end{pmatrix}\nonumber\\
&\quad+\frac14\sum_{\sigma=\pm1}\frac{2\ell+1-2\sigma}{2\ell+1+4\sigma}\,\nu_{\ell+2\sigma}
\begin{pmatrix}
J_{\ell+\sigma}&\sqrt{J(J-2)}\\
\sqrt{J(J-2)}&J_{\ell-\sigma}
\end{pmatrix}.
\end{align}
Since $J_{\ell-1}J_{\ell+1}=J(J-2)$, each neighboring mode contributes a nonnegative multiple of a rank-one projector.
This proves the claim whenever $\nu_\ell=0$, including the highest spin $\ell=n+1$.

For $\nu_\ell>0$, we have $n\ge\ell+1$ and the central mode alone falls short of the bound~\eqref{eq:gauge-diagonal} by $K\nu_\ell/(4J-3)$, where
\begin{align}
K\equiv\frac{J-1}{2}-\left(\eta_n-\frac1{36}\right)(4J-3)>0.
\end{align}
We can therefore decrease $\nu_{\ell-2}$ and $\nu_{\ell+2}$ proportionally until the bound is saturated, subtracting only a positive semidefinite matrix.
At saturation, $(4J-3)\boldsymbol{\nu}_\ell/\nu_\ell$ is a convex combination of the two endpoint matrices obtained by retaining just one neighboring mode $\ell+2\sigma$, with $\sigma=\pm1$.
The surviving mode must contribute $K$ to the upper-left entry, fixing the coefficient of its rank-one matrix to $K/J_{\ell+\sigma}$.
Since the upper-left entry is $(4J-3)/36>0$, it suffices to show that the determinant
\begin{align}
\frac{4J-3}{36}\left[\frac32(J-2)+K\frac{J_{\ell-\sigma}}{J_{\ell+\sigma}}\right]-J(J-2)\left(\frac{K}{J_{\ell+\sigma}}-\frac12\right)^2
\end{align}
is nonnegative at each contributing endpoint.

For $\ell\ge3$, $1/18\le\eta_n\le1/12$ gives $J_{\ell+1}/8\le K\le7J_{\ell-1}/8$ and hence
\begin{align}
\left|\frac{K}{J_{\ell+\sigma}}-\frac12\right|\le\frac38.
\end{align}
The determinant is therefore bounded below by
\begin{align}
(J-2)\left(\frac{4J-3}{24}-\frac{9J}{64}\right)=\frac{(J-2)(5J-24)}{192}>0.
\end{align}

For $\ell=2$, direct substitution gives a positive determinant at each contributing endpoint.\footnote{The determinants for $\sigma=-1$ and $\sigma=+1$ are $(31n^2+105n-196)/(6n^2)$ and $49(n-4)(4n+1)/(216n^2)$, respectively.
Since $\nu_4=0$ at $n=3$, the second endpoint contributes only for $n\ge5$.}

\paragraph{The gauge diagonal.}
It remains to prove~\eqref{eq:gauge-diagonal} for $0\le\ell\le n-1$ with $\ell\equiv n-1\pmod2$.
Following Refs.~\cite{Chen:2026zmz,Wan:2026zss}, we use the coefficient recurrence
\begin{align}
2k(2k+2\ell+1)h_k=\sum_{j=2}^{k+1}\alpha_j\bigl[J+2(2L-2k-1)(nj+k+1-L)\bigr]h_{k+1-j},
\label{eq:h-recurrence}
\end{align}
where $L=(n+1-\ell)/2$, $\alpha_j=2^{2j-1}/(2j)!$ and $h_0=2^{1-n}n^{\ell-1}/(2\ell-1)!!$.
The two partial-wave coefficients are
\begin{align}
\nu_\ell=\sum_{j=2}^{L+1}\alpha_{j-1}h_{L+1-j},\qquad \nu_\ell^{00}=\eta_n\nu_\ell+\frac{n+1}{4n}h_L.
\label{eq:singlet-coefficients}
\end{align}
For $1\le k<L$, all coefficients on the right-hand side of~\eqref{eq:h-recurrence} are positive, so $h_k>0$ for $0\le k<L$ and hence $\nu_\ell>0$.
At $k=L$, comparing~\eqref{eq:h-recurrence} with~\eqref{eq:singlet-coefficients} term by term gives
\begin{align}
\eta_n-\frac{\nu_\ell^{00}}{\nu_\ell}\le\frac{n+1}{4n}\max_{2\le j\le L+1}\frac{2(2+2nj-J)}{j(2j-1)[(n+1)(n+2)-J]}.
\end{align}
We may replace $J$ by $0$ for $\ell<2$ and by $6$ for $\ell\ge2$ to obtain an upper bound, in either case attained at $j=2$.\footnote{The fraction is nonincreasing in $J$ since $2j\le n+3-\ell$.
For $J=6$, use $(n-1)j(2j-1)-3(nj-2)=(j-2)[2(n-1)j-3]\ge0$.}
We thus obtain
\begin{align}
\frac{\nu_\ell^{00}}{\nu_\ell}\ge
\begin{cases}
\dfrac{(n-1)^2}{18n(n+2)},&\ell=0,1,\\[7pt]
\dfrac1{36}+\dfrac{(n-2)^2}{36n(n+4)},&\ell\ge2,
\end{cases}
\end{align}
which proves~\eqref{eq:gauge-diagonal} and completes the all-level positivity proof.

\section{Symmetries and amplitudes in string theory}
\label{app:string-amplitudes}

We establish the six-point symmetries on the sphere, test their validity beyond the sphere expansion, and match the four-point amplitudes in compactifications realizing the heterotic and type-II $\SO(N)$ endpoints at $(N,\chi)=(44,4)$ and $(6,1)$.

\subsection{Worldsheet origin of the six-point symmetries}
\label{app:sphere-symmetries}

Ref.~\cite{Berman:2026ezk} illustrated how $\Rsym$-charge conjugation $\Cha$ arises in tree-level scalar amplitudes of type-II strings on $T^6$, building on the open-string analysis of Ref.~\cite{Elvang:2026pmc}. For the six-point amplitudes considered here, we can establish the same symmetry without assuming a toroidal compactification. We consider heterotic and type-II compactifications to four-dimensional Minkowski space with $\mathcal N=4$ supersymmetry and a non-Abelian gauge symmetry in the perturbative closed-string spectrum. In the Ramond--Neveu--Schwarz formulation~\cite{Friedan:1985ey} with a unitary internal conformal field theory, the non-Abelian gauge currents and the spacetime supercharges must arise from opposite chiral sectors, as shown in Ref.~\cite[Sections~2.2--2.4]{Dixon:1987yp}. We take the gauge currents to be holomorphic, so that all sixteen supercharges arise from the anti-holomorphic sector. As shown in Ref.~\cite{Banks:1988yz}, the internal superconformal algebra in this sector must therefore be realized by six free superfields $(Y_R^I,\widetilde\psi^I)$, $I=1,\ldots,6$. We will see from the gauge-scalar and graviphoton vertex operators that the sphere amplitudes in~\eqref{eq:six-point-components} respect spacetime parity $\Par$. By Appendix~\ref{app:six-point-symmetries}, supersymmetry and Bose symmetry then imply $\Cha$ invariance and, in the $(3,3,3,3)$ sector, invariance under the signed flavor exchange $\Rflip$. Both properties are also manifest in the free-field contractions. Here tree level means genus zero, the leading order in the string coupling $g_s$, with the full dependence on $\alpha'_{\mathrm{ws}}$ retained. As we discuss below, $\Cha$ may be violated at higher genus or even at tree level in a different perturbative expansion.

To see why the six-point sphere amplitudes respect spacetime parity $\Par$, let us first compare the vertex operators for the gauge scalars and graviphotons. In the anti-holomorphic $-1$ picture, they take the form
\begin{align}
V^{(-1)}_{z^{AB,a}}(z,\bar z)
&\sim W^a(z)\,e^{-\widetilde\phi(\bar z)}
u_{AB,I}\widetilde\psi^I(\bar z)\,e^{\mathrm ip\cdot X(z,\bar z)},\nonumber\\
V^{(-1)}_{v_\pm^{AB}}(z,\bar z)
&\sim W^\pm(z)\,e^{-\widetilde\phi(\bar z)}
u_{AB,I}\widetilde\psi^I(\bar z)\,e^{\mathrm ip\cdot X(z,\bar z)}.
\label{eq:vertex-operators}
\end{align}
Here $X^\mu$ are the four noncompact spacetime coordinates and $\widetilde\phi$ is the bosonized anti-holomorphic superghost. As in Section~\ref{sec:conventions}, we label the six internal polarizations by antisymmetric flavor pairs $AB$. We use a complex basis with $u_{AB}\cdot u_{CD}=\epsilon_{ABCD}$ and $\epsilon_{1234}=1$. For a fixed flavor pair, replacing a gauge scalar by a graviphoton changes only the holomorphic factor. The gauge insertion $W^a(z)$ carries the color index, while $W^\pm(z)$ carries the spacetime polarization of helicity $\pm1$. Their explicit forms differ between heterotic and type-II strings. In both theories, they are independent of $u_{AB}$.

Although these states are polarized along the compact directions, their anti-holomorphic internal momentum $p_R$ vanishes. Indeed, a massless vertex in the $-1$ picture requires matter weight $\bar h=1/2$. For $p^2=0$, the fermion $\widetilde\psi^I$ in~\eqref{eq:vertex-operators} already supplies this entire weight. A nonzero $p_R$ would introduce an extra plane wave $e^{\mathrm ip_R\cdot Y_R(\bar z)}$ of weight $\alpha'_{\mathrm{ws}}p_R^2/4$, where $\alpha'_{\mathrm{ws}}$ is the string slope.

On the sphere, the total anti-holomorphic picture number must be $-2$. We therefore keep two vertices in the $-1$ picture and take the other four in the $0$ picture. For both states in~\eqref{eq:vertex-operators}, picture changing amounts to the replacement
\begin{align}
e^{-\widetilde\phi(\bar z)}u_{AB,I}\widetilde\psi^I(\bar z)
~~\rightarrow~~
\mathrm i\sqrt{\frac{2}{\alpha'_{\mathrm{ws}}}}\,
u_{AB,I}\bar\partial Y_R^I(\bar z)+\sqrt{\frac{\alpha'_{\mathrm{ws}}}{2}}\,
\bigl(p\cdot\widetilde\psi_{\mathrm{ext}}(\bar z)\bigr)
u_{AB,I}\widetilde\psi^I(\bar z),
\end{align}
where $\widetilde\psi_{\mathrm{ext}}^\mu$ are the anti-holomorphic worldsheet superpartners of $X^\mu$. In either picture, $u_{AB}$ carries all the flavor dependence of the vertex.

We can now check spacetime parity $\Par$. The noncompact coordinates $X^\mu$ and their worldsheet superpartners are free fields. For these Neveu--Schwarz insertions on the sphere, there are no fermion zero modes. Wick's theorem therefore reduces all higher-point correlators of these fields to products of two-point functions. Each two-point function contracts a pair of Lorentz indices through $\eta^{\mu\nu}$. Such pairwise contractions cannot generate the four-dimensional Levi--Civita tensor $\epsilon_{\mu\nu\rho\sigma}$. The external momenta and graviphoton polarization vectors thus enter only through scalar products of the form $p_i\cdot p_j$, $p_i\cdot\varepsilon_j$ and $\varepsilon_i\cdot\varepsilon_j$. These are unchanged when we reverse the spatial momenta and flip the graviphoton helicities as in~\eqref{eq:parity}. By Appendix~\ref{app:six-point-symmetries}, $\Par$ invariance already implies $\Cha$ invariance for these components and $\Rflip$ invariance in the $(3,3,3,3)$ sector.

The same argument gives $\Rflip$ and $\Cha$ invariance from the free internal fields. Since $p_R=0$, the internal bosons cannot contract with the plane waves. The two-point functions are proportional to $\delta^{IJ}$, so Wick contractions preserve $\SO(6)$ and hence the signed exchange $\Rflip$. This symmetry extends to the fermions through the spinor representation of $\mathrm{Spin}(6)$. For the bosonic components, the polarizations enter only through scalar products $u_i\cdot u_j$, which exclude $\epsilon_{I_1\cdots I_6}$ and are invariant under $\Cha$. 

\subsection{Breaking of $\Cha$ at genus one}

We now turn to genus one. In computing the amplitude on the torus, we must also account for fermion zero modes, which were absent on the sphere. These zero modes can give rise to a term proportional to $\epsilon_{I_1\cdots I_6}\epsilon_{\mu\nu\rho\sigma}$~\cite{Peeters:2000qj}. Since $\Cha$ reverses the orientation of the six internal directions, such a term changes sign under $\Cha$. A direct calculation of the full torus amplitude is difficult, so we test $\Cha$ in the low-energy EFT. We first identify a violation of $\Cha$ in the nonanalytic terms generated by a loop of massless states. We then show that integrating out massive states at genus one can lead to a violation of $\Cha$ even at tree level in the low-energy EFT.

\smallskip
\noindent\emph{Loops of massless states.}
We first test whether the tree-level $\Cha$ symmetry~\eqref{eq:c-invariance} survives at genus one. For six gauge scalars, it would require $\mathcal A^{(1)}_{000000}[\overline S]=\mathcal A^{(1)}_{000000}[S]$ for each independent color structure. To rule out a cancellation between the SYM contribution and other string states, we compare the leading low-energy logarithms of the two amplitudes. Local terms from massive states are analytic near the origin and cannot cancel these logarithms. The massless gravity multiplet can also generate logarithms, but its contributions involve at least two powers of the gravitational coupling $g_{\DT}$. Since $g_{\DT}$ has mass dimension $-1$ and $g_{\mathrm{YM}}$ is dimensionless, these terms carry at least two extra powers of momentum. It thus suffices to find one logarithm whose coefficients differ in the two SYM amplitudes at order $g_{\mathrm{YM}}^6$.

Consider the double trace $\ColC_M=\tr(13)\tr(2456)$ in~\eqref{eq:trace-projections}, which we can isolate for $\SO(N)$ with $N\geq6$. Applying the scalar projection~\eqref{eq:flavor-products} to the one-loop NMHV amplitude of Ref.~\cite{Dixon:2011nj}, we find the contribution
\begin{align}
 \mathcal A^{(1)}_{000000}[\overline S]-\mathcal A^{(1)}_{000000}[S]
 \supset \ColC_M\bigl[K(123456)+K(123654)\bigr]\times\log\frac{-s_{12}}{\mu^2}\log\frac{-s_{23}}{\mu^2}.
 \label{eq:double-log}
\end{align}
Here $K(\rho)$ is the coefficient of this double logarithm for ordering $\rho$, with the flavors fixed on their original legs. To isolate $\ColC_M$, take colors $(J_{12},J_{34},J_{12},J_{45},J_{56},J_{63})$, where $J_{ij}=E_{ij}-E_{ji}$. The logarithms require $123$ to be consecutive up to reversal. Among the six representatives $123\,\rho(456)$, only $123456$ and $123654$ have nonzero weight: on the part of $\wedge^2\mathbf N$ with one index in each of the disjoint color blocks the traces factor, while the other blocks give zero. After dividing by $\ColC_M$, both weights are one in the adjoint trace decomposition~\cite{DelDuca:1999rs}. For $(a,b)=(4,6)$ or $(6,4)$ and $q=p_1+p_2+p_3$, we find\footnote{By Eqs.~(2.27) and (2.31) of Ref.~\cite{Dixon:2011nj}, the three pairs of R-invariants $(i)+(i+3)$, $i=1,2,3$, enter the double logarithm with weights $(1,-1,1)/4$. The common part $(1,1,1)/4$ gives half the tree amplitude by Eq.~(2.15) and cancels in the difference. This leaves $-\tfrac12[(2)+(5)]$ times the MHV tree amplitude, with $(2)$ contributing only to $\overline S$ and $(5)$ only to $S$.}
\begin{align}
 K(123a5b)
 &=-\frac12\left[
 \frac{\langle13\rangle[64]}{\langle1|q|a]\langle3|q|b]}
 -\frac{\langle46\rangle[31]}{\langle a|q|1]\langle b|q|3]}
 \right].
\end{align}
To see that the two contributions do not cancel identically, it suffices to evaluate their sum at one kinematic point. Taking
\[
 \lambda=\begin{pmatrix}1&1&1&1&1&1\\0&1&2&3&4&6\end{pmatrix},\qquad
 \widetilde\lambda=\begin{pmatrix}-5&2&2&2&3&-4\\-35&6&12&18&39&-40\end{pmatrix},
\]
we find $K(123456)+K(123654)=\frac{23}{5760}+\frac{23}{4320}=\frac{161}{17280}\ne0$.
The double logarithm in~\eqref{eq:double-log} thus violates~\eqref{eq:c-invariance} at genus one. By itself, it does not determine the local Wilson coefficients after massless threshold subtraction.

\smallskip
\noindent\emph{One-loop corrections to the Wilson coefficients.}
In Appendix~\ref{app:sphere-symmetries} we established $\Cha$ invariance at genus zero. Genus-one corrections to the Wilson coefficients can break this symmetry even in EFT tree amplitudes. $\Cha$ invariance would require the genus-one shift of the single-trace $F^4$ coefficient $a^{\ST}_{0,0}$ in~\eqref{eq:gauge-eft} to vanish. We now give an example in which this shift is nonzero.

For the heterotic string compactified on a six-torus $T^6$, we will show that this shift is nonzero both at the $\mathfrak{so}(44)$ enhancement point~\cite{Narain:1985jj} and at a nearby point in moduli space. In each case we isolate the shift by subtracting the contribution of massless loops from the torus amplitude. At the enhancement point the subtraction includes all $\mathfrak{so}(44)$ vector multiplets. A small scalar expectation value along the last Cartan generator breaks $\mathfrak{so}(44)$ to $\mathfrak{so}(42)\oplus\mathfrak u(1)$~\cite{Fraiman:2018ebo} and gives the multiplets associated with the broken generators a common mass $m$.\footnote{For $\mathfrak{so}(42)$ external colors, exchange of the extra Abelian multiplet between two four-point amplitudes gives a product of two traces of length three. It cannot contribute to $\ColC_M=\tr(13)\tr(2456)$.} For $|p_i|\ll m\ll M_s$, where $M_s$ is the string scale, we integrate out these multiplets, so their loop now contributes to the $F^4$ coefficient.

We first consider $m=0$. We take the same color $H=H_1+\mathrm iH_2$ on all four legs in~\eqref{eq:gauge-traces}. The only nonzero entries of the Cartan generators $H_1$ and $H_2$ are
\begin{align*}
 (H_1)_{12}&=-(H_1)_{21}=\frac{\mathrm i}{\sqrt2},&
 (H_2)_{34}&=-(H_2)_{43}=\frac{\mathrm i}{\sqrt2}.
\end{align*}
Since $H_1H_2=0$, we have $\tr H^2=0$ and $\tr H^4=1$. Specializing the one-loop four-point amplitude of Ref.~\cite[Eqs.~(2.25), (2.26) and (5.38)]{Bossard:2017wum} to this color choice and the $\mathfrak{so}(44)$ lattice of Ref.~\cite[Eq.~(3.6)]{Faraggi:2004rq}, we find
\begin{align}
 \left.\omega^{-2}\widehat{\mathcal A}^{(1)}_{0000}(H,H,H,H)\right|_{F^4} &\propto \int_{\mathcal F_L}dx\,dy\,y\,\mathcal B_0(\tau),\qquad \mathcal B_0(\tau)=\frac{\theta_3^{18}\bar\theta_3^6-\theta_4^{18}\bar\theta_4^6-\theta_2^{18}\bar\theta_2^6}{\eta(\tau)^{12}}.
 \label{eq:so44-lattice}
\end{align}
Here $\tau=x+\mathrm i y$, $\theta_j=\vartheta_j(0|\tau)$ and $\mathcal F_L$ is the modular fundamental domain truncated at $y=L$ to regulate the infrared divergence. To match the $F^4$ coefficient, we subtract the full one-loop amplitude of the massless EFT at this order. In our color projection the mixed and gravitational terms vanish because their color factors contain either $[H,H]$ or $\tr H^2$~\cite{Porkert:2022efy}. For these external colors, the three scalar boxes in the massless $\mathcal N=4$ SYM amplitude~\cite[Eq.~(3.8)]{Bern:2011rj} have equal weights. In the normalization of~\eqref{eq:so44-lattice}, their sum after stripping off the common $F^4$ kinematic factor is
\begin{align}
 I_{\mathrm{SYM}}(s,t,u;L)&=72\int_0^L y\,dy\,\frac{1}{3}\sum_{\mathrm{cyc}(s,t,u)}\left\langle e^{\pi\alpha'_{\mathrm{ws}}y(sv_1v_3+tv_2v_4)}\right\rangle_v .
 \label{eq:massless-boxes}
\end{align}
Here $72$ is the total weight of the $D_{22}$ roots, and $\langle\cdot\rangle_v$ denotes the normalized uniform average over the Feynman parameters $v_i\geq0$ with $\sum_{i=1}^4v_i=1$. At fixed $L$, the $F^4$ coefficient is the momentum-independent term, so each exponential contributes $1$. The full subtraction at this order is therefore $I_{\mathrm{SYM}}(0,0,0;L)=72\int_0^L y\,dy=36L^2$, which cancels the infrared divergence of the torus integral. Splitting the integral at $y=1$, we find $\delta a^{\ST}_{0,0}(0)\propto I(0)$ with
\begin{align}
 I(0)&\equiv\lim_{L\to\infty}\left[\int_{\mathcal F_L}dx\,dy\,y\,\mathcal B_0(\tau)-36L^2\right]\nonumber\\
 &=\int_{\mathcal F_1}dx\,dy\,y\,\mathcal B_0(\tau) +\int_1^\infty dy\,y\left[\int_{-1/2}^{1/2}dx\,\mathcal B_0(\tau)-72\right]-36\simeq -27.74155.
\end{align}
The shift $\delta a^{\ST}_{0,0}$ is thus nonzero in this cutoff and massless-EFT subtraction prescription. The finite local coefficient at the enhanced point is understood in this matching scheme; unlike the nonanalytic threshold, its value is not asserted to be subtraction-scheme independent.

For small $m>0$, we can still use the same color $H$. Only the $D_{21}$ roots of the unbroken $\mathfrak{so}(42)$ remain in the massless sum, so the factor $72$ in~\eqref{eq:massless-boxes} becomes $68$. The newly massive multiplets carry the remaining weight $4$. Their box integrals acquire a factor $e^{-\pi\alpha'_{\mathrm{ws}}m^2 y}$ and now contribute to the local $F^4$ coupling. For $|p_i|\ll m\ll M_s$, this gives~\cite[Eq.~(E.12)]{Bossard:2017wum}
\begin{align}
 \delta a^{\ST}_{0,0}(m)&\propto 4\int_0^\infty y\,e^{-\pi\alpha'_{\mathrm{ws}}m^2 y}\,dy+O(1)=\frac{4}{(\pi\alpha'_{\mathrm{ws}}m^2)^2}+O(1).
\end{align}
States that remain massive as $m\to0$ cannot cancel this $m^{-4}$ term. The Wess--Zumino term in the same supersymmetric interaction~\cite{Belyaev:2011dg} also lets us see the violation of $\Cha$ directly. Take all six scalars along $H_1$ and choose the $\Cha$-invariant direction $e=(u_{12}+u_{34})/\sqrt2$ for the expectation value. Taking leg $2$ soft in the variation of Ref.~\cite[Eq.~(16)]{Tseytlin:1999tp} gives
\begin{align}
 \left.\mathcal A_{6,\mathrm{WZ}}\right|_{p_2=0}&\propto \frac{g_{\mathrm{YM}}^6}{m^6}\,\epsilon_4(p_3,p_4,p_5,p_6)\,\epsilon_6(u_1,\ldots,u_6).
\end{align}
Since $u_2\perp e$ for both flavor assignments, the two massive root pairs charged under $H_1$ contribute with the same sign. The result is generically nonzero and changes sign under $S\leftrightarrow\overline S$. This direct test is in a vacuum with a preferred internal direction. Under the other assumptions of the main text (in particular the signed-exchange and massless-factorization conditions in the relevant projections), a nonzero matched single-trace $F^4$ coefficient obstructs~\eqref{eq:c-invariance} for the EFT tree amplitude including its exchange contributions. At the enhanced point this statement refers to the matching prescription specified above. The massless logarithm and the singular light threshold do not by themselves determine an isolated six-point local interaction at the enhanced point.

\subsection{A different tree-level expansion}
\label{app:m-theory}

Even if string theory provides the UV completion, we cannot infer $\Cha$ invariance at tree level without specifying the perturbative expansion. To illustrate this point, consider M-theory on $(T^4/\mathbb Z_4)\times T^3$ at large volume. At an unfrozen $A_3$ singularity, eleven-dimensional supergravity couples to a localized seven-dimensional gauge theory with algebra $\mathfrak{su}(4)\simeq\mathfrak{so}(6)$~\cite{Cvetic:2023pgm,Anderson:2006pb}. We work at tree level in this coupled field theory, without expanding in the string coupling $g_s$. To test whether this tree expansion is compatible with $\Cha$ invariance, we compare the Kaluza--Klein poles in the single- and double-trace amplitudes.

To test this relation, we compare the Kaluza--Klein poles in the single- and double-trace amplitudes. The gauge fields propagate along $T^3$, while gravity also propagates along $T^4/\mathbb Z_4$. We take the three circles of $T^3$ to have a common radius $R_\parallel$ and the four circles of the transverse $T^4$ to have a common radius $R_\perp$. We work in the regime $\ell_{11}\ll R_\parallel\ll R_\perp$, where $\ell_{11}$ is the eleven-dimensional Planck length. At the Kaluza--Klein scale $E\sim 1/R_\perp$, the gauge and gravitational couplings satisfy $g_{\mathrm{YM}}^2\sim(\ell_{11}/R_\parallel)^3\ll1$ and $g_{\DT}^2 E^2\sim g_{\mathrm{YM}}^2(\ell_{11}/R_\perp)^6\ll1$, so tree-level exchange gives the leading pole residues. On a transverse plane with coordinates $(y_1,y_2)$, the spin-two Kaluza--Klein modes $\cos(ny_1/R_\perp)+\cos(ny_2/R_\perp)$ are invariant under the $\mathbb Z_4$ rotation. For $n=1,2$ both wavefunctions are nonzero at the origin, so both modes couple to the localized gauge stress tensor. Their exchange gives double-trace poles at $M_n=n/R_\perp$. Neither has a single-trace counterpart, since both masses lie below the first gauge excitation along $T^3$ at $1/R_\parallel$. 
Recall that the four-point solution derived in the main text satisfies $tA^{\ST}(s,t)=(1+\beta s)A^{\DT}(s,t)$. By meromorphic continuation, a double-trace pole at $s=M^2$ without a corresponding single-trace pole requires $1+\beta M^2=0$. For the two modes above, this would require
\begin{align*}
1+\frac{\beta}{R_\perp^2}=0,\qquad 1+\frac{4\beta}{R_\perp^2}=0.
\end{align*}
No single $\beta$ satisfies both conditions. This rules out the residue relation for the stated geometric tree expansion. To attribute its failure specifically to $\Cha$ requires checking the other hypotheses of the main text, in particular closure of the relevant massless factorization channels in the presence of the additional vector multiplets. 

The large-volume limit of the K3 orbifold corresponds to strong coupling in the seven-dimensional heterotic dual~\cite{Witten:1995ex}. The tree diagrams considered here therefore need not reproduce the heterotic sphere amplitude, for which our argument guarantees $\Cha$ invariance at leading order in $g_s$.

\subsection{String realizations of the two endpoints}
\label{app:string-endpoints}

For both compactifications, the sphere symmetries established in Appendix~\ref{app:sphere-symmetries} imply the master equation~\eqref{eq:master}.
It therefore suffices to match the four-gauge amplitudes.
The uniqueness results of Sections~\ref{sec:mixed} and~\ref{sec:gravity} then fix the mixed and pure-gravity amplitudes as well.

\paragraph{Heterotic $\mathfrak{so}(44)$ endpoint}

For the heterotic string, we consider a Narain compactification on $T^6$~\cite{Narain:1985jj}. At a special point in the moduli space, the purely holomorphic momenta of squared length two form the $D_{22}$ root system, giving rise to the gauge algebra $\mathfrak{so}(44)$. The six additional massless vectors are the graviphotons of the $\mathcal N=4$ gravity multiplet. The holomorphic gauge currents supply the insertions $W^a(z)$ in~\eqref{eq:vertex-operators} and generate the affine algebra $\mathfrak{so}(44)_1$~\cite{Faraggi:2004rq}, where the subscript denotes the current algebra level $k_{\mathrm{aff}}=1$. As we will see, this level determines the relative normalization of the single- and double-trace contributions to the four-point amplitude.

Recall that at $N=44$, the positivity bounds of Section~\ref{sec:string-branches} fix $\chi=4$. Since $\beta=m_1^{-2}$ on the heterotic branch, the bootstrap solution leaves no free parameters once the mass scale $m_1$ and the overall normalization are fixed. To verify that the compactification reproduces the bootstrap solution, we compute the sphere amplitude for the four gauge scalars $(z^{12},z^{13},z^{24},z^{34})$. Denoting their vertex operators by $V_i^{(q)}$, we fix the positions of legs $1,3,4$ at $0,1,\infty$ and integrate over the position of leg $2$. Choosing the anti-holomorphic pictures $(-1,-1,0,0)$, we obtain
\begin{align}
su\,\omega^{-2}\widehat{\mathcal A}_{0000}
&\propto\int_{\mathbb C}\dd^2w\,\bigl\langle
(c\widetilde c V_1^{(-1)})(0)\,V_2^{(-1)}(w,\bar w)\,
(c\widetilde c V_3^{(0)})(1)\,(c\widetilde c V_4^{(0)})(\infty)
\bigr\rangle.
\end{align}
Here $c$ and $\widetilde c$ are the reparametrization ghosts, and $su$ is the coefficient of the selected scalar component in $\omega^2\delta^8(Q)$.

For the heterotic string, the holomorphic factor $W^a(z)$ introduced in~\eqref{eq:vertex-operators} is the normalized current $\widehat J^a(z)\equiv\sqrt{2/k_{\mathrm{aff}}}\,J^a(z)$, whose OPE reads
\begin{align}
\widehat J^a(w)\widehat J^b(0)
&\sim\frac{\delta^{ab}}{w^2}
+\mathrm i\sqrt{\frac{2}{k_{\mathrm{aff}}}}
\frac{f^{ab}{}_c\widehat J^c(0)}{w}.
\end{align}
The double poles give rise to the double-trace structures, while two successive simple poles generate the single-trace structures. Using the current Ward identities and contracting the anti-holomorphic fields, we find, after fixing the overall normalization by the massless double-trace residue,
\begin{align}
\omega^{-2}\widehat{\mathcal A}_{0000}
&=-\frac{g_{\DT}^2}{\pi u}\int_{\mathbb C}\dd^2w\,
\frac{|w|^{-2\sigma}|1-w|^{-2\tau}}{\bar w(1-\bar w)}
\left[\frac{4}{k_{\mathrm{aff}}}\frac{\tr(1234)}{w(1-w)}
+\frac{\tr(12)\tr(34)}{w^2}+\cdots\right]\nonumber\\
&=-g_{\DT}^2 B^{\ST}(s,t)
\left[\frac{4m_1^2}{k_{\mathrm{aff}}}\frac{\tr(1234)}{st}
+\frac{\tr(12)\tr(34)}{s(1+s/m_1^2)}+\cdots\right],
\label{eq:sphere-normalization}
\end{align}
where $m_1^2=4/\alpha'_{\mathrm{ws}}$, $(\sigma,\tau)=(s,t)/m_1^2$, and the ellipses denote the remaining color structures. The sphere integral gives the Gamma-function ratio $B^{\ST}$ in~\eqref{eq:vs-factor}. Comparing with~\eqref{eq:gauge-traces} and~\eqref{eq:gauge-functions} and substituting $k_{\mathrm{aff}}=1$, we obtain
\begin{align}
B^{\DT}(s,t)&=\frac{B^{\ST}(s,t)}{1+s/m_1^2},
&
\chi&=\frac{g_{\ST}^2}{g_{\DT}^2m_1^2}
=\frac{4}{k_{\mathrm{aff}}}=4.
\label{eq:het-matching}
\end{align}
This identifies the heterotic solution at $(N,\chi)=(44,4)$.
By meromorphic continuation, the residues agree at every massive pole.
Factorization through positive-norm string states supplies the positive semidefinite comparison matrices used in Section~\ref{sec:all-levels}.

\paragraph{Type-II $\mathfrak{so}(6)$ endpoint}
\label{app:ii-endpoint}

For the type-II string, we consider the asymmetric $\mathbb Z_4$ orbifold of the toroidal compactification associated with the Narain lattice $\Gamma^{6,6}(D_6)$, constructed in Ref.~\cite{Dixon:1987yp}. The orbifold acts only on the holomorphic sector, preserving all sixteen spacetime supercharges of the anti-holomorphic sector. The resulting holomorphic current algebra is $\mathfrak{su}(4)_4\oplus\mathfrak{su}(2)_2$~\cite{Bluhm:1986pv,Chen:1989gj,Chen:1989gk}. We restrict our attention to the $\mathfrak{su}(4)\simeq\mathfrak{so}(6)$ gauge multiplets and the gravity multiplet. Since all these states are singlets under the additional $\mathfrak{su}(2)$ factor, they cannot couple to a single $\mathfrak{su}(2)$ adjoint state. The massless factorization channels relevant to our master equations therefore close on the selected multiplets. The corresponding $\mathfrak{so}(6)$ currents have level $k_{\mathrm{aff}}=4$.

Recall that at $N=44$, the bootstrap uniquely fixes both the branch and the coupling ratio $\chi$. At $N=6$, however, both branches are allowed, and each admits a continuous range of $\chi$, as summarized in Table~\ref{tab:so-bounds}. To determine which of these solutions is realized by the present compactification, we again compute the sphere amplitude for the four gauge scalars $(z^{12},z^{13},z^{24},z^{34})$. Since the anti-holomorphic part of the vertex operators is identical to that in the heterotic calculation, we need only reconsider the holomorphic correlator. We again fix the punctures at $(0,w,1,\infty)$ and choose the holomorphic pictures $(-1,-1,0,0)$. In the free-fermion description, the holomorphic factors of the gauge vertices are
\begin{align}
W^a_{-1}(z)=e^{-\phi(z)}\psi_{\mathrm c}^a(z),\qquad
W^a_0(z)=\widehat J^a(z)+\sqrt{\frac{\alpha'_{\mathrm{ws}}}{2}}\,
(p\cdot\psi_{\mathrm{ext}}(z))\psi_{\mathrm c}^a(z).
\end{align}
Here $\phi$ is the holomorphic bosonized superghost, and $\psi_{\mathrm c}^a$ are fifteen real fermions in the adjoint representation of $\mathfrak{so}(6)$. They generate the level-four currents $J^a=-\mathrm i f^{abc}:\!\psi_{\mathrm c}^b\psi_{\mathrm c}^c\!:/2$~\cite{Chen:1989gj}. We use the same normalization $\widehat J^a=\sqrt{2/k_{\mathrm{aff}}}\,J^a$ as before.

The current Ward identities and Wick contractions give
\begin{align}
\bigl\langle W^{a_1}_{-1}(0)W^{a_2}_{-1}(w)
W^{a_3}_0(1)W^{a_4}_0(\infty)\bigr\rangle
&=\frac{4}{k_{\mathrm{aff}}}\frac{\tr(1234)}{w(1-w)}
+\frac{(1+\sigma)\tr(12)\tr(34)}{w^2}+\cdots.
\end{align}
The single-trace term has the same form as in the heterotic case. The double-trace term receives an additional contribution from the fermion bilinears in the two zero-picture vertices. Contracting the spacetime fermions and pairing the color fermions as $(12)(34)$ gives $-\alpha'_{\mathrm{ws}}p_3\cdot p_4/2=\sigma$.

We can now reuse the sphere integrals in~\eqref{eq:sphere-normalization}. The factor $1+\sigma$ cancels the denominator $1+s/m_1^2$ in the heterotic double-trace amplitude. We thus obtain
\begin{align}
\omega^{-2}\widehat{\mathcal A}_{0000}
&=-g_{\DT}^2 B^{\ST}(s,t)
\left[\frac{4m_1^2}{k_{\mathrm{aff}}}\frac{\tr(1234)}{st}
+\frac{\tr(12)\tr(34)}{s}+\cdots\right].
\end{align}
Setting $k_{\mathrm{aff}}=4$ gives
\begin{align}
B^{\DT}(s,t)&=B^{\ST}(s,t),
&
\beta&=0,
&
\chi&=\frac{4}{k_{\mathrm{aff}}}=1.
\end{align}
This compactification therefore realizes the upper endpoint of the type-II branch at $(N,\chi)=(6,1)$.

\bibliographystyle{JHEP}
\bibliography{het}

\end{document}